\documentclass[11pt,letterpaper]{article}

\usepackage[margin=1in]{geometry}
\usepackage[T1]{fontenc}
\usepackage{lmodern}
\usepackage{microtype}
\usepackage{amsmath,amssymb,amsthm,mathtools}
\usepackage{booktabs}
\usepackage{array}
\usepackage{enumitem}
\usepackage{xcolor}
\usepackage[hypertexnames=false]{hyperref}
\usepackage[capitalise,noabbrev]{cleveref}
\usepackage{algorithm}
\usepackage[noend]{algpseudocode}
\usepackage{tikz}
\usetikzlibrary{
  arrows.meta,
  positioning,
  fit,
  calc,
  backgrounds,
  decorations.pathreplacing,
  shapes.geometric,
  matrix
}

\usepackage[dvipsnames]{xcolor}
\usepackage{dtrt}

\usepackage{tikz}
\usetikzlibrary{
  arrows.meta,
  positioning,
  fit,
  calc,
  backgrounds,
  decorations.pathreplacing
}

\setlist{topsep=4pt, itemsep=3pt, parsep=0pt}

\hypersetup{
  colorlinks=true,
  linkcolor=blue!55!black,
  citecolor=green!45!black,
  urlcolor=blue!55!black
}

\theoremstyle{plain}
\newtheorem{informalthm}{Informal Theorem}
\newtheorem{informalcor}[informalthm]{Informal Corollary}
\newtheorem{theorem}{Theorem}[section]
\newtheorem{lemma}[theorem]{Lemma}
\newtheorem{corollary}[theorem]{Corollary}

\newtheorem{stepclaim}[theorem]{Claim}

\theoremstyle{definition}
\newtheorem{definition}[theorem]{Definition}

\theoremstyle{remark}
\newtheorem{remark}[theorem]{Remark}
\newtheorem*{remark*}{Remark}

\crefname{informalthm}{Informal Theorem}{Informal Theorems}
\Crefname{informalthm}{Informal Theorem}{Informal Theorems}
\crefname{informalcor}{Informal Corollary}{Informal Corollaries}
\Crefname{informalcor}{Informal Corollary}{Informal Corollaries}
\crefname{stepclaim}{Claim}{Claims}
\Crefname{stepclaim}{Claim}{Claims}

\definecolor{boxbg}{gray}{0.985}
\definecolor{boxborder}{gray}{0.68}
\newsavebox{\schemeboxsave}
\newenvironment{schemebox}[1]{%
  \par\medskip\noindent
  \begin{lrbox}{\schemeboxsave}%
  \begin{minipage}{0.95\linewidth}%
  \textbf{#1}\par\smallskip\small
}{%
  \end{minipage}%
  \end{lrbox}%
  \begin{center}%
  \setlength{\fboxsep}{8pt}%
  \setlength{\fboxrule}{0.6pt}%
  \fcolorbox{boxborder}{boxbg}{\usebox{\schemeboxsave}}%
  \end{center}%
  \par\medskip
}

\newcommand{\pstep}[1]{\par\smallskip\noindent\textbf{#1}\enspace}

\tikzset{
  stage/.style={
    draw=black!75, rounded corners=2pt, align=center, inner sep=4pt,
    minimum height=0.58cm, font=\footnotesize, line width=0.55pt
  },
  data/.style={stage, fill=blue!11},
  proc/.style={stage, fill=gray!14},
  chan/.style={stage, fill=orange!14},
  outbox/.style={stage, fill=green!14},
  focal/.style={stage, fill=yellow!28},
  warn/.style={stage, fill=red!9, draw=red!45},
  arr/.style={-{Latex[length=1.5mm,width=1.15mm]}, semithick, draw=black!80},
  darr/.style={-{Latex[length=1.5mm,width=1.15mm]}, semithick, dashed, draw=red!55!black},
  lbl/.style={font=\scriptsize, text=black!65},
  dimlbl/.style={font=\scriptsize, text=black!60, fill=white, inner sep=1pt}
}

\newcommand{\just}[1]{\tag*{\footnotesize\textnormal{(#1)}}}

\title{\textbf{A Fully Black-Box Separation of Key Agreement\\from Ideal Secret-Key Pseudorandom Codes}}

\author{{\rm Lizheng Wang}\\Shanghai Jiao Tong University \and {\rm Yunhao Wang}\\Yale University}

\date{}

\begin{document}
\maketitle
\thispagestyle{empty}

\newif\ifnotes
\notestrue
\definecolor{yunhaocolor}{rgb}{0.22, 0.16, 0.62}   
\definecolor{lizhengcolor}{rgb}{0.20, 0.29, 0.42}  
\ifnotes
  \newcommand{\yunhao}[1]{\dtcolornote[Yunhao]{yunhaocolor}{#1}}
  \newcommand{\lizheng}[1]{\dtcolornote[Lizheng]{lizhengcolor}{#1}}
  \newcommand{\todo}[1]{\dtcolornote[TODO:]{red}{#1}}
\else
  \newcommand{\yunhao}[1]{}
  \newcommand{\lizheng}[1]{}
  \newcommand{\todo}[1]{}
\fi

\newcommand{\E}{\mathbb{E}}
\newcommand{\N}{\mathbb{N}}
\newcommand{\R}{\mathbb{R}}
\newcommand{\poly}{\mathsf{poly}}
\newcommand{\negl}{\mathsf{negl}}
\newcommand{\TV}{\mathsf{TV}}
\newcommand{\Var}{\mathsf{Var}}
\newcommand{\corr}{\mathsf{corr}}
\newcommand{\supp}{\mathsf{supp}}
\newcommand{\dH}{d_{\mathsf{H}}}
\newcommand{\BSC}{\mathsf{BSC}}
\newcommand{\U}{\mathcal{U}}
\newcommand{\Ch}{\mathsf{Ch}}
\newcommand{\Gen}{\mathsf{Gen}}
\newcommand{\Enc}{\mathsf{Enc}}
\newcommand{\Dec}{\mathsf{Dec}}
\newcommand{\Read}{\mathsf{Read}}
\newcommand{\Find}{\mathsf{Find}}
\newcommand{\QBF}{\mathsf{QBF}}
\newcommand{\PSPACE}{\mathsf{PSPACE}}
\newcommand{\Break}{\mathsf{Break}}
\newcommand{\hist}{\mathbf{h}}
\newcommand{\ind}[1]{\mathbf{1}_{\{#1\}}}
\newcommand{\norm}[1]{\left\lVert #1 \right\rVert}
\newcommand{\abs}[1]{\left\lvert #1 \right\rvert}
\newcommand{\ip}[2]{\left\langle #1, #2 \right\rangle}

\newcommand{\sk}{\mathsf{sk}}
\newcommand{\pk}{\mathsf{pk}}
\newcommand{\Dist}{\mathcal{D}}

\newcommand{\Eve}{\mathcal{E}}

\begin{abstract}
A secret-key pseudorandom code (PRC) is a keyed error-correcting scheme in which any polynomial number of encodings are computationally indistinguishable from uniform.
Most known constructions rely on structured assumptions, such as LPN or LWE, that also imply public-key encryption (PKE), whereas Garg, Gunn, and Wang (TCC 2025) showed that black-box access to generic primitives, including PKE, cannot yield PRCs tolerating a constant fraction of noise. 
This raises the natural converse question of whether secret-key PRCs themselves imply public-key cryptography (Christ, 2026).

We resolve this question in the negative in the fully black-box model.
We construct an oracle under which secret-key PRCs tolerating a constant fraction of noise {exist}, yet key agreement (KA), and hence PKE, is impossible, thus showing that secret-key PRCs do not imply KA.
Our separation holds even for \emph{ideal} secret-key PRCs (Alrabiah et al., STOC 2025), a strictly stronger notion that remains secure against adversaries given access to both encoding and decoding.

The main technical challenge arises from the very property that makes PRCs useful: error correction.
To enable efficient decoding, our oracle supports approximate Hamming search in addition to exact lookup.
Therefore, two parties might exploit this approximate Hamming search to correlate their views by recovering the same hidden entry through different queries and establish a shared key.
Extending the impossibility results of Impagliazzo and Rudich (STOC 1989) and Barak and Mahmoody (CRYPTO 2009) to approximate Hamming search,
we show that a single fixed instantiation of our oracle defeats every PPT (even nonuniform) key-agreement protocol: each such protocol admits a passive eavesdropper that predicts the output bit almost as reliably as the two parties agree.

Under the same oracle, we further strengthen our secret-key PRC constructions across both functionality and security, 
and show that none of these stronger guarantees suffices to black-box imply key agreement and thus PKE.

\end{abstract}

\clearpage
\begingroup
\pagestyle{empty}
\setcounter{tocdepth}{2}
\fontsize{9.3pt}{10.5pt}\selectfont
\makeatletter
\renewcommand*\l@section[2]{\ifnum\c@tocdepth>\z@
  \addpenalty{-\@highpenalty}\addvspace{2.6pt}%
  {\bfseries\@dottedtocline{1}{0pt}{1.6em}{#1}{#2}}\fi}
\renewcommand*\l@part[2]{\addpenalty{-\@highpenalty}\addvspace{5pt}%
  {\normalsize\bfseries\@dottedtocline{-1}{0pt}{1.8em}{#1}{#2}}}
\makeatother
\tableofcontents
\clearpage
\endgroup
\pagenumbering{arabic}

\section{Introduction}
\label{sec:intro}

A \emph{pseudorandom code} (PRC)~\cite{CG24} is a keyed error-correcting scheme in which any polynomial number of codewords appear computationally indistinguishable from uniform to an adversary without the key.
In other words, a secret-key PRC behaves like a symmetric-key encryption scheme with pseudorandom ciphertexts, except that decoding still succeeds even after the transmitted codeword is corrupted.
Unless otherwise specified, a PRC is expected to tolerate a constant fraction of noise.
Originally introduced by Christ and Gunn~\cite{CG24} to build undetectable watermarks for generative models, PRCs have since found broader applications across cryptography.

A natural structural question is where secret-key PRCs sit in Impagliazzo's hierarchy, and in particular how they relate to public-key cryptography.
On the one hand, public-key PRCs immediately yield public-key encryption (PKE). Even in the secret-key setting, most known constructions rely on structured assumptions such as variants of LPN, planted-XOR, McEliece-type assumptions, permuted puzzles, or LWE~\cite{CG24,GG25,CGGMW25,Lee26,Chr26}. Many of these assumptions imply PKE, and techniques developed for PRCs have even led to new PKE schemes~\cite{DJK+26,DFV26}.
On the other hand, Golowich and Moitra~\cite[Thm.~3.2]{GM24} construct a secret-key zero-bit substitution PRC from local weak PRFs, an assumption not known to imply PKE.

Meanwhile, in the opposite direction, Garg, Gunn, and Wang~\cite{GGW25} proved that generic primitives, including one-way functions, trapdoor permutations, and even PKE, cannot be used in a black-box way to build PRCs that tolerate a constant fraction of random errors.
This leaves open a fundamental question: do secret-key PRCs lie in Cryptomania, or are they black-box incomparable with public-key cryptography~\cite{Chr26}?
In this paper, we ask whether secret-key PRCs can even imply key agreement, a weaker primitive than PKE.
\begin{quote}
\centering
\emph{Can one construct key agreement from secret-key pseudorandom codes in a fully black-box way?}
\end{quote}

\subsection{The Core Separation}
\label{sec:contributions}
We answer this question in the negative by constructing a single oracle $\Gamma$ that supports secret-key PRCs while defeating every PPT (even nonuniform) key-agreement protocol.\footnote{Throughout, protocols, adversaries, and oracle queries are classical. Crucially, $\Gamma$ is a \emph{single fixed} oracle chosen once and for all (rather than averaged over a random oracle), so it rules out even nonuniform PPT protocols whose polynomial-length advice---equivalently, a polynomial-size $\Gamma$-circuit family---may depend arbitrarily on $\Gamma$.}
To support a PRC, $\Gamma$ stores random codebooks accessible via two operations: \emph{exact lookup}, which lets the encoder fetch fresh random codewords, and \emph{approximate Hamming search}, which lets the decoder recover a nearby codeword despite noise.
However, any key-agreement protocol can use approximate search as well: unlike in a plain random oracle, where two parties can share hidden information only by querying the exact same address~\cite{IR89,BM09}, approximate search lets them recover the same hidden entry through \emph{different} queries, breaking standard eavesdropping proofs.
Overcoming this obstacle yields our core separation (formalized in \cref{thm:main}):

\begin{informalthm}[Core separation]
\label{infthm:main}
There is no fully black-box construction of key agreement (or PKE) from ideal secret-key zero-bit PRCs\footnote{A \emph{zero-bit} PRC carries no message (the receiver simply detects corrupted codewords). \emph{Ideal security}~\cite{AACDG25} (in the standalone secret-key model, without key compromise or universal composability~\cite{Cao26}) strengthens standard pseudorandomness by remaining secure against adversaries with access to both encoding and decoding, which only makes our separation stronger.} tolerating arbitrary substitutions up to any constant error fraction $p < 1/2$.
\end{informalthm}

Note that even a zero-bit \emph{public-key} PRC immediately yields PKE: one encrypts $1$ as a fresh codeword $\Enc(pk)$ and $0$ as a uniform random string. Moreover, hiding $pk$ turns any public-key PRC into a standard secret-key PRC, so \cref{infthm:main} yields a strict black-box separation between standard secret-key and public-key PRCs.

Combining our forward separation with the reverse barrier of Garg, Gunn, and Wang~\cite{GGW25} places secret-key PRCs tolerating a constant fraction of errors and PKE in black-box incomparable regimes (formalized in \cref{cor:incomp}).

\begin{informalcor}[Incomparability with PKE]
\label{infcor:incomp}
For any constant $0 < p < 1/2$, secret-key PRCs tolerating a $p$-fraction of substitutions and PKE are fully black-box incomparable: neither implies the other in a fully black-box way.\footnote{Formalized in \cref{cor:incomp}: our forward separation holds in the fixed-oracle and standard RTV~\cite{RTV04} models, while the reverse direction follows from~\cite{GGW25} in the distributed crypto-oracle model of~\cite{LMW25} (\cref{def:dist-prc}), where security is defined in a single joint draw over the random oracle and internal coins.}
\end{informalcor}


\subsection{Does a Stronger PRC Suffice?}
\label{sec:intro-stronger}

Since a zero-bit PRC only supports detection, a natural question is whether a black-box construction of key agreement could exploit stronger secret-key PRC guarantees, including encoding multi-bit messages, achieving deterministic worst-case unique decoding, or handling insertions and deletions.
We show that none of these stronger functionalities suffices (formalized in \cref{thm:strong}):

\begin{informalthm}[Stronger separations]
\label{infthm:strong}
There is still no fully black-box construction of key agreement (or PKE) even from:
\begin{itemize}[leftmargin=1.8em]
    \item
    positive-rate ideal PRCs with randomized decoding against oblivious substitutions\footnote{Following~\cite{CG24,Chr26}, an \emph{oblivious} channel may inspect the transmitted codeword and introduce an arbitrary pattern of up to a $p$-fraction of bit flips, but is independent of the secret key---in contrast to worst-case unique decoding, which must succeed on every corruption in the Hamming ball even given the key; see \cref{rem:quarter-barrier} for the relation to the $1/4$ barrier of~\cite[\S2.3--\S2.4]{AACDG25}}. up to any constant error fraction $p < 1/2$;
    \item
    positive-rate ideal PRCs with deterministic worst-case unique decoding up to the Plotkin bound $p < 1/4$;\footnote{By the Plotkin bound~\cite{Plotkin60}, $p < 1/4$ is the highest error fraction achievable by any positive-rate binary code with worst-case unique decoding.}
    \item
    universal PRCs with standard pseudorandomness carrying any $o(n)$ message bits over every fixed memoryless random edit channel, including insertions, deletions, and bit flips.\footnote{A \emph{universal} code uses one algorithm across every fixed channel in~\cite{CG24,WY26} (\cref{sec:stochastic-def}) without knowing its parameters. Because this includes the binary symmetric channel for every crossover probability $f < 1/2$, Fano's inequality forces the message length to be $o(n)$, and our construction achieves every polynomial-time computable $o(n)$.}
\end{itemize}
\end{informalthm}

All three PRC families in~\cref{infthm:strong}, together with the zero-bit PRC of~\cref{infthm:main}, coexist under the same fixed oracle $\Gamma$.
However, these constructions in $\Gamma$ achieve only \emph{subexponential} security, resisting adversaries of size $2^{\Omega(n^\alpha)}$ for a constant $0 < \alpha < 1$.
A natural question is whether a fully black-box construction of key agreement can instead rely on an \emph{exponentially} secure PRC.
We show that the answer remains negative:

\begin{informalcor}[Exponential security]
\label{infcor:exp}
For any fixed error fraction, our separations for the zero-bit PRC of~\cref{infthm:main} and both positive-rate ideal substitution PRCs of~\cref{infthm:strong} continue to hold even with exponential ideal security $2^{\Omega(n)}$.
\end{informalcor}

Concretely, for any fixed error fraction $p$, reparameterizing $\Gamma$ yields an oracle $\Gamma_p$ supporting $2^{\Omega(n)}$ ideal security without enabling key agreement (\cref{cor:exp-sec}).
Moreover, we can combine {such per-fraction} oracles into a single oracle $\Gamma_{\mathrm{tag}}$ that simultaneously supports exponential security for all three substitution families: the zero-bit PRC of \cref{infthm:main} and the first two bullets of \cref{infthm:strong}, alongside the subexponential universal edit PRCs (\cref{cor:tagged-world}).
This leaves an obvious question: could upgrading the \emph{third} family, i.e., the universal PRCs for random edit channels, to exponential security enable key agreement?
We show that this loophole cannot arise: unlike fixed-fraction codes, a \emph{single} code has to tolerate every fixed bit-flip probability $f < 1/2$,
and this requirement rules out exponential security (formalized in \cref{prop:univ-limit}):

\begin{informalthm}[Barrier for universal codes]
\label{infthm:univ-limit}
Under any oracle, no stateless binary secret-key PRC can achieve exponential security if the same code must tolerate every fixed binary symmetric channel with bit-flip probability $f < 1/2$.
\end{informalthm}

In short, we show that secret-key PRCs are fully black-box incomparable with public-key cryptography: deriving PKE from them {cannot be achieved by fully black-box techniques}, while lightweight secret-key PRCs from symmetric assumptions~\cite{GM24} remain possible.

\subsection{Related Work}
\label{sec:related}

\paragraph{Pseudorandom codes.}
Christ and Gunn~\cite{CG24} introduced PRCs along with majority expansion for random deletion and substitution channels, which Wang and Yasunaga~\cite{WY26} later extended to memoryless channels with insertions. Subsequent constructions rely on a variety of computational assumptions~\cite{GG25,GM24,CGGMW25,HLMZ26,Lee26}; we refer the reader to~\cite{Chr26} for a broader survey of PRCs. Standalone ideal PRCs were formalized by Alrabiah et al.~\cite{AACDG25}. Lu and Silbak~\cite[\S8.1]{Chr26} give a generic transformation from adaptively $(p+\varepsilon)$-robust zero-bit PRCs to $p$-robust ideal zero-bit PRCs (achieving ideal security for every constant $p < 1/2$). Cao~\cite{Cao26} studies the universal composability of PRCs under adaptive corruption and identifies a separate barrier to public verification for public-key PRCs; we focus on standalone ideal security. Also related in motivation, Vaikuntanathan and Zamir~\cite{VZ26} construct pseudorandom noise-resilient key exchange from structured assumptions (including sparse-secret LPN) for undetectable agent communication, and rule out fully public PRCs (with both public encoding and public decoding) achieving vanishing decoding error under constant binary symmetric bit-flip probability.

\paragraph{Black-box separations.}
Our framework follows Reingold, Trevisan, and Vadhan~\cite{RTV04} and Baecher, Brzuska, and Fischlin~\cite{BBF13}, extending the random-oracle key-agreement separations of Impagliazzo and Rudich~\cite{IR89} and Barak and Mahmoody~\cite{BM09} from exact lookup to approximate Hamming search. Recent key-agreement separations for constrained PRFs and related identity-based primitives~\cite{BDM25,Lan25} address correlations between distinct oracle queries induced by the consistency requirements of constrained evaluation. In our setting, approximate search ($\Find$) instead creates \emph{geometric} constraints: even a single unsuccessful search constrains every non-excluded entry of a group to lie \emph{outside} a specified Hamming ball, while overlapping balls allow parties to correlate without sharing a query address.

Finally, prior PRC separations~\cite{GGW25,DMR25,DMR26} work in the \emph{opposite} direction, ruling out black-box constructions of PRCs tolerating a constant fraction of random errors from crypto oracles~\cite{LMW25}, local oracles, or quantum random oracles. Most closely related technically, D\"ottling, Koppula, Rajasree, and Rohrbach~\cite{DKRR26} study black-box robust combiners for PRCs and PKE with pseudorandom ciphertexts: their random PRC oracle likewise uses a keyed random codebook with a Hamming-ball membership decoder and volume-based sparsity bounds~\cite[Def.~4.2, Lem.~5.5]{DKRR26}, and separately their PKE-combiner lower bound in the sparse-ciphertext regime employs an Impagliazzo--Rudich-style intersection-learning and posterior-switching argument for random injective PKE oracles~\cite[App.~C]{DKRR26}. Our setting, however, requires ruling out arbitrary interactive key-agreement protocols directly under approximate Hamming search---where $\Find$ returns matching rows with explicit exclusions and constrains undisclosed entries across entire Hamming balls---and lifting the separation against all PPT (even nonuniform) protocols to a single fixed oracle supporting ideal and positive-rate secret-key PRCs (as well as exponentially secure substitution PRCs under the tagged oracle $\Gamma_{\mathrm{tag}}$).
\subsection{Organization}
\label{sec:organization}

\Cref{sec:overview} gives a self-contained technical overview of our proof strategy, and \cref{sec:model} states the formal definitions and core separation theorem. Part~\ref{part:core} proves the core separation by constructing the zero-bit code (\cref{sec:oracle-zerobit}) and ruling out key agreement under the same oracle (\cref{sec:ka}). Part~\ref{part:stronger} then upgrades the PRC constructions in the same oracle (\cref{sec:multibit}) and analyzes exponential security and its limits (\cref{sec:exponential}), with deferred framework details and proofs in the appendices.

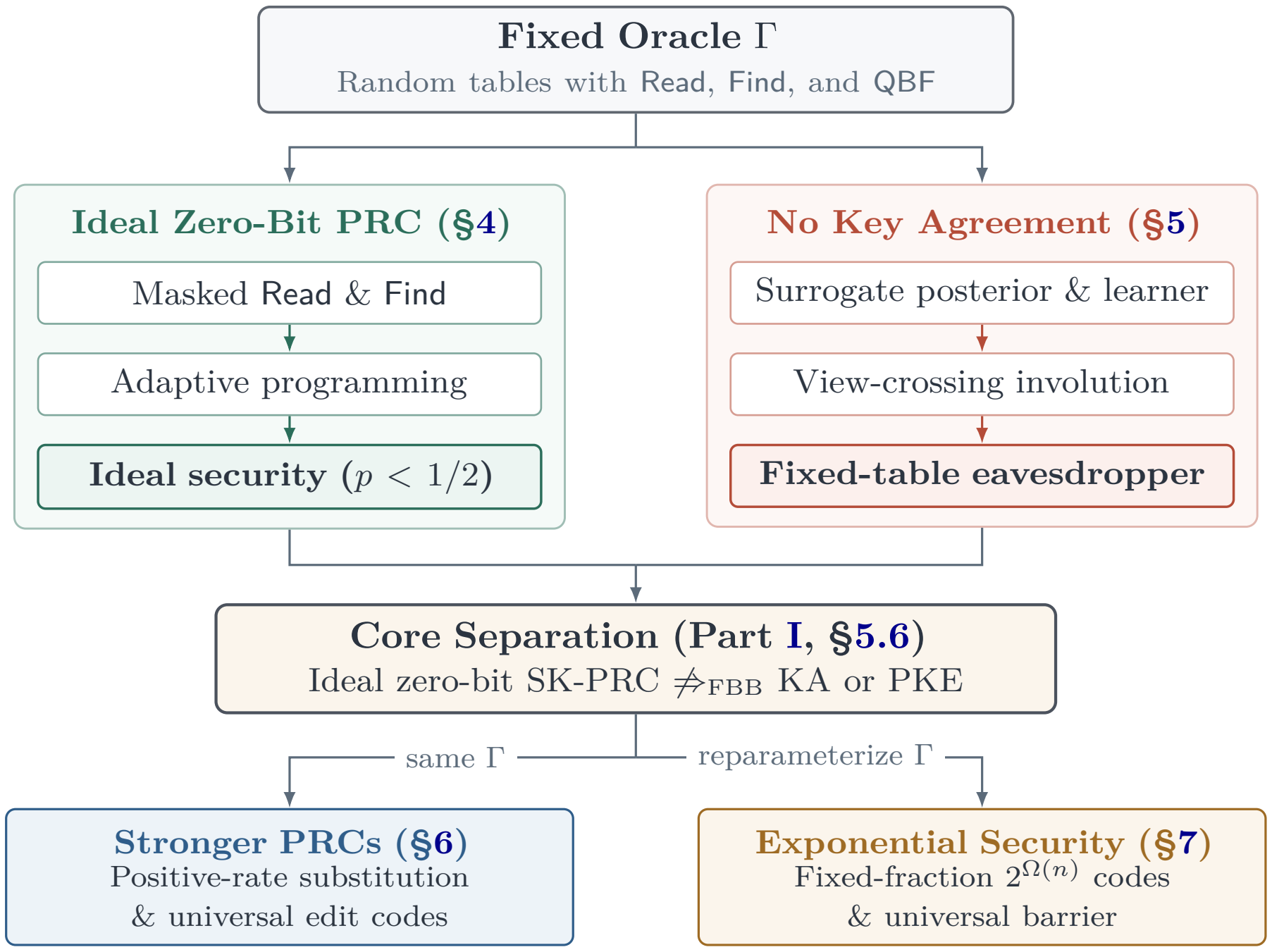
\begin{figure}[htb]
\centering
\definecolor{ink}{HTML}{2B3440}
\definecolor{slate}{HTML}{5C6B7A}
\definecolor{bggray}{HTML}{F7F8FA}
\definecolor{steel}{HTML}{2F5D8A}
\definecolor{steelfill}{HTML}{EDF3F8}
\definecolor{sage}{HTML}{2B6E5B}
\definecolor{sagefill}{HTML}{ECF5F2}
\definecolor{clay}{HTML}{B44C38}
\definecolor{clayfill}{HTML}{FCF0ED}
\definecolor{ochre}{HTML}{9E6B24}
\definecolor{ochrefill}{HTML}{FBF5EC}
\begin{tikzpicture}[
  text=ink,
  mapstep/.style={
    draw=slate!60, rounded corners=2pt, align=center, inner xsep=6pt, inner ysep=4pt,
    minimum height=0.58cm, text width=4.3cm, font=\footnotesize, line width=0.5pt
  },
  extbox/.style={
    rounded corners=2.5pt, align=center, inner xsep=6pt, inner ysep=5pt,
    minimum height=0.92cm, text width=4.9cm, font=\footnotesize, line width=0.6pt
  }
]
  \node[data, draw=ink!75, fill=bggray, rounded corners=3pt, line width=0.7pt,
        text width=6.8cm, minimum height=0.82cm, font=\small] (world) at (0, 0)
    {\textbf{Fixed Oracle $\Gamma$}\\[-1pt]
     {\scriptsize\color{slate} Random tables with $\Read$, $\Find$, and $\QBF$}};

  \node[font=\footnotesize\bfseries, text=sage, align=center,
        text width=4.3cm, inner ysep=1pt, anchor=north]
    (ltitle) at (-3.25, -1.35) {Ideal Zero-Bit PRC (\S\ref{sec:oracle-zerobit})};
  \node[mapstep, fill=white, draw=sage!60, below=0.14cm of ltitle] (l1)
    {Masked $\Read$ \& $\Find$};
  \node[mapstep, fill=white, draw=sage!60, below=0.26cm of l1] (l2)
    {Adaptive programming};
  \node[mapstep, fill=sagefill, draw=sage, line width=0.65pt, below=0.26cm of l2] (l3)
    {\textbf{Ideal security ($p < 1/2$)}};

  \node[font=\footnotesize\bfseries, text=clay, align=center,
        text width=4.3cm, inner ysep=1pt, anchor=north]
    (rtitle) at (3.25, -1.35) {No Key Agreement (\S\ref{sec:ka})};
  \node[mapstep, fill=white, draw=clay!55, below=0.14cm of rtitle] (r1)
    {Surrogate posterior \& learner};
  \node[mapstep, fill=white, draw=clay!55, below=0.26cm of r1] (r2)
    {View-crossing involution};
  \node[mapstep, fill=clayfill, draw=clay, line width=0.65pt, below=0.26cm of r2] (r3)
    {\textbf{Fixed-table eavesdropper}};

  \begin{scope}[on background layer]
    \node[draw=sage!45, fill=sagefill!55, rounded corners=3pt, line width=0.55pt,
          inner xsep=6pt, inner ysep=5pt, fit=(ltitle)(l1)(l2)(l3)] (prcZone) {};
    \node[draw=clay!40, fill=clayfill!55, rounded corners=3pt, line width=0.55pt,
          inner xsep=6pt, inner ysep=5pt, fit=(rtitle)(r1)(r2)(r3)] (kaZone) {};
  \end{scope}

  \draw[arr, draw=sage] (l1.south) -- (l2.north);
  \draw[arr, draw=sage] (l2.south) -- (l3.north);
  \draw[arr, draw=clay] (r1.south) -- (r2.north);
  \draw[arr, draw=clay] (r2.south) -- (r3.north);

  \coordinate (forkY) at ($(world.south)!0.48!(prcZone.north)$);
  \draw[semithick, draw=slate] (world.south) -- (world.south |- forkY);
  \draw[arr, draw=slate] (world.south |- forkY) -| (prcZone.north);
  \draw[arr, draw=slate] (world.south |- forkY) -| (kaZone.north);

  \node[focal, draw=ink!85, fill=ochrefill, rounded corners=3pt, line width=0.8pt,
        text width=7.6cm, minimum height=0.76cm, font=\small, anchor=north] (sep)
        at ($(prcZone.south)!0.5!(kaZone.south) + (0, -0.70cm)$)
    {\textbf{Core Separation (Part~\ref{part:core}, \S\ref{sec:core-proof})}\\[-1pt]
     {\footnotesize Ideal zero-bit SK-PRC $\not\Rightarrow_{\mathrm{FBB}}$ KA or PKE}};

  \coordinate (mergeY) at ($(prcZone.south)!0.48!(sep.north)$);
  \draw[semithick, draw=slate] (prcZone.south) |- (mergeY -| sep.north);
  \draw[semithick, draw=slate] (kaZone.south)  |- (mergeY -| sep.north);
  \draw[arr, draw=slate] (mergeY -| sep.north) -- (sep.north);

  \node[extbox, draw=steel, fill=steelfill, anchor=north] (strong)
        at ($(sep.south) + (-3.25cm, -0.88cm)$)
    {\textbf{\color{steel}Stronger PRCs (\S\ref{sec:multibit})}\\[-1pt]
     {\scriptsize Positive-rate substitution\\[-1pt] \& universal edit codes}};
  \node[extbox, draw=ochre, fill=ochrefill, anchor=north] (expsec)
        at ($(sep.south) + (3.25cm, -0.88cm)$)
    {\textbf{\color{ochre}Exponential Security (\S\ref{sec:exponential})}\\[-1pt]
     {\scriptsize Fixed-fraction $2^{\Omega(n)}$ codes\\[-1pt] \& universal barrier}};

  \coordinate (extY) at ($(sep.south)!0.46!(strong.north)$);
  \draw[semithick, draw=slate] (sep.south) -- (sep.south |- extY);
  \draw[arr, draw=slate] (sep.south |- extY) -| (strong.north);
  \draw[arr, draw=slate] (sep.south |- extY) -| (expsec.north);
  \node[dimlbl, text=slate, inner xsep=3pt] at ($(sep.south |- extY)!0.52!(extY -| strong.north)$) {same $\Gamma$};
  \node[dimlbl, text=slate, inner xsep=3pt] at ($(sep.south |- extY)!0.52!(extY -| expsec.north)$) {reparameterize $\Gamma$};
\end{tikzpicture}
\caption{High-level map of the paper. Part~\ref{part:core} fixes a single approximate-search oracle $\Gamma$ supporting an ideal zero-bit PRC (\S\ref{sec:oracle-zerobit}) while ruling out key agreement (\S\ref{sec:ka}), yielding the core separation (\S\ref{sec:core-proof}). Part~\ref{part:stronger} extends this separation to positive-rate and universal edit PRCs in the same $\Gamma$ (\S\ref{sec:multibit}), and reparameterizes $\Gamma$ to achieve exponential security at any fixed error fraction, alongside an oracle-independent barrier for universal codes (\S\ref{sec:exponential}).}
\label{fig:architecture}
\end{figure}

\section{Technical Overview}
\label{sec:overview}

In this section, we give an informal overview of our proof (illustrated in \cref{fig:architecture}).
We begin with the core separation of Part~\ref{part:core}, which separates key agreement from an ideal zero-bit secret-key PRC relative to a \emph{single fixed oracle} $\Gamma$ (\cref{thm:main}).
In \cref{sec:ov-oracle}, we motivate and define $\Gamma$, which equips a random codebook with approximate Hamming search so that a receiver can efficiently locate corrupted codewords; in \cref{sec:ov-zerobit}, we construct our ideal zero-bit PRC from $\Gamma$ and sketch its security proof.
In \cref{sec:ov-obstacle,sec:ov-crossing,sec:ov-fixed}, we then rule out all PPT (even nonuniform) key-agreement protocols relative to $\Gamma$, overcoming the two main obstacles posed by approximate search: negative constraints over exponentially many undisclosed entries and correlation across different queries.
Lastly, \cref{sec:ov-prcs} outlines Part~\ref{part:stronger}, which strengthens our core separation to richer PRC families---including positive-rate, worst-case unique-decoding, universal edit, and exponentially secure PRCs---and establishes the oracle-independent barrier for universal codes.

\subsection{The Approximate-Search Oracle}
\label{sec:ov-oracle}

How do we design an oracle that supports a secret-key PRC without also enabling key agreement?
A natural first attempt is a plain random oracle storing a random codebook: encoding simply reads a fresh random row, and key agreement is impossible by Impagliazzo--Rudich and Barak--Mahmoody~\cite{IR89,BM09}.
The obstacle is decoding: given a noisy $u$-bit codeword at Hamming distance $0.49u$, the receiver has no efficient way to find the matching row among exponentially many candidates.

To overcome this, our oracle $\Gamma = (\Read, \Find, \QBF)$ exposes three public interfaces:
\emph{exact lookup} ($\Read$) for encoding fresh codewords,
\emph{approximate Hamming search} ($\Find$) for decoding noisy codewords, and
a \emph{table-independent $\PSPACE$ gate} ($\QBF$) to assist the passive eavesdropper \emph{Eve} in breaking key agreement.
Specifically, building on~\cite{DKRR26}, we partition each random codebook into \emph{groups} indexed by a label $v$ and let $\Find$ return a nearby \emph{row} inside a specified group (rather than only a membership bit, as in~\cite[Def.~4.2]{DKRR26}).
Thus, a receiver holding the secret label $v$ can decode efficiently, whereas an adversary without $v$ cannot search that group.
We further let $\Find$ accept an explicit \emph{exclusion list} $\Lambda$ of row indices to ignore.
Looking ahead, the exclusion list enables the passive eavesdropper \emph{Eve} to make steady progress when breaking key agreement.
Finally, as in~\cite{IR89,BM09}, $\QBF$ allows Eve to compute posterior probabilities over candidate views of Alice and Bob in polynomial time, while having no access to the random tables (so it reveals nothing about unqueried rows and cannot help break the PRC).

Concretely, $\Gamma$ is built from an infinite collection of independent random functions (tables) $F = \{F_u\}_{u \ge 1}$, one for each row with bit-length $u \ge 1$, which we call \emph{level} $u$.
Let $\U_m$ denote the uniform distribution on $\{0,1\}^m$.
Each level $u$ is parameterized by a label length $h_u$ and a maximum search radius $r_u$.
Table $F_u$ is partitioned into $2^{h_u}$ groups $(u, v)$ indexed by a \emph{group label} $v \in \{0,1\}^{h_u}$, and each group holds $2^{h_u}$ independent uniform rows $F_u(v, \iota) \sim \U_u$ indexed by a \emph{row index} $\iota \in \{0,1\}^{h_u}$.
The three public gates act as follows:
\begin{itemize}
    \item
    $\Read(1^u, v, \iota)$: returns the row $F_u(v, \iota)$;
    
    \item 
    $\Find(1^u, v, y, j, \Lambda)$: scans group $(u, v)$ and returns the lexicographically first pair $(\iota, F_u(v, \iota))$ with $\iota \notin \Lambda$ and Hamming distance $\dH(F_u(v, \iota), y) \le j \le r_u$ (or $\perp$ if none exists);

    \item 
    $\QBF$: a table-independent $\PSPACE$ oracle that evaluates quantified Boolean formulas on explicit inputs without accessing $F$.

\end{itemize}

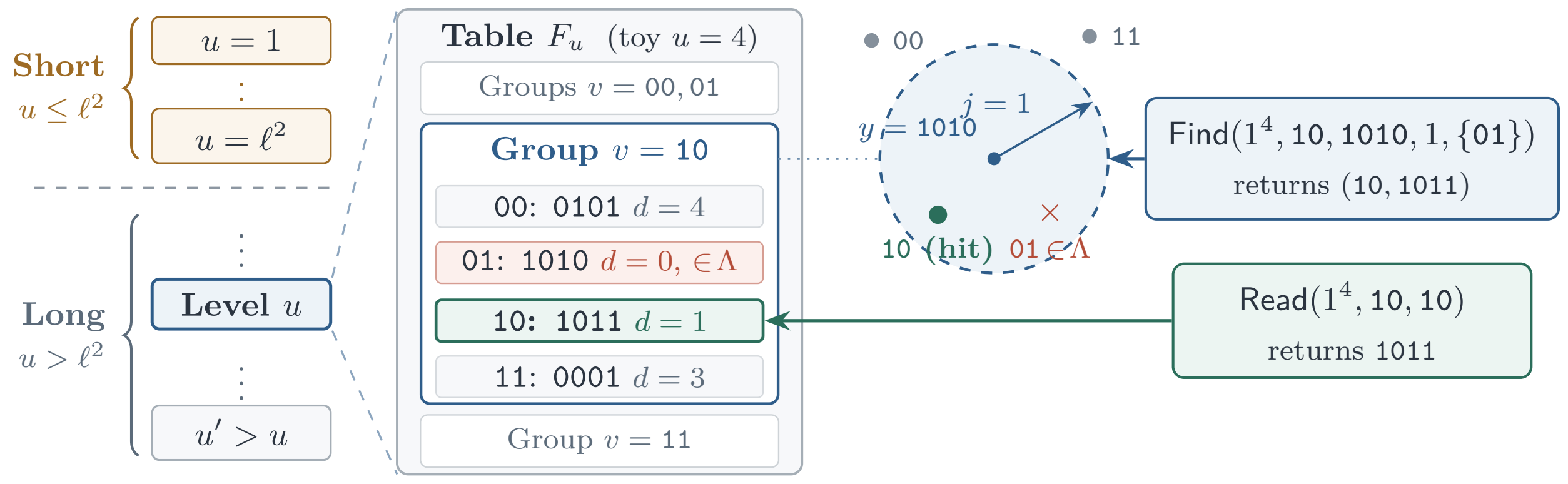
\begin{figure}[tbp]
\centering
\definecolor{ink}{HTML}{2B3440}
\definecolor{slate}{HTML}{5C6B7A}
\definecolor{bggray}{HTML}{F7F8FA}
\definecolor{steel}{HTML}{2F5D8A}
\definecolor{steelfill}{HTML}{EDF3F8}
\definecolor{sage}{HTML}{2B6E5B}
\definecolor{sagefill}{HTML}{ECF5F2}
\definecolor{clay}{HTML}{B44C38}
\definecolor{clayfill}{HTML}{FCF0ED}
\definecolor{ochre}{HTML}{9E6B24}
\definecolor{ochrefill}{HTML}{FBF5EC}
\resizebox{\linewidth}{!}{%
\begin{tikzpicture}[
  >=Stealth,
  text=ink,
  slab/.style={
    draw=#1, fill=#1fill, rounded corners=2pt,
    minimum width=1.72cm, minimum height=0.40cm,
    align=center, font=\footnotesize, line width=0.55pt
  },
  row/.style={
    draw=slate!25, fill=bggray, rounded corners=1.5pt,
    minimum width=3.15cm, minimum height=0.40cm,
    inner xsep=5pt, inner ysep=1pt, font=\footnotesize, align=left
  },
  pill/.style={
    draw=#1, fill=#1fill, rounded corners=3pt, line width=0.7pt,
    minimum width=3.45cm, inner xsep=6pt, inner ysep=5pt,
    align=center, font=\footnotesize
  }
]

\node[slab=ochre] (s1) at (2.05, 4.66) {$u = 1$};
\node[font=\footnotesize, text=ochre] at (2.05, 4.20) {$\vdots$};
\node[slab=ochre] (sL) at (2.05, 3.74) {$u = \ell^2$};

\draw[decorate, decoration={brace, amplitude=4pt}, ochre, line width=0.7pt]
  (1.06, 3.52) -- (1.06, 4.88)
  node[midway, left=5pt, align=right, font=\footnotesize, text=ochre]
  {\textbf{Short}\\{\scriptsize $u \le \ell^2$}};

\draw[dashed, line width=0.6pt, slate!70] (0.05, 3.24) -- (3.00, 3.24);

\node[font=\footnotesize, text=slate] at (2.05, 2.74) {$\vdots$};
\node[slab=steel, line width=0.85pt, minimum height=0.48cm]
  (lvlU) at (2.05, 2.12) {\textbf{Level $u$}};
\node[font=\footnotesize, text=slate] at (2.05, 1.46) {$\vdots$};
\node[draw=slate!55, fill=bggray, rounded corners=2pt, minimum width=1.72cm,
      minimum height=0.40cm, font=\footnotesize, line width=0.55pt]
  (lLast) at (2.05, 0.88) {$u' > u$};

\draw[decorate, decoration={brace, amplitude=4pt}, slate, line width=0.7pt]
  (1.06, 0.66) -- (1.06, 2.98)
  node[midway, left=5pt, align=right, font=\footnotesize, text=slate]
  {\textbf{Long}\\{\scriptsize $u > \ell^2$}};

\draw[dashed, steel!55, line width=0.55pt] (lvlU.north east) -- (3.55, 4.96);
\draw[dashed, steel!55, line width=0.55pt] (lvlU.south east) -- (3.55, 0.48);

\filldraw[fill=bggray, draw=slate!55, rounded corners=3pt, line width=0.65pt]
  (3.55, 0.48) rectangle (7.45, 4.96);
\node[font=\footnotesize, text=ink] at (5.50, 4.68)
  {\textbf{Table $F_u$} \;{\scriptsize (toy $u=4$)}};

\node[draw=slate!30, fill=white, rounded corners=2pt, minimum width=3.45cm,
      minimum height=0.36cm, font=\scriptsize, text=slate]
  at (5.50, 4.20) {Groups $v = \texttt{00}, \texttt{01}$};

\filldraw[fill=white, draw=steel, rounded corners=2.5pt, line width=0.75pt]
  (3.78, 1.16) rectangle (7.22, 3.86);
\node[font=\footnotesize\bfseries, text=steel] at (5.50, 3.59)
  {Group $v = \texttt{10}$};

\node[row] (r00) at (5.50, 3.06)
  {\texttt{00}: \texttt{0101} \hfill {\scriptsize\color{slate}$d=4$}};
\node[row, fill=clayfill, draw=clay!55] (r01) at (5.50, 2.52)
  {\texttt{01}: \texttt{1010} \hfill {\scriptsize\color{clay}$d=0,\,\in\!\Lambda$}};
\node[row, fill=sagefill, draw=sage, line width=0.8pt] (rStar) at (5.50, 1.96)
  {\textbf{\texttt{10}: \texttt{1011}} \hfill {\scriptsize\bfseries\color{sage}$d=1$}};
\node[row] (r11) at (5.50, 1.42)
  {\texttt{11}: \texttt{0001} \hfill {\scriptsize\color{slate}$d=3$}};

\node[draw=slate!30, fill=white, rounded corners=2pt, minimum width=3.45cm,
      minimum height=0.36cm, font=\scriptsize, text=slate]
  at (5.50, 0.80) {Group $v = \texttt{11}$};

\filldraw[fill=steelfill, draw=steel, dashed, line width=0.75pt]
  (9.30, 3.52) circle (1.10cm);

\fill[steel] (9.30, 3.52) circle (1.8pt);
\node[font=\scriptsize\bfseries, text=steel, above left=1pt] at (9.30, 3.52)
  {$y=\texttt{1010}$};
\draw[->, steel, line width=0.6pt]
  (9.30, 3.52) -- ++(30:1.10cm)
  node[midway, above left=-1pt, font=\scriptsize, text=steel] {$j=1$};

\fill[sage] (8.76, 2.98) circle (2.5pt);
\node[font=\scriptsize\bfseries, text=sage, below=1pt] at (8.76, 2.95)
  {\texttt{10} (hit)};

\node[font=\footnotesize\bfseries, text=clay] at (9.84, 3.00) {$\times$};
\node[font=\scriptsize, text=clay, below=1pt] at (9.84, 2.94)
  {\texttt{01}\,$\in\!\Lambda$};

\fill[slate!75] (8.12, 4.66) circle (2pt);
\node[font=\scriptsize, text=slate, right=2pt] at (8.12, 4.66) {\texttt{00}};

\fill[slate!75] (10.22, 4.70) circle (2pt);
\node[font=\scriptsize, text=slate, right=2pt] at (10.22, 4.70) {\texttt{11}};

\draw[dotted, steel!70, line width=0.65pt] (7.22, 3.52) -- (8.20, 3.52);

\node[pill=steel] (findGate) at (12.75, 3.52)
  {\textbf{$\Find(1^4,\texttt{10},\texttt{1010},1,\{\texttt{01}\})$}\\[2pt]
   {\scriptsize returns $(\texttt{10}, \texttt{1011})$}};

\node[pill=sage] (readGate) at (12.75, 1.96)
  {\textbf{$\Read(1^4,\texttt{10},\texttt{10})$}\\[2pt]
   {\scriptsize returns $\texttt{1011}$}};

\draw[->, line width=0.9pt, steel] (findGate.west) -- (10.40, 3.52);
\draw[->, line width=0.9pt, sage]  (readGate.west) -- (rStar.east);

\end{tikzpicture}%
}
\caption{Illustration of the random tables $F = \{F_u\}_{u \ge 1}$ and the table-query gates $\Read$ and $\Find$.
Left: infinite stack of levels $u \ge 1$, split at $u = \ell^2$ ($\ell = \lceil\log\lambda\rceil$) into short levels (read upfront by Eve) and long levels (sparse).
Center: zooming into a level via a toy example ($u = 4$, $h_u = 2$, taking $r_u = 1$ for illustration), table $F_u$ partitions into $4$ groups of $4$ uniform $4$-bit rows, illustrated alongside the radius-$1$ Hamming ball around $y = \texttt{1010}$ in group $v = \texttt{10}$.
Right: $\Read$ fetches a single row directly, while $\Find$ skips the excluded index $\texttt{01} \in \Lambda$ (despite distance $0$) and returns the first eligible match $(\texttt{10}, \texttt{1011})$.}
\label{fig:oracle-structure}
\end{figure}

When analyzing key agreement at security parameter $\lambda$, Alice and Bob may query tables at any level $u$.
We therefore split the levels at a cutoff $u = \ell^2$ (where $\ell = \lceil \log \lambda \rceil$) into short and long levels.
Looking ahead, this partition facilitates our proof that key agreement is impossible relative to $\Gamma$.
Roughly speaking, on \emph{short levels} ($u \le \ell^2$), accidental collisions are non-negligible, but all short tables combined are small enough ($\poly(\lambda)$ bits) for Eve to read completely upfront---eliminating all hidden entries so Alice and Bob cannot hide secrets there.
On \emph{long levels} ($u > \ell^2$), {as $u$ grows,} the tables become far too large to read in full (which also gives our PRC strong security), {while already for every $u > \ell^2$} the expected number of accidental matches in a fresh group (the \emph{search sparsity} $\delta_u$) becomes negligible in $\lambda$, allowing Eve to safely ignore unopened rows without downloading the tables.
\Cref{fig:oracle-structure} illustrates the full layout of $\Gamma$ and this short/long split.

\subsection{The Zero-Bit PRC}
\label{sec:ov-zerobit}

A zero-bit PRC at codeword length $u$ only needs to decide whether a received string is a corrupted codeword.
We set the secret key to $\sk = (v, \mu)$, where $v \sim \U_{h_u}$ is a secret group label and $\mu \sim \U_u$ is a secret mask.
To encode, the sender draws a fresh index $\iota \sim \U_{h_u}$ and masks the corresponding row $F_u(v,\iota)$; to decode a received word $y \in \{0,1\}^u$ at error radius $j \le r_u$, the receiver computes $y \oplus \mu$ and asks $\Find$ whether any row in group $(u, v)$ lies within Hamming distance $j$ of it:
\[
  \begin{aligned}
    \Enc(\sk)    &= \Read(1^u,v,\iota) \oplus \mu = F_u(v,\iota) \oplus \mu,\\
    \Dec(\sk,y)  &= \ind{\Find(1^u,v,y\oplus\mu,j,\emptyset) \ne \perp}.
  \end{aligned}
\]

\paragraph{Correctness and soundness.}
For correctness, if at most $j$ bits of $\Enc(\sk)$ are flipped, the unmasked word $y \oplus \mu$ still lies within Hamming distance $j$ of the original row $F_u(v,\iota)$, so $\Find$ deterministically finds a match for \emph{every} string within Hamming distance $j$ of the codeword (i.e., the entire radius-$j$ Hamming ball).
For soundness, fix \emph{any} table $F$ and any unrelated string $y \in \{0,1\}^u$.
Since the mask $\mu \sim \U_u$ is independent of $F$ and $y$, the unmasked query $y \oplus \mu$ is uniformly random in $\{0,1\}^u$.
Let $V(u,t) := \sum_{i=0}^{t} \binom{u}{i}$ denote the number of $u$-bit strings within Hamming distance $t$ of a fixed string, which is also denoted as the Hamming-ball volume.
Any single row in group $(u, v)$ lands within distance $j \le r_u$ of $y \oplus \mu$ with probability $V(u,j)/2^u$.
Summing over all $2^{h_u}$ rows in group $(u, v)$ bounds the false-positive probability by the \emph{search sparsity}:
\[
  \delta_u \;:=\; 2^{h_u - u}\, V(u, r_u).
\]

\paragraph{Setting the parameters.}
Choosing the label length $h_u$ and maximum search radius $r_u$ at each level $u$ requires balancing two competing demands, one from the PRC and one from ruling out key agreement:
\begin{enumerate}[label=(\arabic*), leftmargin=2em]
    \item
    \emph{Strong PRC security and high noise tolerance.}
    If $h_u$ is too small (say $h_u = O(\log u)$), a PPT adversary can easily break the PRC---for instance, by waiting $O(2^{h_u/2}) = \poly(u)$ encodings for an index collision $\iota_t = \iota_{t'}$ that produces two identical codewords, or by enumerating all $2^{2h_u} = \poly(u)$ pairs $(v, \iota)$ to recover the mask $\mu$ and test a second codeword via $\Find$.
    Meanwhile, we want this \emph{single} oracle $\Gamma$ to support every fixed substitution fraction $p < 1/2$ (such as $0.1$, $0.4$, $0.49$, \dots): for any fixed $p < 1/2$, the allowed search radius $r_u$ must eventually exceed $\lfloor p u \rfloor$ for large $u$, which requires $r_u / u \to 1/2$.
    
    \item
    \emph{Ruling out key agreement across all levels.}
    To break a key-agreement protocol at security parameter $\lambda$, we split the analysis into two regimes depending on the level $u$.
    When $u$ is small, i.e., the \emph{short levels}, the search sparsity $\delta_u$ is not yet negligible in $\lambda$, so Eve simply reads and downloads every short-level table before the protocol starts, leaving Alice and Bob with no hidden entries and thus no hidden secrets there.
    When $u$ is large, i.e., {on} the \emph{long levels}, {the tables grow too large to be} processed in full.
    Instead, Eve needs $\Find$ queries to almost never match a \emph{previously unseen} row by accident, i.e., $\delta_u = \negl(\lambda)$.
    Otherwise, accidental hits on those rows would flood Eve's own $\Find$ searches before it can uncover Alice and Bob's shared entries.
    This places upper limits on the parameters:
    on one hand, downloading all short-level tables stays in $\poly(\lambda)$ time only if $h_u$ is not too large;
    on the other hand, keeping $\delta_u = 2^{h_u - u} V(u, r_u)$ negligible in $\lambda$ across all long levels requires both that $h_u$ stay small and that $r_u / u$ not approach $1/2$ too quickly.
\end{enumerate}

Observe that setting $h_u = \lceil \sqrt{u} \rceil$ and $r_u = \max\{0,\, \lfloor u(1/2 - 1/\lceil\log(2u)\rceil)\rfloor\}$ satisfies both constraints.
Let $\ell = \lceil \log \lambda \rceil$ and split the levels at $u = \ell^2$ (\cref{fig:oracle-structure}), we have:
\begin{itemize}[leftmargin=1.8em]
  \item
  \emph{Short levels ($u \le \ell^2$):} $h_u \le \ell$, so the short tables altogether contain at most $\sum_{u \le \ell^2} u\, 2^{2 h_u} = O(\lambda^2 \log^4 \lambda) = \poly(\lambda)$ bits.
  Eve reads all of them upfront, eliminating all hidden secrets on short levels.

  \item
  \emph{Long levels ($u > \ell^2$):} Based on Hoeffding's inequality, $\delta_u \le \exp(-\Omega(u/\log^2 u))$, and thus $\max_{u > \ell^2} \delta_u \le \exp(-\Omega(\ell^2/\log^2 \ell)) = \negl(\lambda)$, making accidental collisions negligible on every long level.
\end{itemize}
With these parameters, the soundness error is at most $\delta_u = \negl(u)$ for any fixed $y$.
\paragraph{Adaptive programming.}
To establish ideal security, we must show that even a distinguisher $\Dist$ that adaptively interleaves encoding, decoding, and direct $\Gamma$-queries cannot distinguish the real scheme from the ideal game.
For example, suppose the encoder has issued a single word $w_1$, and $\Dist$ asks to decode a string $y$ with $\dH(y, w_1) > j$.
The ideal decoder rejects because it checks only previously issued words, whereas the real decoder searches the entire secret group $(u, v)$ and might accept because $y \oplus \mu$ happens to lie within distance $j$ of an \emph{unused} row.
To show that such discrepancies are rare for almost every \emph{fixed} table $F$, we first fix an arbitrary size-$S$ distinguisher $\Dist$, bound its advantage over a \emph{random} table $F$, and then amplify concentration so a union bound fixes one table permanently.

\emph{Coupling on a random table.}
We couple the real and ideal games on the same probability space by pre-sampling all randomness \emph{before} $\Dist$ runs: independently draw a uniform background table $F^{\mathrm{bg}}$, fresh ideal words $w_1, \dots, w_S \sim \U_u$, a secret key $\sk = (v, \mu)$, and encoder indices $\iota_1, \dots, \iota_S \sim \U_{h_u}$.
In the ideal game, $\Dist$ makes direct $\Read$ and $\Find$ queries, receiving strings from $F^{\mathrm{bg}}$, and invokes $\Enc$, receiving $w_1, \dots, w_S$ from the ideal encoder.
In the coupled real game, whenever $\iota_1, \dots, \iota_S$ are distinct, we define the real table $F^{\mathrm{real}}$ (already fixed before $\Dist$ starts) to match $F^{\mathrm{bg}}$ everywhere outside group $(u, v)$, while inside group $(u, v)$ we \emph{program} each slot $\iota_{t\in[S]}$ by setting
\[
  F^{\mathrm{real}}_u(v, \iota_t) \;=\; w_t \oplus \mu
  \qquad\Longrightarrow\qquad
  \Enc(\sk; \iota_t) \;=\; (w_t \oplus \mu) \oplus \mu \;=\; w_t,
\]
and fill all remaining rows of group $(u, v)$ independently and uniformly.
Because XORing with a fixed $\mu$ permutes $\{0,1\}^u$, the programmed rows are also independent and uniform, so $F^{\mathrm{real}}$ has the exact distribution of a fresh random table.

Now run $\Dist$ with the same random coins in both games; $\Dist$ makes identical queries until the first different reply.
Two bad events can trigger a {mismatch}:
an index collision, which occurs with probability at most $\binom{S}{2}2^{-h_u}$,
or $\Dist$ directly querying the secret group $(u, v)$ in the ideal world, which happens with probability at most $S 2^{-h_u}$.
Outside these two events, every direct query hits outside group $(u, v)$ (where $F^{\mathrm{real}} = F^{\mathrm{bg}}$), every encoding returns the same word $w_t$, and every already-issued slot gives the same decoding result since $\dH(y \oplus \mu, F^{\mathrm{real}}_u(v, \iota_t)) = \dH(y, w_t)$.
Consequently, outside the two bad events above, any first disagreement must occur at a decoding query $y_q$ where the ideal decoder rejects, yet $\Find$ accidentally matches an \emph{unused} row of group $(u, v)$.

\emph{Prefix conditioning on the ideal history.}
We upper-bound the probability of such a disagreement by
treating every match with an unused row as a bad event,
even when a previously issued word also matches and both
decoders therefore accept.
Consider a simple example in which $\Dist$ makes a single
encoding query, receives a codeword $w_1 \in \{0,1\}^u$,
and then submits a decoding query $y$.
A rejection in the two games carries different information
about the unused rows.
In the real game, the decoder searches the entire group $(u,v)$.
A rejection therefore implies that every row in this group,
including those not yet used by the encoder, lies outside
the radius-$j$ Hamming ball around $y \oplus \mu$.
In the ideal game, the decoder checks only the single codeword
$w_1$ issued so far.
A rejection simply means that $\dH(y,w_1)>j$ and reveals
nothing about the unused rows.
We now extend this observation to an arbitrary sequence of
adaptive encoding and decoding queries.
Consider the $q$-th decoding query $y_q$, and let $t_q$ denote
the number of encoding queries made before it.
Fix the background table $F^{\mathrm{bg}}$, the secret key
$(v,\mu)$, the distinct encoding indices $\iota_1,\dots,\iota_S$,
and $\Dist$'s random coins.
We condition only on the ideal transcript up to the moment
$\Dist$ chooses $y_q$.
At this point, the query $y_q$ is fully determined, even though
$\Dist$ may have chosen it adaptively based on all previous replies.
Meanwhile, the ideal encoder has issued only $w_1,\dots,w_{t_q}$,
and the ideal decoder has never inspected any future word
$w_{t_q+1},\dots,w_S$.
Consequently, these future words remain independent and uniform.
By our programming rule, the corresponding rows
$F_u^{\mathrm{real}}(v,\iota_t)=w_t\oplus\mu$ for $t>t_q$
are also independent and uniform, as are all remaining rows
sampled independently during the construction of $F^{\mathrm{real}}$.
We can now repeat the soundness calculation with the roles reversed.
The search center $y_q\oplus\mu$ is fixed, while every unused
row is uniformly random.
Thus, each unused row falls within Hamming distance $j$ of
$y_q\oplus\mu$ with probability $V(u,j)/2^u$.
A union bound over at most $2^{h_u}$ unused rows gives a
probability of at most $\delta_u$ for such a spurious match
at query $q$.
Taking another union bound over at most $S$ decoding queries
bounds the probability of any such match throughout the
execution by $S\delta_u$.


\emph{From a random table to a fixed oracle.}
We need a \emph{single fixed} table $F$ that defeats every size-$S$ circuit $\Dist$ simultaneously, even circuits whose wiring is tailored to $F$ after $F$ is fixed.
Our single-trial coupling only bounds $\Dist$'s advantage \emph{averaged} over a random table $F$ by at most $1/(4S)$.
Because $\Dist$'s advantage on a fixed table $F$ is a signed quantity in $[-1, 1]$, positive and negative advantages on different tables can cancel in expectation; thus a single-trial average bound does not even yield a bad-table bound via Markov's inequality, let alone beat a union bound over all $2^{O(S^2 \log S)}$ possible size-$S$ circuits.
To achieve such strong concentration, we repeat the game $T = S^6$ times on the \emph{same} table $F$ using independent fresh keys.
On any fixed bad table $F$, the $T$ trials behave like independent biased coin flips, so their empirical average deviates noticeably from $1/2$ with constant probability (Chebyshev's inequality).
Over a random table $F$, however, each trial's fresh secret group $v$ is almost certainly untouched by all earlier trials, so our coupling bounds the conditional bias of every trial given the past; Azuma's inequality then drives the chance of a large deviation down to $\exp(-\Omega(T/S^2)) = \exp(-\Omega(S^4))$, easily beating the union bound over all $2^{O(S^2 \log S)}$ circuits.
Hence, for almost every fixed table $F$, every size-$S$ circuit has ideal distinguishing advantage at most $1/S$ for $S = 2^{\Omega(\sqrt{u})}$ (\cref{thm:zerobit}(b)).

\subsection{Obstacles to Ruling Out Key Agreement}
\label{sec:ov-obstacle}

Having built an ideal zero-bit PRC from $\Gamma$, we now turn to the other half of our separation: proving that no key-agreement protocol is secure relative to the same oracle $\Gamma$.

To see where the difficulty lies, recall how Barak and Mahmoody~\cite{BM09} (following Impagliazzo and Rudich~\cite{IR89}) break any key-agreement protocol $\Pi$ in a \emph{plain} random oracle which only supports exact lookup $\Read$.

As Alice and Bob exchange messages, let $\hist$ denote Eve's current history, which includes the public transcripts together with Eve's own oracle queries and responses.
Eve maintains the posterior distribution $P(\alpha, \beta \mid \hist)$ over Alice's and Bob's candidate private views $(\alpha, \beta)$ consistent with $\hist$.
Based on this posterior, whenever any entry $(u, v, \iota)$ is likely to have been queried by Alice or Bob (above a small threshold), Eve queries it herself and updates $\hist$ accordingly.
Once no such entry remains, Alice and Bob are unlikely to share any hidden entry unknown to Eve, so their private views stay nearly independent given $\hist$.
This rules out key agreement: once Alice's and Bob's outputs are independent given $\hist$, Eve can predict Bob's bit, by outputting its most likely value, at least as accurately as Alice agrees with Bob.

Once we empower the oracle with approximate search ($\Find$), however, this strategy fails in two fundamental ways:
\begin{enumerate}[label=(\arabic*), leftmargin=2em]
\item
    \emph{Negative constraints over exponentially many unseen rows.}
    In a plain random oracle, each $\Read$ query fixes just one entry, leaving all unseen rows completely independent and uniform.
    Under $\Find$, however, even a single failed query $\Find(1^u, v, y, j, \Lambda) = \perp$ forces every non-excluded unseen row in group $(u, v)$ outside the radius-$j$ Hamming ball around $y$.
    Similarly, a successful query returning the row index $\iota^*$ forces every non-excluded unseen row with $\iota < \iota^*$ outside that ball.
    
    To see why this creates a problem for Eve, suppose Alice and Bob each make a failed search in the same fresh group $(u, v)$ with empty exclusion lists and denote their search balls as $B_A$ and $B_B$, respectively.
    Once Alice's search fails, every row in the group already lies outside $B_A$, so for Bob's search to fail as well, every row need only avoid the remaining set $B_B \setminus B_A$.
    In the extreme case where $B_A = B_B$, Alice's failure already guarantees Bob's failure; if the two balls are disjoint, however, Bob's search imposes an entirely new constraint on every row.
    More generally, for fixed search radii, the greater the overlap between $B_A$ and $B_B$, the more likely a random table is to make both searches fail.
    This dependence directly affects Eve's posterior $P(\alpha, \beta \mid \hist)$: each candidate pair of private views $(\alpha, \beta)$ is weighted by the probability that the unseen rows of a random table are consistent with all search records in both views.
    
    As the example illustrates, that weight depends on how Alice's and Bob's search regions overlap, a joint property of $(\alpha, \beta)$ that cannot be determined from $\alpha$ and $\beta$ separately.
    Thus, even when Alice and Bob share no hidden entry, their views remain coupled under $P(\alpha, \beta \mid \hist)$, {introducing global unseen-row coupling absent from the exact-lookup setting of~\cite{IR89,BM09}.}
    
    \item
    \emph{Recovering the same entry via unlikely queries.}
    In~\cite{IR89,BM09}, Alice and Bob can share an oracle entry only by issuing the exact same query, so Eve only needs to watch for individual queries that Alice or Bob is likely to make.
    With $\Find$, however, Alice and Bob can recover the same hidden entry even when every specific oracle query has only negligible probability of being issued by either party.

    For instance, on a long level $u$, suppose Alice samples a uniform index $\iota$ and reads a random row $x = F_u(v, \iota)$ in a fresh public group $(u, v)$.
    Let $x = a \| b$, where $|b| = j = \lfloor 0.4u \rfloor$, and suppose Alice sends only the prefix $a$ to Bob over the public channel, keeping both $\iota$ and $b$ private.
    To recover $x$, Bob draws a fresh uniform suffix $r_B \in \{0,1\}^j$ using his private coins and issues a single query $\Find(1^u, v, a \| r_B, j, \emptyset)$.
    Notice that for every choice of $r_B$, we have:
    \[
      \dH(x,\, a \| r_B) \;=\; \dH(b, r_B) \;\le\; j.
    \]
    Moreover, although the radius-$j$ Hamming ball contains exponentially many bit strings, group $(u,v)$ of our codebook only stores $2^{h_u}$ actual rows.
    Thus, by search sparsity $\delta_u = \negl(\lambda)$,
    Alice's row $x$ is the unique table row lying inside Bob's search ball with overwhelming probability, and Bob recovers $(\iota, x)$ in a single $\Find(\cdot)$ query.

    Given only the public message $a$, every index $\iota'$ that Alice might have queried has probability $2^{-h_u}$, and every search center $a \| r$ that Bob might choose has probability $2^{-j}$.
    Thus, neither Alice nor Bob makes an individually likely query, so an eavesdropper that only looks for likely queries (as in~\cite{IR89, BM09}) finds none.
    Defeating $\Find$ therefore requires a conceptual shift: rather than checking which specific queries Alice or Bob is likely to issue, Eve must search for \emph{regions} that are likely to \emph{contain} a hidden entry of either party.

\end{enumerate}

\subsection{Breaking Key Agreement in a Single Trial}
\label{sec:ov-crossing}

We overcome the two obstacles of \cref{sec:ov-obstacle} in three steps (\cref{sec:ka-posterior,sec:ka-analysis,sec:ka-trial}).
As in \cref{sec:ov-zerobit}, we first analyze a single execution of a protocol $\Pi$ and our single-trial eavesdropper $\Eve$ over a \emph{fresh random table} $F$ at security parameter $\lambda$, before lifting to a fixed table in \cref{sec:ov-fixed}.
Before $\Pi$ starts, Eve reads all short levels ($u \le \ell^2$, where $\ell = \lceil \log \lambda \rceil$) upfront, leaving hidden entries only on long levels ($u > \ell^2$), where the maximum search sparsity is $\delta := \max_{u > \ell^2} \delta_u = \negl(\lambda)$.
Let $Q$ bound the combined number of long queries made by Alice and Bob, let $Q_\Eve$ be Eve's query budget, and let $N = Q + Q_\Eve$.

\paragraph{Step 1: Surrogate posteriors.}
At any point in the protocol, let $\hist$ denote Eve's current history, consisting of the exposed short tables, the public messages sent so far, and Eve's own long queries and replies.
Recall from Obstacle~(1) in \cref{sec:ov-obstacle} why the true posterior $P(\alpha, \beta \mid \hist)$ is hard to work with: each candidate pair $(\alpha, \beta)$ must be weighted by its \emph{survival probability} $w(\alpha, \beta)$, the chance that all remaining unseen rows of a random table are consistent with every $\Find$ outcome recorded in $(\alpha, \beta, \hist)$.

Our first step is to replace $P(\cdot \mid \hist)$ with a clean \emph{surrogate posterior} $P_{\hist}$ that simply ignores all constraints on unseen rows.
Let $K(\alpha, \beta, \hist)$ be the set of distinct long addresses $(u,v, \iota)$ whose row values are opened via $\Read$ or $\Find$ by Alice, Bob, or Eve.
We say a pair of candidate private views $(\alpha, \beta)$ is \emph{replayable} with $\hist$ if Alice's and Bob's local executions faithfully reproduce all queries, answers, and public messages in $\hist$, agree on any long address queried by more than one party, and satisfy every recorded $\Find$ reply in the set $K(\alpha, \beta, \hist)$.
Since each distinct $u$-bit row in $K$ takes its value with probability $2^{-u}$ in a fresh table,
the surrogate law $P_{\hist}$ weights each replayable pair $(\alpha, \beta)$ only by its random-tape probability times the uniform probability $2^{-\sum_{(u,v,\iota)\in K(\alpha,\beta,\hist)} u}$, and normalizes.

Dropping unseen-row constraints barely changes the posterior.
Under the uniform prior on unseen rows outside $K$, any single long $\Find$ query is altered by at least one unseen row with probability at most $\delta$ (\cref{eq:sparsity}).
A union bound over the at most $N$ long searches in $(\alpha, \beta, \hist)$ shows that \emph{every} replayable pair $(\alpha, \beta)$ has \textit{survival probability}
\[
  w(\alpha, \beta) \;\in\; [1 - N\delta,\, 1].
\]
By Bayes' rule, $P(\alpha, \beta \mid \hist) = w(\alpha, \beta)\, P_{\hist}(\alpha, \beta) / \E_{P_{\hist}}[w]$.
Crucially, since $\Pr[\hist]$ cancels out and \textit{every} pair is rescaled by a factor in $[1-N\delta, 1]$ before normalizing, this approximation holds regardless of how tiny $\Pr[\hist]$ may be.
This immediately yields two guarantees (\cref{lem:surrogate}):
(i)~the surrogate stays close to the true posterior, i.e., $\TV(P(\cdot \mid \hist), P_{\hist}) \le N\delta$; and
(ii)~conditioned on full views $(\alpha, \beta, \hist)$, the remaining unseen rows still lie within $N\delta$ in $\TV$ distance of the fresh uniform distribution.
Moreover, every unnormalized weight of $P_{\hist}$ is a polynomial-bit dyadic rational, summing probabilities over replayable views is a $\PSPACE$ counting task, so Eve can compute $P_{\hist}$ in polynomial time via $\QBF$.

\paragraph{Step 2: Heavy search regions.}
To handle Obstacle~(2) in \cref{sec:ov-obstacle}, where Alice and Bob recover a shared row through different queries without any individual address being heavy, our single-trial eavesdropper $\Eve$ (\cref{alg:eve}) generalizes the one of~\cite{IR89,BM09} from individual addresses to \emph{both} addresses $(u, v, \iota)$ and entire search regions $(u, v, y, j)$.
Whenever some address or Hamming ball covers a hidden long row of Alice or Bob (one not yet known to Eve) with $P_{\hist}$-probability at least a threshold $\theta$, Eve queries it via $\Read$ or $\Find$ and updates $\hist$.

The explicit exclusion list $\Lambda$ in $\Find$ is essential to ensure Eve makes steady progress in uncovering all hidden secrets between Alice and Bob instead of aborting due to running out of her query budget.
Suppose Alice holds a hidden row inside a $\theta$-heavy ball around $y$, while Eve \emph{already knows} a different row in that same ball with a lexicographically smaller index $\iota_0$.
Without an exclusion list, calling $\Find(1^u, v, y, j, \emptyset)$ would keep returning the already-known row $\iota_0$, preventing Eve from making progress.
Instead, Eve passes the set $\Lambda_\Eve$ of all indices she already knows in group $(u, v)$ as the exclusion list.
Now, whenever her query covers a hidden row of Alice or Bob, $\Find(1^u, v, y, j, \Lambda_\Eve)$ cannot return $\perp$ or an already-known row: it must return either a \emph{newly discovered} hidden row of Alice or Bob or a completely unseen row outside $K(\alpha, \beta, \hist)$ with probability at most $2\delta$ by sparsity.
Since Alice and Bob hold at most $Q$ hidden rows in total, 
Eve expects to finish in only $O(Q/\theta)$ queries.
By Markov's inequality, the probability of hitting her budget cap $Q_\Eve$ and aborting is at most $2(Q + 2Q_\Eve\delta)/(Q_\Eve\theta)$ (\cref{lem:ka-abort}).
When the loop terminates (without aborting), the history $\hist$ is \emph{light}, i.e., no address or search region covers a hidden party row with $P_{\hist}$-probability at least $\theta$.

Intuitively, a light history guarantees that any fixed lookup or search ball is unlikely (i.e., with probability below $\theta$) to hit a hidden row of Alice or Bob, the property we need in Step~3 to show that their views are nearly independent.

\paragraph{Step 3: View-crossing (approximate independence under a light history).}
Even after dropping unseen-row constraints (Step~1) and reaching a light history $\hist$ (Step~2), the surrogate law $P_{\hist}$ is still not an exact product distribution over $(\alpha, \beta)$.
First, Alice and Bob might already share a hidden address, in which case they could trivially agree on a bit using that shared hidden row.
We therefore track the \textit{good} event $G$ that Alice and Bob share no hidden address, let $g := P_{\hist}(G)$, and study the conditional law $P^* := P_{\hist}(\cdot \mid G)$.
Second, \emph{even under $G$}, $P^*$ is still not an exact product.
Although disjoint hidden rows guarantee that every \textit{replayable} pair's unnormalized surrogate weight factors cleanly as $W(\alpha, \beta) \;=\; W_A(\alpha)\, W_B(\beta)$,
replayability still invalidates certain view pairs.
For instance,
if Alice's view $\alpha$ records a failed search $\Find(1^u, v, y, j, \emptyset) = \perp$, then any view $\beta$ of Bob containing a hidden row inside that search ball is incompatible with $\alpha$ and receives weight~$0$.
Deleting such incompatible pairs couples $\alpha$ and $\beta$ even though all surviving weights factorize.

To measure how close $P^*$ is to the product distribution $P_A^* \otimes P_B^*$, instead of exact independence, we therefore use a swap argument.

Draw two independent samples $(\alpha, \beta), (\alpha', \beta') \sim P^*$ and swap Bob's views $\beta \leftrightarrow \beta'$ to form the swapped pairs $(\alpha, \beta')$ and $(\alpha', \beta)$ (\cref{fig:crossing}).
Notice that $(\alpha, \beta')$ has the exact product marginal $P_A^* \otimes P_B^*$.
Let $\mathcal{V}$ be the set of good sample pairs where both swapped pairs $(\alpha, \beta')$ and $(\alpha', \beta)$ remain replayable and satisfy $G$.
Under $\mathcal{V}$, swapping $\beta \leftrightarrow \beta'$ is a one-to-one bijection and leaves the joint probability unchanged, i.e.:
\[
  P^*(\alpha, \beta)\, P^*(\alpha', \beta') \;=\; P^*(\alpha, \beta')\, P^*(\alpha', \beta).
\]
Hence, restricted to the good event $\mathcal{V}$, the real pair $(\alpha, \beta)$ and the independent pair $(\alpha, \beta')$ assign the exact same probability to every outcome, which immediately implies $\TV(P^*, P_A^* \otimes P_B^*) \le (P^* \otimes P^*)(\mathcal{V}^c)$, where $\mathcal{V}^c$ is the {complement} of $\mathcal{V}$.

Swapping can incur a \textit{bad} event only if one of the addresses (at most $4Q$ of them) or search balls in one sample happens to hit a hidden row of the other independent sample.
Because $\hist$ is light (Step~2), any fixed address or search ball from one sample hits a hidden row of the other independent sample with $P_{\hist}$-probability at most $\theta$.
Conditioning on the event $G$ (which has probability $g = P_{\hist}(G)$) can increase this probability by at most a factor of $1/g$, so each of the at most $4Q$ collision checks fails under $P^* = P_{\hist}(\cdot \mid G)$ with probability at most $\theta / g$.
Taking a union bound over all $4Q$ checks gives $\Pr[\neg \mathcal{V}] \le 4Q\theta / g$; combining this with $\TV(P^*, P_A^* \otimes P_B^*) \le \Pr[\neg \mathcal{V}]$ and multiplying both sides by $g$ yields
\[
  g\,\TV\bigl(P^*,\; P_A^* \otimes P_B^*\bigr) \;\le\; 4 Q \theta \qquad (\text{\cref{lem:ka-crossing}}).
\]
Keeping $g$ on the left is essential: at an arbitrary light history $\hist$, $g = P_{\hist}(G)$ could be tiny, making $4Q\theta / g$ vacuous.
Fortunately, whenever we switch from $P^*$ to $P_A^* \otimes P_B^*$, we only evaluate events intersected with $G$, which automatically supplies an outer factor of $g = P_{\hist}(G)$ and cancels $1/g$ identically.

In short, view-crossing bounds the residual coupling under a light history by $g\,\TV(P^*, P_A^* \otimes P_B^*) \le 4Q\theta$, ensuring that $G$ almost never breaks across the protocol and that Eve matches Bob's bit nearly as often as Alice does.

\paragraph{Putting the single-trial bound together.}
Combining the three steps completes the single-trial analysis over a random table (\cref{sec:ka-trial}).
Initially $G$ holds vacuously because neither party has made a query, and summing \cref{lem:ka-turn} over all $m$ turns ensures that Alice and Bob rarely create a hidden intersection.
At a non-aborted light terminal history, Eve outputs Bob's majority bit under $P_B^*$: under the product distribution $P_A^* \otimes P_B^*$, Alice's output $A$ is independent of Bob's output $B$, so Alice cannot agree with $B$ more often than Bob's most likely bit; switching back to $P$ adds at most $4Q\theta + 2N\delta$.
Choosing $\theta = \Theta(\varepsilon / (mQ))$ and $Q_\Eve = \Theta(Q / (\varepsilon\theta)) = \poly(\lambda)$ bounds Eve's single-trial prediction loss by $\Pr[A = B] - \Pr[\Eve = B] \le \varepsilon/8$ over a random table $F$.
\Cref{tab:tech-compare} summarizes how these ingredients depart from prior key-agreement separations.

\begin{table}[tbp]
\centering
\caption{Comparison of passive-eavesdropper techniques across key-agreement separation models.}
\label{tab:tech-compare}
\vspace{4pt}
\small
\renewcommand{\arraystretch}{1.14}
\begin{tabular}{@{}
  >{\raggedright\arraybackslash}p{0.175\linewidth}@{\hspace{0.015\linewidth}}
  >{\raggedright\arraybackslash}p{0.245\linewidth}@{\hspace{0.015\linewidth}}
  >{\raggedright\arraybackslash}p{0.255\linewidth}@{\hspace{0.015\linewidth}}
  >{\raggedright\arraybackslash}p{0.280\linewidth}@{}}
\toprule
\textbf{Aspect} & \textbf{Plain RO}~\cite{IR89,BM09} & \textbf{Correlated / CPRF Oracles}~\cite{BDM25,Lan25} & \textbf{Our Approximate-Search Oracle ($\Read, \Find, \QBF$)} \\
\midrule
Correlation object & Shared exact query point & Queries linked by constrained-evaluation consistency & Shared row reached via \emph{different} addresses or overlapping balls \\
\addlinespace[3pt]
Negative constraints & None (unqueried points stay independent) & Consistency constraints across related queries & Global constraints keeping up to $2^{h_u}$ unseen rows outside a Hamming ball \\
\addlinespace[3pt]
Posterior inference & {Exact posterior over consistent views (coupled only by avoiding shared addresses), then approximate independence} & Weighted / structured view distribution & Pointwise-accurate surrogate $P_{\hist}$ dropping unseen-row constraints (\cref{lem:surrogate}) \\
\addlinespace[3pt]
Learner progress & Query heavy point once (exact hit) & Learn heavy structured queries / intersections & Query heavy address or search region with exclusions $\Lambda_\Eve$ (\cref{lem:ka-abort}) \\
\addlinespace[3pt]
Nonuniform lift & Oracle-averaged or countable uniform machines & Oracle-averaged or a.s.\ over countable uniform machines & Single fixed-$F$ bound for all size-$s(\lambda)$ nonuniform protocols via $T$-trial disclosure + Azuma/Markov (\cref{sec:ka-fixed}) \\
\bottomrule
\end{tabular}
\end{table}

\subsection{From Random Tables to a Fixed Oracle}
\label{sec:ov-fixed}

In \cref{sec:ov-crossing}, we showed that for any fixed key-agreement protocol $\Pi$, our single-trial eavesdropper $\Eve$ achieves $\Pr[A=B] - \Pr[\Eve=B] \le \varepsilon/8$, where the probability is taken over both the random table $F$ and the parties' random coins.
To complete Part~\ref{part:core}, we need a \emph{single fixed table} $F$ for which the prediction guarantee holds simultaneously for every polynomial-size protocol, including nonuniform protocols whose descriptions may depend on $F$ (\cref{sec:ka-fixed}).

The single-trial bound alone does not suffice.
First, the prediction loss is a signed quantity in $[-1, 1]$, so positive and negative losses across different tables can cancel when averaged over $F$.
Second, beating a union bound over all $2^{O(s(\lambda)^2 \log s(\lambda))}$ protocol descriptions of size at most $s(\lambda) = \lambda^c$ requires an exponentially small bad-table probability.
We obtain this concentration by repeating the game sequentially on the same table.

\paragraph{Sequential disclosure and conditional bias.}
Fix positive integers $c, d$, set $s(\lambda) = \lambda^c$ and $\varepsilon = \lambda^{-d}$, and fix a protocol $\Pi$ of size at most $s(\lambda)$.
Sample a random table $F$ once, expose all short levels upfront, and run $T$ sequential trials of $\Pi$ on this \emph{same} table $F$ with fresh independent coins in each trial, denoting trial~$t$'s eavesdropper by $\Eve_t$.
Earlier trials reveal information about $F$, so \cref{sec:ov-crossing} does not immediately apply to later trials.
To handle this cleanly, after each trial~$t$ we collect all long records returned by $\Read$ and successful $\Find$ queries of Alice, Bob, or $\Eve_t$ into a cumulative set $D_t$ ($D_0 = \emptyset$), and initialize $\Eve_{t+1}$'s history $\hist$ with the short tables and $D_t$.
(For now, we grant $\Eve_{t+1}$ these prior records; we show below how Eve generates them herself via private simulation.)

Let $\mathcal{F}_{t-1}$ denote the complete history of the first $t - 1$ trials, including the exposed short tables and all participants' random tapes, queries, and replies.
Conditioned on $\mathcal{F}_{t-1}$, the records in $D_{t-1}$ are fixed, while the remaining unseen long rows are constrained only by previous long $\Find$ queries.
Let $E$ be the event that independently resampling those unseen long rows preserves every previously recorded $\Find$ reply.
Since all random tapes and returned records in $\mathcal{F}_{t-1}$ are fixed, any completion satisfying $E$ reproduces the exact same history, so the conditional law of the remaining rows is precisely their independent uniform prior conditioned on $E$.
By search sparsity and a union bound over at most $(t - 1)N \le TN$ prior long searches, $\Pr[E] \ge 1 - TN\delta$.
Since conditioning a distribution on an event $E$ shifts total variation by exactly $1 - \Pr[E]$, the residual unseen long rows lie within $TN\delta$ in $\TV$ distance of their independent uniform prior.

We can therefore apply the single-trial analysis of \cref{sec:ov-crossing} with $D_{t-1}$ initially known and all remaining long rows sampled independently and uniformly.
Let $L_t := \ind{A_t = B_t} - \ind{\Eve_t = B_t}$ denote the signed prediction loss in trial~$t$.
Since $L_t \in [-1, 1]$, transferring back to the true conditional law changes its conditional expectation by at most $2TN\delta$, giving
\[
  \E[L_t \mid \mathcal{F}_{t-1}] \;\le\; \frac{\varepsilon}{8} + 2TN\delta \;\le\; \frac{\varepsilon}{4}
\]
for all sufficiently large $\lambda$ (as $T, N = \poly(\lambda)$ and $\delta = \negl(\lambda)$).

\paragraph{Concentration and fixing the table.}
Let $Z := \frac{1}{T}\sum_{t=1}^{T} L_t$ be the average loss across the $T$ trials.
Applying Azuma's inequality to the martingale differences $L_t - \E[L_t \mid \mathcal{F}_{t-1}] \in [-2, 2]$ yields $\Pr[Z > \varepsilon/2] \le \exp(-\Omega(T\varepsilon^2))$.
Now call a table $F$ \emph{bad} for $\Pi$ if $\E[Z \mid F] > \varepsilon$.
Because $Z \le 1$, we have $\E[Z \mid F] \le \varepsilon/2 + \Pr[Z > \varepsilon/2 \mid F]$, so every bad table must satisfy $\Pr[Z > \varepsilon/2 \mid F] > \varepsilon/2$.
Applying Markov's inequality to this nonnegative conditional probability over $F$ gives
\[
  \Pr_F\bigl[\E[Z \mid F] > \varepsilon\bigr]
  \;\le\; \frac{2}{\varepsilon}\,\Pr\Bigl[Z > \frac{\varepsilon}{2}\Bigr]
  \;\le\; \frac{2}{\varepsilon}\,\exp\bigl(-\Omega(T\varepsilon^2)\bigr).
\]
Choose $T$ to be the smallest power of two at least $\lambda^2 s(\lambda)^2 \lceil\log(2s(\lambda))\rceil / \varepsilon^2$ (allowing exact uniform sampling of $j \in [T]$ from $\log T$ fair bits).
Even after a union bound over all $2^{O(s(\lambda)^2 \log s(\lambda))}$ protocol descriptions of size at most $s(\lambda)$, the resulting bad-table probability remains summable over $\lambda$.
By the Borel--Cantelli lemma, with probability one over $F$, every protocol of size at most $s(\lambda)$ satisfies $\E[Z \mid F] \le \varepsilon$ for all sufficiently large $\lambda$.
Taking a countable intersection over all pairs $(c, d) \in \N_{>0}^2$ yields a single probability-one set of tables supporting the guarantee simultaneously for every polynomial-size protocol and every inverse-polynomial tolerance.

\paragraph{Eliminating prior-trial access via private simulation.}
Fix any good table $F$ from this set.
To turn the $T$-trial average into a standalone eavesdropper $\Eve_{\Pi,\varepsilon}$ for a \emph{single} real execution of $\Pi$, Eve draws a uniform index $j \in [T]$ and privately simulates the first $j - 1$ trials on the same fixed table $F$.
In each simulated trial $t < j$, she runs Alice, Bob, and $\Eve_t$ with fresh independent coins, initializing $\Eve_t$ with the previously accumulated records $D_{t-1}$.
Because she performs the entire simulation herself, she observes all returned long records and constructs $D_t$ exactly as in the sequential disclosure experiment; she then initializes $\Eve_j$ with $D_{j-1}$ and runs $\Eve_j$ on the real transcript.
Conditioned on $F$ and $j$, the simulated history and real execution have the exact joint distribution of the first $j$ trials; averaging over uniform $j \in [T]$ yields
\[
  \Pr[A = B \mid F] - \Pr[\Eve_{\Pi,\varepsilon} = B \mid F]
  \;=\; \frac{1}{T}\sum_{j=1}^{T} \E[L_j \mid F]
  \;=\; \E[Z \mid F] \;\le\; \varepsilon.
\]
Since $T = \poly(\lambda)$, $\Eve_{\Pi,\varepsilon}$ has polynomial size, proving \cref{thm:main}(b).
Intersecting this probability-one set of tables with the probability-one PRC set from \cref{sec:ov-zerobit} fixes a single oracle $\Gamma$ satisfying both parts of \cref{thm:main}.

\subsection{Stronger PRCs and Exponential Security}
\label{sec:ov-prcs}

Part~\ref{part:stronger} asks whether a black-box construction of key agreement can succeed by using a stronger secret-key PRC---one that encodes multi-bit messages, achieves deterministic worst-case unique decoding, tolerates insertions and deletions, or reaches exponential security.
We first keep the exact same oracle $\Gamma$ (so key agreement remains impossible by \cref{thm:main}(b)) and construct three stronger PRC families (\cref{sec:multibit,thm:strong}); we then analyze exponential security and its limits (\cref{sec:exponential}).

\paragraph{Positive-rate PRCs for $p < 1/2$.}
To encode a linear-length message $m \in \{0,1\}^k$ using a random linear code $Mm$, simply XORing $Mm$ across the entire row $F_u(v, \iota)$ breaks decoding: because the decoder does not know $m$, the unmasked string $y \oplus \mu$ would lie far from $F_u(v, \iota)$ and $\Find$ could never locate the row.
Instead, \cref{thm:pos-rate} uses the slack between the error fraction $p$ and $\Find$'s search radius $r_u / u \to 1/2$.
We embed the linear payload $Mm$ on only a small block of $b = \lfloor \beta u \rfloor$ coordinates (with $\beta < 1/2 - p$), and apply a secret coordinate permutation $\pi$ (stored in $\sk$) before masking with $\mu$.

At most $b$ payload bits plus at most $j = \lfloor pu \rfloor$ channel errors differ from $F_u(v, \iota)$ on at most $j + b \le r_u$ coordinates, so $\Find$ still recovers the row $F_u(v, \iota)$ without knowing $m$.
Meanwhile, for any key-independent (oblivious) error pattern, the secret permutation $\pi$ spreads the errors evenly across all coordinates, leaving roughly a $p$-fraction of errors on the $b$ payload bits so that $\QBF$ recovers the unique message $m$.
This yields linear message length ($k = \Theta(u)$), oblivious-channel robustness, and ideal security $2^{\Omega(\sqrt{u})}$ under record-uniform randomized ideal decoding~\cite[\S5.1, Def.~5]{AACDG25}.

\paragraph{Worst-case unique decoding for $p < 1/4$.}
The permutation-based construction above relies on the error pattern being independent of the secret permutation $\pi$: an adversary who knows $\pi$ can aim all errors directly at the $b$ payload coordinates{, exceeding the error tolerance of the payload code}.
We now ask for a stronger guarantee at codeword length $n$: decoding must succeed for \emph{every} error pattern of weight at most $j = \lfloor pn \rfloor$, even when chosen with full knowledge of the secret key and the entire codebook.
By the Plotkin bound~\cite{Plotkin60}, positive-rate binary unique decoding in this worst-case sense requires $p < 1/4$.

Our idea is to structure each codeword so that the decoder can algebraically cancel the unknown message before calling $\Find$.
For simplicity, assume $n$ is even and set $a = n/2$ (for odd $n$, see \cref{sec:entire-ball}).
The secret key holds a label $v \in \{0,1\}^{h_a - 1}$, a random generator matrix $M \in \mathbb{F}_2^{a \times k}$, and a mask $\mu \in \mathbb{F}_2^n$.
To encode a message $m \in \mathbb{F}_2^k$, the encoder draws a fresh index $\iota \sim \U_{h_a}$, reads two independent level-$a$ rows $H_\iota = F_a(0 \| v, \iota)$ and $T_\iota = F_a(1 \| v, \iota)$, sets $P_\iota = T_\iota \oplus Mm$, and outputs
\[
  C_{\sk}(\iota, m) \;=\; \bigl(P_\iota \,\|\, (P_\iota \oplus H_\iota)\bigr) \oplus \mu.
\]

To decode a corrupted word $y \in \mathbb{F}_2^n$, the receiver removes the mask $\mu$ and splits $z = y \oplus \mu$ into two $a$-bit halves $z_1$ and $z_2$.
Writing $e_1, e_2 \in \mathbb{F}_2^a$ for the error vectors in the two halves, we have
\[
  z_1 \;=\; P_\iota \oplus e_1,
  \qquad
  z_2 \;=\; P_\iota \oplus H_\iota \oplus e_2
  \qquad\Longrightarrow\qquad
  z_1 \oplus z_2 \;=\; H_\iota \oplus e_1 \oplus e_2,
\]
so the unknown payload $P_\iota$ cancels completely.
Regardless of how the errors are distributed across the two halves, $\dH(z_1 \oplus z_2, H_\iota) = \mathrm{wt}(e_1 \oplus e_2) \le \mathrm{wt}(e_1) + \mathrm{wt}(e_2) \le j$.
Because $j / a \le 2p < 1/2$ and $r_a / a \to 1/2$, we have $j \le r_a$ for all sufficiently large $n$, so the receiver can call $\Find$ (iterating with exclusions $\Lambda$) on $z_1 \oplus z_2$ to locate candidate indices $\iota$ without knowing $m$.
For each candidate $\iota$, the receiver fetches $T_\iota$ via $\Read$ and uses $\QBF$ to check whether a unique message $m'$ makes $C_{\sk}(\iota, m')$ lie within distance $j$ of $y$, outputting that $m'$ if a single candidate pair $(\iota, m')$ survives.
In \cref{thm:entire-ball}, we prove that with overwhelming probability over key generation, the entire codebook has minimum distance at least $2j + 1$, giving deterministic worst-case unique decoding across every radius-$j$ Hamming ball, asymptotic rate approaching $\frac{1}{2}(1 - H_2(2p))$, and ideal security $2^{\Omega(\sqrt{n})}$.

\paragraph{Universal random-edit PRCs.}
Unlike substitutions, random insertions and deletions shift the positions of surviving bits, breaking direct Hamming search.
We first construct a \emph{universal} zero-bit PRC at outer codeword length $n$ that tolerates every fixed memoryless stochastic edit channel (\cref{sec:stochastic-def}) without knowing the channel parameters in advance.
Following~\cite{CG24,WY26}, we apply \emph{majority expansion} to the inner zero-bit PRC of \cref{thm:zerobit}(a) at level $u = \lfloor n^{1/4} \rfloor$: the encoder expands each bit of the inner codeword into a uniformly random odd-length block whose majority equals that bit (plus a few uniform filler bits).
Because expanding a uniform bit in this way produces a uniformly random block, standard pseudorandomness ($2^{\Omega(n^{1/8})}$ against all $\Gamma$-circuits, including $\QBF$) transfers directly from the inner code.
Upon receiving a corrupted string, the decoder partitions it into $u$ approximately equal-length blocks, takes each block's majority, and runs the inner detector.
Although insertions and deletions shift block boundaries away from their true positions, we show that for every fixed edit channel, the fraction of misdecoded inner bits stays bounded away from $1/2$ with overwhelming probability; since $r_u / u \to 1/2$, these errors eventually fall inside the inner decoding radius (\cref{thm:edit-zero}).

We next extend this construction to carry multi-bit messages of length $k(n)$.
Universality inherently limits the rate: because the same code must tolerate $\BSC_f$ for every fixed $f < 1/2$, Fano's inequality yields $\limsup_{n\to\infty} k(n)/n \le 1 - H_2(f)$, and letting $f \uparrow 1/2$ forces $k(n) = o(n)$.
\Cref{thm:univ-multibit} achieves every polynomial-time computable $k(n) = o(n)$ without using $\QBF$ by decoupling index recovery from message decoding.
To transmit the randomly chosen row index $\iota \in \{0,1\}^{h_N}$ of a payload row $F_N(v, \iota)$ (at a payload level $N < n$), the encoder prefixes the codeword with $h_N$ short zero-bit edit-PRC header slots, one per bit of $\iota$: each slot uses a fresh pair of independent zero-bit keys, and the encoder encodes under the key corresponding to that bit.
The receiver scans contiguous substrings of the received word under each key pair to recover $\iota$ bit by bit, and then retrieves $F_N(v, \iota)$ directly via $\Read$.

To encode the message itself, we split it into logarithmic chunks of $s = \lceil \log n \rceil$ bits, encode each chunk with a random linear code, mask it using the corresponding slice of $F_N(v, \iota) \oplus \mu$, and apply majority expansion.
Because each chunk has at most $2^s \le 2n$ possible values, the receiver can test every candidate in polynomial time: for each candidate, a dynamic program accounts for shifted block boundaries caused by insertions and deletions and checks whether the candidate matches the received string.
The resulting scheme runs in polynomial time using only $\Read$ and $\Find$ (no $\QBF$), while achieving standard pseudorandomness $2^{\Omega(n^{1/16})}$ against all $\Gamma$-circuits, including $\QBF$.


\paragraph{Exponential substitution security.}
In \cref{sec:ov-zerobit}, linear labels $h_u = \lceil \gamma u \rceil$ failed only because we required one fixed short/long cutoff ($u = \ell^2$) to work uniformly across all error fractions and all protocols at once.
Once a single substitution fraction $p$ is fixed in advance, we can keep a constant gap between the search radius $r_u = \lfloor \rho u \rfloor$ and $u/2$, allowing linear labels $h_u = \lceil \gamma u \rceil$ whose search sparsity decays exponentially ($\delta_u \le 2^{1 - \eta u}$ for a constant $\eta > \gamma$) and whose PRC security reaches $2^{\Omega_{p,R}(n)}$ (\cref{cor:exp-sec}).

To still rule out key agreement at security parameter $\lambda$, we use the fact that Eve's polynomial size in \cref{thm:main}(b) may depend on the protocol's size $s(\lambda) = \lambda^c$ and loss tolerance $\varepsilon(\lambda) = \lambda^{-d}$ (\cref{sec:exponential}).
Exposing all levels up to a \emph{logarithmic} cutoff $L = \lceil C(c, d) \log \lambda \rceil$ costs only $O(\lambda^{2\gamma C}\log^2 \lambda) = \poly(\lambda)$ bits while driving long-level sparsity down to $\delta \le 2 \lambda^{-\eta C} \ll \varepsilon / (TN)$.
Moreover, adding a public unary tag $i \in \{0, \dots, u\}$ to separate independent per-radius tables bundles all fixed-fraction exponential substitution PRCs together with tag-$0$ universal edit PRCs into a single fixed oracle $\Gamma_{\mathrm{tag}}$ (\cref{cor:tagged-world}).

\paragraph{Limits of universal codes.}
Our universal edit PRCs achieve only subexponential security $2^{\Omega(n^\alpha)}$, and \cref{prop:univ-limit} proves that this gap is inherent under \emph{any} oracle.
For a stateless code with a reusable key to be both robust on $\BSC_f$ and sound on uniform strings, the noisy codeword distribution $P_{\sk} = \BSC_f(\Enc(\sk))$ must concentrate mass on the decoder's small acceptance region.
By Cauchy--Schwarz, its density ratio $L_{\sk}(y) = 2^n P_{\sk}(y)$ must satisfy $\E_U[L_{\sk}^2] \ge 9/2$ on almost every key.

Expanding this collision probability $2^n \sum_y P_{\sk}(y)^2$ expresses it directly as the expectation of the two-sample $\BSC_f$ kernel
\[
  K(x, x') \;=\; 2^n \sum_y W_f(y \mid x)\, W_f(y \mid x') \;=\; (1 + t)^{n - d}(1 - t)^d,
  \qquad t = (1 - 2f)^2,\;\; d = \dH(x, x').
\]
Thus two independent encodings under the same key have strictly larger expected weight under $K$ than two uniform words ($\ge 9/2$ versus $1$).
This forces some Hamming-distance threshold event $\dH(X, X') \le j^*(n)$ to occur with higher probability on real encodings than on uniform words, giving a two-query threshold distinguisher with advantage at least $2^{-n\log_2(1 + (1-2f)^2)}$.
Because a single universal code must tolerate \emph{every} fixed bit-flip probability $f < 1/2$, sending $f \uparrow 1/2$ drives $\log_2(1 + (1-2f)^2) \to 0$ and yields distinguishing advantage $2^{-o(n)}$, ruling out $2^{\Omega(n)}$ security under any oracle.

\section{Preliminaries and Black-Box Separations}
\label{sec:model}

\subsection{Notation and Probability}
All logarithms are base~$2$ unless stated otherwise. We write $\negl(n)$ for a function eventually smaller than every inverse polynomial, $\U_m$ for the uniform distribution on $\{0,1\}^m$ (equivalently, $\mathbb{F}_2^m$), and $\dH$ for Hamming distance. For probability measures $P$ and $Q$, their total variation distance is $\TV(P,Q)=\sup_E|P(E)-Q(E)|$. On a finite sample space this equals $\tfrac12\sum_x |P(x)-Q(x)|$.

We distinguish the initial choice of a random table $F$ from the coins used in one execution with that table fixed. A statement for \emph{almost every} $F$ holds on a set of tables of probability one. We use this convention throughout, including when several constructions must coexist relative to a single oracle. Following standard convention, we model efficient (possibly nonuniform) algorithms, distinguishers, and protocols with access to an oracle $\Gamma$ as polynomial-size $\Gamma$-oracle circuit families (equivalently, PPT machines taking polynomial-length advice that may depend on $\Gamma$).

\subsection{Pseudorandom Codes}
\label{sec:prc-defs}

All codes considered in this paper are \emph{stateless}, with a reusable secret key and fresh encoding coins per call. The security parameter $n$ is an implicit public input to all algorithms.

\begin{definition}[Secret-key pseudorandom code]
\label{def:prc}
A binary secret-key \emph{pseudorandom code} (PRC) with codeword length $u = u(n)$ and message length $k = k(n)$ (where $k = 0$ denotes a \emph{zero-bit} PRC encoding the single signal $1$ and outputting a detection bit $\Dec(sk, y) \in \{0,1\}$) is a triple of probabilistic polynomial-time algorithms $(\Gen, \Enc, \Dec)$:
\begin{itemize}[leftmargin=1.8em]
  \item $\Gen(1^n)$ outputs a reusable secret key $sk$.
  \item $\Enc(sk, m)$ takes $sk$ and $m \in \{0,1\}^k$ and outputs a codeword $X \in \{0,1\}^u$.
  \item $\Dec(sk, y)$ takes $sk$ and $y \in \{0,1\}^*$ and outputs a message in $\{0,1\}^k \cup \{\perp\}$ (or a bit in $\{0,1\}$ when $k = 0$).
\end{itemize}
Relative to an oracle $\Gamma$ (whose public gates both the PRC and distinguishers may query), we consider the following security and statistical properties:
\begin{enumerate}[label=(\arabic*), leftmargin=2em]
  \item \emph{Standard pseudorandomness:} The challenger samples $sk \leftarrow \Gen(1^n)$ and answers adaptive encoding queries (specifying messages $m$ in the multi-bit case) either all honestly via $\Enc(sk, m)$ (game $G_{\mathrm{real}}^{\mathrm{std}}$) or all with independent uniform draws from $\U_u$ (game $G_{\mathrm{ideal}}^{\mathrm{std}}$). Standard pseudorandomness requires that for every polynomial-size $\Gamma$-circuit family $D$,
  \[
    \Bigl|\Pr\bigl[G_{\mathrm{real}}^{\mathrm{std}}(D, \Gamma, 1^n) = 1\bigr]
      - \Pr\bigl[G_{\mathrm{ideal}}^{\mathrm{std}}(D, \Gamma, 1^n) = 1\bigr]\Bigr|
    \;\le\; \negl(n).
  \]
  We say a PRC achieves \emph{concrete security $S = S(n)$} if this advantage is at most $1/S$ for every size-$S$ $\Gamma$-circuit $D$ (for all sufficiently large $n$).
  \item \emph{Ideal secret-key substitution security~\cite[\S5.1, Def.~5]{AACDG25} (see also~\cite[Def.~12]{Chr26}):} For radius $j$, the challenger additionally answers adaptive decoding queries without disclosing the secret key (standalone ideal security, distinct from composable or post-compromise security~\cite{Cao26}). Malformed queries are rejected in both games:
  \begin{itemize}[leftmargin=1.5em]
    \item In the \emph{real game} $G_{\mathrm{real}}$, encoding queries are answered by $\Enc(sk, \cdot)$ and decoding queries by $\Dec(sk, \cdot)$.
    \item In the \emph{ideal game} $G_{\mathrm{ideal}}$, each encoding query $m$ returns a fresh uniform word $w \sim \U_u$ and records $(m, w)$ (just $w$ when $k = 0$). On a decoding query $y \in \{0,1\}^u$, the challenger forms the multiset of recorded pairs $(m, w)$ with $\dH(w, y) \le j$---outputting $1$ iff this multiset is nonempty when $k = 0$, and otherwise returning $\perp$ if empty or sampling a matching record uniformly and returning its $m$ independently per call (one formal interpretation of~\cite[\S5.1, Def.~5]{AACDG25}).\footnote{Because the coupled real and ideal retained lists in \cref{app:pos-rate-proof} coincide outside an $o(1/S)$ event per trial, changing only the decoder's final post-processing yields the same ideal security under distinct-message sampling or the $\perp$-on-ambiguity rule of~\cite[Def.~6, Fig.~1]{Cao26} at the equivalent integer threshold; see \cref{rem:quarter-barrier}.}
  \end{itemize}
  Ideal security requires that for every polynomial-size $\Gamma$-circuit family $D$,
  \[
    \Bigl|\Pr\bigl[G_{\mathrm{real}}^{D,\Gamma}(1^n) = 1\bigr]
      - \Pr\bigl[G_{\mathrm{ideal}}^{D,\Gamma}(1^n) = 1\bigr]\Bigr|
    \;\le\; \negl(n),
  \]
  with \emph{concrete ideal security $S = S(n)$} meaning that every size-$S$ $\Gamma$-circuit $D$ has distinguishing advantage at most $1/S$ (for all sufficiently large $n$).
  \item \emph{Soundness:} For every fixed unrelated string $y \in \{0,1\}^*$,
  \[
    \Pr[\Dec(sk, y) \neq \perp] \;\le\; \negl(n)
    \qquad \text{(or }\Pr[\Dec(sk, y) = 1] \le \negl(n)\text{ when } k = 0\text{)},
  \]
  uniformly over $y$, over the coins of $\Gen$ and $\Dec$.
  \item \emph{Robustness (correctness):} Under a channel $\Ch$,
  \[
    \Pr\bigl[\Dec(sk, \Ch(\Enc(sk, m))) = m\bigr] \;=\; 1 - \negl(n)
  \]
  uniformly over $m$. Following~\cite{CG24,GG25,CGGMW25,Chr26}, we distinguish an \emph{oblivious channel} (an arbitrary key-independent randomized channel acting only on the single codeword $X$, cf.~\cite[Def.~6]{Chr26}) from \emph{worst-case (entire-ball) unique decoding} for deterministic $\Dec$ (with overwhelming probability over $\Gen$ and $\Enc$, \emph{every} corruption of $X$ within the allowed Hamming radius decodes uniquely to $m$).
\end{enumerate}
\end{definition}

\subsection{Key Agreement and Public-Key Encryption}
\label{sec:targets}

In a classical two-party \emph{key-agreement protocol}, Alice and Bob begin with independent private randomness, exchange messages over a public channel (with access to the public oracle), and output bit strings. Correctness requires them to agree on the same key except with negligible probability, while security requires the key to remain computationally indistinguishable from an independent uniform key to any efficient passive eavesdropper who sees only the public transcript and the oracle. For our impossibility result, it suffices to consider just the first bit of the agreed key.

For \emph{public-key encryption} (PKE), we require standard correctness and IND-CPA security for single-bit messages. Any such PKE scheme immediately gives a two-message key-agreement protocol: Alice publishes a fresh public key, Bob encrypts a uniform random bit $B$ under it, and Alice decrypts to recover $A$. Correctness ensures $\Pr[A = B] = 1 - \negl(n)$, while IND-CPA security ensures that no efficient passive eavesdropper can predict $B$ from the transcript with non-negligible advantage over $1/2$.

\subsection{Fully Black-Box Separations}
\label{sec:bb-defs}

To rule out black-box constructions across all implementations of a source primitive, we work in the Reingold--Trevisan--Vadhan~\cite{RTV04} framework with parameter-dependent reduction runtimes~\cite{BBF13}. Intuitively, a fully black-box construction must turn \emph{any} valid implementation $O$ of a PRC into key agreement via a single uniform compiler $C^O$ and uniform security reduction $S^{O, A^O}$; to prove this impossible, it suffices to exhibit one fixed oracle $\Gamma$ where a secure PRC implementation $O$ exists, yet every candidate protocol $C^O$ admits a breaking eavesdropper implementable efficiently relative to $\Gamma$.

Formally, an \emph{interface} $\mathcal{I}$ specifies a source primitive's syntax, lengths, padding, admissible parameters, and polynomial bounds on key, tape, and call lengths. To distinguish a source implementation from the underlying random oracle table $F$ of \cref{sec:oracle-def}, we write $O \in \mathcal{F}_{\mathcal{I}}$ for a \emph{static implementation} of $\mathcal{I}$ that fixes deterministic outputs on all valid calls (taking explicit random tapes) and returns $\perp$ on malformed inputs. In security challenges, keys are generated honestly, secret keys are withheld, and random tapes are fresh; local queries may supply explicit tapes unless restricted to fresh coins. Following~\cite{BBF13}, we allow finitely many candidate reductions and let reduction runtimes depend on the adversary's external interaction length.

\begin{definition}[Fully black-box transformation]
\label{def:transformation}
Let $\mathcal{F}_{\mathcal{I}}$ and $\mathcal{G}$ enforce the correctness/robustness and soundness requirements of the source and target primitives, and write $\Break$ for non-negligible advantage in the specified security game. A \emph{fully black-box transformation} satisfies
\begin{align*}
  &\forall \mathcal{I}\;\; \exists\, C, S_1, \dots, S_t\;\; \forall O \in \mathcal{F}_{\mathcal{I}}\;\; \forall A: \qquad C^O \in \mathcal{G}, \\
  &\Break_{\mathrm{tar}}(C^O, A^O) \;\implies\; \bigvee_{j=1}^t \Break_{\mathrm{src}}\bigl(O, S_j^{O, A^O}\bigr).
\end{align*}
Here $C$ is a uniform polynomial-time construction and $S_1, \dots, S_t$ form a fixed finite list of uniform classical oracle reductions; none receives the code of $O$ or $A$, and each may query \emph{only} the oracles listed in its superscript. In a relativized experiment, the source implementation and distinguishers may invoke the public gates of $\Gamma$, whereas $C$ has no independent access to those gates.

An \emph{oracle adversary} $A^O$ is an arbitrary (possibly nonuniform or table-dependent) oracle function whose external interaction length on every path is polynomial in the target security parameter. Each reduction $S_j^{O, A^O}$ accesses $A^O$ as a black box---and may invoke $A^O$ adaptively across polynomially many sessions, fix its random tape, rewind it, or reuse its state. At source level $u$, $S_j$ invokes targets at parameters $n \le \poly(u)$ and runs in time polynomial in $u$ and the maximum external interaction length of any session (excluding $A^O$'s internal work, and without receiving that bound as input).
\end{definition}

\begin{definition}[Fixed-oracle separation]
\label{def:oracle-sep}
For an interface $\mathcal{I}$, fix an oracle $\Gamma$ that efficiently implements a source primitive $O \in \mathcal{F}_{\mathcal{I}}$ securely against all polynomial-size $\Gamma$-circuits. Every proposed uniform construction $C$ must either fail $C^O \in \mathcal{G}$ or admit a breaking adversary $A^O$ whose input-output behavior (on every transcript and explicit random tape, or deterministically) is identically implementable by a polynomial-size $\Gamma$-circuit.
\end{definition}

\begin{lemma}[Transfer]
\label{lem:transfer}
A fixed-oracle separation (\cref{def:oracle-sep}) precludes a fully black-box transformation (\cref{def:transformation}).
\end{lemma}

\begin{proof}
Substitute the polynomial-size $\Gamma$-circuit implementations of $O$ and of $A^O$ into each query of the successful reduction $S_j^{O, A^O}$ (including any fixed-tape, rewound, or adaptive calls to $A^O$). Because all target lengths and oracle calls are $\poly(u)$, the resulting substituted machine is a polynomial-size $\Gamma$-circuit contradicting source security.
\end{proof}

Notice that a black-box construction $C^O$ only has access to the PRC interface $O$, whereas a general protocol relative to $\Gamma$ may invoke all of $\Gamma$'s public gates directly. Proving our eavesdropper bound for this larger class of $\Gamma$-aided protocols therefore only strengthens the separation. \Cref{app:framework} details the exact correspondence with RTV~\cite{RTV04} and LMW~\cite{LMW25} (\cref{tab:models}), the treatment of rewinding and fresh coins, and the quantitative bounds on reductions.

\begin{table}[t]
\centering
\caption{Core notation used throughout the paper.}
\label{tab:notation}
\renewcommand{\arraystretch}{1.12}
\small
\begin{tabular}{@{}
  >{\raggedright\arraybackslash}p{4.3cm}@{\hspace{0.3cm}}
  >{\raggedright\arraybackslash}p{11.4cm}@{}}
\toprule
\textbf{Symbol} & \textbf{Meaning (primary section)} \\
\midrule
$n, u, \ell, \U_m, \dH, H_2$ & Security parameter, unary level, $\lceil\log n\rceil$, uniform law, Hamming distance, binary entropy \\
$h_u, r_u, \delta_u, \delta$ & Label length $\lceil\sqrt{u}\rceil$ ($\lceil\gamma u\rceil$ in $\Gamma_p$, $h_{i,u}$ in $\Gamma_{\mathrm{tag}}$), search radius, sparsity~\eqref{eq:sparsity} (\cref{sec:oracle-def}) \\
$\Read, \Find, \QBF$ & Exact lookup, approximate search with exclusions $\Lambda$, $\PSPACE$ oracle (\cref{sec:oracle-def}) \\
$\hist, (\alpha,\beta), P_{\hist}, K, G, g$ & Public history, views, surrogate posterior, known rows, disjoint-hidden event, $P_{\hist}(G)$ (\cref{sec:ka}) \\
$Q, M_E, N, \theta;\, H_\iota, T_\iota$ & Party/Eve query bounds, heavy threshold (\cref{sec:ka}); paired rows (\cref{sec:entire-ball}) \\
\bottomrule
\end{tabular}
\end{table}

\subsection{The Core Separation Theorem}
\label{sec:core-statement}

We can now state our main separation theorem formally. Both clauses hold for the \emph{same} oracle $\Gamma$, fixed before any protocol is chosen; here $u$ denotes the PRC codeword length in part~(a), while $n$ indexes protocol size in part~(b).

\begin{theorem}[Core separation]
\label{thm:main}
There exists a single fixed oracle $\Gamma=(\Read,\Find,\QBF)$ with the following properties.
\begin{enumerate}[label=(\alph*), leftmargin=2em]
  \item \emph{Ideal zero-bit PRCs.} For every fixed rational $0\le p<1/2$, $\Gamma$ supports a secret-key zero-bit substitution PRC with deterministic worst-case robustness throughout the Hamming ball of radius $\lfloor pu\rfloor$, soundness $\negl(u)$, and ideal security $2^{\Omega(\sqrt{u})}$ against $\Gamma$-circuits.
  \item \emph{Universal passive eavesdropper.} Fix any polynomial-size classical two-party protocol $\Pi$ with public description, independent private tapes, public communication, and bit outputs $A, B$. For every inverse polynomial $\varepsilon(n)$, there exists a polynomial-size passive eavesdropper $E_{\Pi,\varepsilon}$ relative to $\Gamma$ (whose size bound may depend on $\Pi$ and $\varepsilon$) such that for all sufficiently large $n$,
  \[
    \Pr[E_{\Pi,\varepsilon} = B] \;\ge\; \Pr[A = B] - \varepsilon(n).
  \]
\end{enumerate}
Hence ideal zero-bit secret-key PRCs do not fully black-box imply classical key agreement or public-key encryption.
\end{theorem}

\Cref{sec:oracle-zerobit} defines $\Gamma$ and proves part~(a), while \cref{sec:ka} proves part~(b) and combines the two via \cref{lem:transfer}; the proof through \cref{sec:core-proof} is completely self-contained and independent of the stronger codes in Part~\ref{part:stronger}. Restricting formal statements to rational error fractions $p$ ensures a countable intersection over a single fixed oracle with no loss of generality: any real $p < 1/2$ (resp.\ $p < 1/4$) is bounded above by a rational $p' < 1/2$ (resp.\ $p' < 1/4$), and a code tolerating a $p'$-fraction of errors automatically tolerates a $p$-fraction.

Note the distinct roles played by $\QBF$: the passive eavesdropper $E_{\Pi,\varepsilon}$ (and later the positive-rate substitution decoders of \cref{thm:pos-rate,thm:entire-ball}) invoke $\QBF$ for polynomial-space inference on explicit data, whereas the zero-bit PRC of \cref{thm:zerobit} and the universal random-edit PRCs of \cref{thm:edit-zero,thm:univ-multibit} make zero $\QBF$ queries while remaining secure against distinguishers with full access to $\Gamma$ (including $\QBF$; {see \cref{tab:oracle-gates}}).

\begin{table}[htbp]
\centering
\caption{{Oracle gate usage across our secret-key PRC families and passive eavesdropper. All PRCs remain secure against $\Gamma$-circuits with full access to $\Read$, $\Find$, and $\QBF$.}}
\label{tab:oracle-gates}
\vspace{4pt}
\small
\renewcommand{\arraystretch}{1.14}
\begin{tabular*}{\linewidth}{@{\extracolsep{\fill}}llll@{}}
\toprule
\textbf{Scheme / algorithm} & \textbf{Gates used} & \textbf{Decoding model} & \textbf{Reference} \\
\midrule
Zero-bit substitution PRC ($p < 1/2$) & $\Read, \Find$ & Deterministic, worst-case & \cref{thm:zerobit} \\
Positive-rate oblivious PRC ($p < 1/2$) & $\Read, \Find, \QBF$ & Randomized, oblivious & \cref{thm:pos-rate} \\
Positive-rate unique PRC ($p < 1/4$) & $\Read, \Find, \QBF$ & Deterministic, worst-case & \cref{thm:entire-ball} \\
Universal edit PRCs ($k = 0$ or $o(n)$) & $\Read, \Find$ & Deterministic, random edits & Thms.~\ref{thm:edit-zero}, \ref{thm:univ-multibit} \\
\midrule
Passive eavesdropper $E_{\Pi,\varepsilon}$ & $\Read, \Find, \QBF$ & Posterior inference & \cref{thm:main}(b) \\
\bottomrule
\end{tabular*}
\end{table}

\clearpage
\part{The Core Separation}\label{part:core}
\section{An Oracle Supporting Ideal Pseudorandom Codes}
\label{sec:oracle-zerobit}

In this section, we formally specify our approximate-search oracle $\Gamma = (\Read, \Find, \QBF)$ and prove \cref{thm:main}(a) by constructing an ideal zero-bit secret-key substitution PRC relative to $\Gamma$ (\cref{thm:zerobit}). To avoid repeating the adaptive security proof in Part~\ref{part:stronger}, we package our adaptive programming and fixed-table concentration argument into a reusable coupling lemma (\cref{lem:programming}) that later applies directly to our positive-rate and exponentially secure codes as well. We will also revisit the zero-bit scheme of \cref{thm:zerobit}(a) in \cref{sec:stochastic-def} as the inner building block for our universal random-edit PRC (\cref{thm:edit-zero}).

\subsection{The Oracle \texorpdfstring{$\Gamma$}{Gamma}}
\label{sec:oracle-def}

\begin{schemebox}{The Approximate-Search Oracle $\Gamma = (\Read, \Find, \QBF)$}
\textbf{Parameters and random tables.} For every positive integer level $u \ge 1$, set
\[
  h_u \;=\; \lceil \sqrt{u} \rceil,
  \qquad
  r_u \;=\; \max\Bigl\{0,\; \Bigl\lfloor u\Bigl(\frac{1}{2} - \frac{1}{\lceil\log(2u)\rceil}\Bigr)\Bigr\rfloor\Bigr\}.
\]
Independently sample and fix forever uniform binary rows $F_u(v, \iota) \in \{0,1\}^u$ for all $v, \iota \in \{0,1\}^{h_u}$. Call $(u, v, \iota)$ an \emph{address} and $(u, v)$ a \emph{group}.

\medskip
\noindent\textbf{Oracle gates.} Levels are supplied in unary $1^u$ (so size-$S$ circuits reach only levels $u \le S$), and malformed queries (including $j > r_u$) return $\perp$:
\begin{itemize}[leftmargin=1.5em]
  \item $\Read(1^u, v, \iota)$ returns $F_u(v, \iota) \in \{0,1\}^u$.
  \item $\Find(1^u, v, y, j, \Lambda)$ takes an explicit exclusion list $\Lambda \subseteq \{0,1\}^{h_u}$ and returns the lexicographically first pair $(\iota, F_u(v, \iota))$ with $\iota \notin \Lambda$ and $\dH(F_u(v, \iota), y) \le j \le r_u$, or $\perp$ if no such index exists.
  \item $\QBF$ is a standard $\PSPACE$ oracle deciding quantified Boolean formulas without table gates, enabling polynomial-space computation on explicit data.
\end{itemize}
\end{schemebox}

\paragraph{Search sparsity and the short/long split.}
Write $V(u, t) = \sum_{k=0}^t \binom{u}{k}$ for the Hamming-ball volume. By Hoeffding's inequality on $\mathrm{Bin}(u, 1/2)$, the expected number of rows matching any fixed search in a fresh group is bounded for every $u \ge 2$ by the \emph{search sparsity}
\begin{equation}
  \label{eq:sparsity}
  \delta_u \;=\; 2^{h_u - u}\,V(u, r_u)
  \;\le\; \exp\Bigl((\ln 2)\lceil \sqrt{u}\rceil - \frac{2u}{\lceil\log(2u)\rceil^2}\Bigr)
  \;=\; \exp\bigl(-\Omega(u/\log^2 u)\bigr)
\end{equation}
(since $\sqrt{u} = o(u/\log^2 u)$). At protocol security parameter $n$ (with $\ell = \lceil \log n \rceil$), this induces a clean \emph{short/long split} at $u \le \ell^2$:
\begin{itemize}[leftmargin=1.8em]
  \item Every \emph{short level} $u \le \ell^2$ satisfies $h_u \le \ell$, so exposing all short tables reveals at most
  \[
    \sum_{u \le \ell^2} u\, 2^{2 h_u} \;=\; O(n^2 \log^4 n) \;=\; \poly(n) \text{ bits.}
  \]
  \item Across all \emph{long levels} $u > \ell^2$, the maximum search sparsity is
  \[
    \delta \;:=\; \max_{u > \ell^2} \delta_u \;\le\; \exp\bigl(-\Omega(\ell^2/\log^2\ell)\bigr) \;=\; \negl(n).
  \]
\end{itemize}
(The same oracle interface also supports linear labels $h_u = \lceil \gamma u \rceil$ with a protocol-dependent logarithmic cutoff in \cref{cor:exp-sec}.)

\subsection{A Zero-Bit Pseudorandom Code}

Using the oracle $\Gamma$, our zero-bit PRC is immediate: the secret key specifies a random group label $v$ and a random mask $\mu$. Encoding fetches a fresh random row from group $v$ and masks it with $\mu$, while decoding unmasks the received string and calls $\Find$ to check whether any row in group $v$ lies within Hamming radius $j$.

\begin{schemebox}{Zero-Bit Masked Lookup PRC at Level $u$ (\cref{thm:zerobit}(a)--(b))}
\begin{itemize}[leftmargin=1.5em]
  \item $\Gen(1^u)$: Sample independent uniform $v \in \{0,1\}^{h_u}$ and mask $\mu \in \{0,1\}^u$; output $sk = (v, \mu)$.
  \item $\Enc(sk)$: Sample fresh uniform $\iota \in \{0,1\}^{h_u}$ and output $X = \Read(1^u, v, \iota) \oplus \mu = F_u(v, \iota) \oplus \mu$.
  \item $\Dec(sk, y)$ (at radius $j \le r_u$): Output $1$ if $\Find(1^u, v, y \oplus \mu, j, \emptyset) \neq \perp$, and $0$ otherwise.
\end{itemize}
\end{schemebox}

\begin{theorem}[A zero-bit ideal substitution PRC relative to $\Gamma$]
\label{thm:zerobit}
Relative to the oracle $\Gamma = (\Read, \Find, \QBF)$ of \cref{sec:oracle-def}:
\begin{enumerate}[label=(\alph*), leftmargin=2em]
  \item \emph{(Deterministic worst-case robustness and soundness.)} For \emph{every} fixed table $F$, the zero-bit masked lookup scheme above decodes deterministically across the entire Hamming ball of radius $j \le r_u$, and has soundness at most $\delta_u$.
  \item \emph{(Subexponential fixed-table ideal security.)} For almost every fixed table $F$, the same scheme is an ideal secret-key zero-bit substitution PRC for every fixed rational substitution fraction $0 \le p < 1/2$, achieving concrete security against all $S_u$-size $\Gamma$-circuits for $S_u = \lfloor 2^{h_u/16} \rfloor = 2^{\Omega(\sqrt{u})}$ (with advantage at most $1/S_u$).
\end{enumerate}
\end{theorem}

\subsection{Correctness and Soundness}

\begin{proof}[Proof of \cref{thm:zerobit}(a)]
If $\dH(y, F_u(v, \iota) \oplus \mu) \le j \le r_u$, then $\dH(y \oplus \mu, F_u(v, \iota)) \le j$ after unmasking. Thus $\Find(1^u, v, y \oplus \mu, j, \emptyset)$ deterministically returns a match for every $F$, key, coin, and weight-$\le j$ error pattern. For soundness, fix any $F$, $y \in \{0,1\}^u$, and $v \in \{0,1\}^{h_u}$: the uniform mask $\mu \sim \U_u$ makes $y \oplus \mu$ uniform independently of $F_u(v, \cdot)$, bounding acceptance by $2^{h_u - u} V(u, j) \le \delta_u$.
\end{proof}

\subsection{Ideal Security}

In the zero-bit scheme, all encodings under one key live in a single secret group $(u, v)$. When that group is fresh and the indices $\iota_1, \dots, \iota_S$ are distinct, it is natural to couple real encodings to fresh ideal words $w_t$ by placing $w_t \oplus \mu$ in slot $\iota_t$. The subtlety is adaptive decoding queries: $\Find$ scans \emph{every} row in group $(u, v)$, including rows the encoder has not yet used. One might try to condition on the event that $D$ never directly queries $v$ anywhere in the game, but learning that \emph{future} queries avoid $v$ can retroactively bias the distribution of currently unissued rows.

To avoid this conditioning issue, \cref{lem:programming} packages a single adaptive coupling framework used by all of our ideal substitution PRCs (\cref{thm:zerobit,thm:pos-rate,thm:entire-ball}, \cref{cor:exp-sec,cor:tagged-world}). The idea is to build the programmed rows along an independent ideal reference transcript via a \emph{triangular bijection}, and to analyze each decoding query $q$ conditioned \emph{only} on the ideal prefix $\tau_{\mathrm{id}}^{<q}$ seen so far---leaving every unissued row unconditionally i.i.d.\ uniform.

\begin{lemma}[Adaptive programming and fixed-table coupling]
\label{lem:programming}
Fix a level $a \ge 1$, a circuit size $a \le S \le \lfloor 2^{h_a/16} \rfloor$, and a size-$S$ $\Gamma$-circuit $D$ playing an adaptive length-$N$ encoding/decoding game at radius $j$.

\smallskip
\noindent\emph{Bijective encoding setup.} Suppose the challenge encoding and decoding algorithms query \emph{only} a single challenge group $(a, v)$ or pair $(a, 0\|v), (a, 1\|v)$ indexed by $v \sim \U(\mathcal{V})$ ($|\mathcal{V}| \in \{2^{h_a}, 2^{h_a - 1}\}$), together with an independent auxiliary key $\kappa$ (not querying $F$) and fresh indices $\iota \sim \U_{h_a}$. Assume that for every fixed $(v, \kappa, m)$, encoding maps fresh uniform $w \sim \U_N$ (plus fair $b \in \{0,1\}^s$ when paired) \emph{bijectively} via $\Phi_{v, \kappa, m}(w, b)$ to one (resp.\ two paired) uniform level-$a$ row(s) reproducing $w$.

\smallskip
\noindent\emph{Multi-trial experiment.} Condition on all levels $u' \neq a$ and run $T = S^6$ fresh-key trials of $D$ on the same table $F$: in trial $\ell \in [T]$, draw a fair real-or-ideal challenge bit $c_\ell \in \{0,1\}$, let $\hat{c}_\ell \in \{0,1\}$ be $D$'s output, and set $Z_\ell := (-1)^{\hat{c}_\ell \oplus c_\ell} \in \{-1, +1\}$ so that
\[
  \E[Z_\ell \mid F] \;=\; \Pr[\hat{c}_\ell = 1 \mid c_\ell = 1, F] - \Pr[\hat{c}_\ell = 1 \mid c_\ell = 0, F] \;=\; \mathrm{adv}_F(D).
\]
After each actual trial $\ell$, expose only the level-$a$ groups/pairs touched during that trial (at most $S + 1$ per trial), and let $\mathcal{H}_{\ell - 1}$ denote the filtration generated by levels $u' \neq a$ together with the exposed level-$a$ groups/pairs, challenge bits, and transcripts of the first $\ell - 1$ actual trials. Conditioned on any realizable $\mathcal{H}_{\ell - 1}$, all remaining unexposed level-$a$ groups are unconditionally i.i.d.\ uniform.

\smallskip
\noindent\emph{Independent reference experiment.} For the analysis of trial $\ell \in [T]$ alone (never added to $\mathcal{H}_\ell$), pre-sample a fresh background table $F^{\mathrm{bg}}$ on unexposed level-$a$ groups, fresh indices $\iota_1, \dots, \iota_S \sim \U_{h_a}$, ideal answers $w_1, \dots, w_S \sim \U_N$ (and paired-row auxiliary bits $b_1, \dots, b_S \sim \U_s$), independent $(v, \kappa)$, and the resulting ideal reference transcript $\tau_{\mathrm{id}}$ (completely independent of $(v, \kappa)$). Then the real trial couples to this reference experiment so that:
\begin{enumerate}[label=(\roman*), leftmargin=2em]
  \item \emph{(Exact conditional marginal and isolation.)} Write $\mathcal{B}_{\mathrm{iso}} = \mathcal{B}_{\mathrm{pre}} \cup \mathcal{B}_{\mathrm{dir}}$, where $\mathcal{B}_{\mathrm{pre}}$ is determined before the trial ($v$ was already exposed in $\mathcal{H}_{\ell - 1}$, or two of $\iota_1, \dots, \iota_S$ collide) and $\mathcal{B}_{\mathrm{dir}}$ occurs along $\tau_{\mathrm{id}}$ ($D$ directly queries $v$).
  \begin{itemize}[leftmargin=1.4em]
    \item If $v$ was exposed in $\mathcal{H}_{\ell - 1}$, retain its previously fixed rows and continue the real trial under its exact conditional law.
    \item Otherwise, when $\iota_1, \dots, \iota_S$ are distinct, program each slot $\iota_t$ with $\Phi_{v, \kappa, m_t}(w_t, b_t)$ along $\tau_{\mathrm{id}}$ (padding unrequested slots with $0^k$ and sampling unindexed rows independently); on an index collision, sample the unexposed group/pair independently.
  \end{itemize}
  This yields the exact true conditional table on level $a$ given $\mathcal{H}_{\ell - 1}$. Moreover, $\Pr[\mathcal{B}_{\mathrm{iso}} \mid \mathcal{H}_{\ell - 1}] = O(S^7 2^{-h_a})$, and outside $\mathcal{B}_{\mathrm{iso}}$ direct queries and encoding replies agree identically \emph{up to the first decoding discrepancy}.
  \item \emph{(Prefix-conditioned unissued rows and fixed-table transfer.)} Fix $\mathcal{H}_{\ell - 1}$, $\neg\mathcal{B}_{\mathrm{pre}}$, $(F^{\mathrm{bg}}, v, \kappa)$, the distinct indices $\iota_1, \dots, \iota_S$, the random tapes of $D$ and the ideal decoder, \emph{only} the ideal prefix $\tau_{\mathrm{id}}^{<q}$ up to decoding query $q \in [S]$ (with $t_q$ encodings issued so far), and the already-issued auxiliary bits $(b_1, \dots, b_{t_q})$---never fixing future ideal blocks $(w_t, b_t)$ for $t > t_q$, future queries, or $\neg\mathcal{B}_{\mathrm{dir}}$. Then all currently unissued rows (unindexed rows and future slots $\iota_{t_q+1}, \dots, \iota_S$) remain unconditionally i.i.d.\ uniform.

  Suppose a coupling between the real and ideal runs on trial $\ell \in [T]$ preserves both true conditional marginal transcript laws given $\mathcal{H}_{\ell - 1}$ (up to total variation loss $\eta_{\mathrm{tape}}$ from finite-tape sampling) and satisfies the following uniformly over every realizable $\mathcal{H}_{\ell - 1}$: every first divergence between the coupled transcripts lies in the union of $\mathcal{B}_{\mathrm{iso}}$, a global trajectory bad event under $\neg\mathcal{B}_{\mathrm{pre}}$ of probability at most $\eta_{\mathrm{glob}}$ (e.g., list caps, overlapping ideal balls, or issued-record mismatches analyzed over $\tau_{\mathrm{id}}$), and per-query unissued-row discrepancy events at queries $q \in [S]$ of conditional probability at most $\eta_q$ (each analyzed under $\tau_{\mathrm{id}}^{<q}$ without conditioning on future $\neg\mathcal{B}_{\mathrm{dir}}$). If
  \[
    O(S^7 2^{-h_a}) + \eta_{\mathrm{glob}} + \sum_{q=1}^S \eta_q + \eta_{\mathrm{tape}} \;\le\; \frac{1}{4S}
  \]
  eventually, then $\Pr_F\bigl[|\mathrm{adv}_F(D)| > 1/S\bigr] \le 4\exp(-\Omega(S^4))$.
\end{enumerate}
\end{lemma}

\begin{proof}
\noindent\textbf{Part~(i): Exact conditional marginal and isolation.}\enspace
If $v$ was exposed in an earlier trial, we retain its previously fixed rows (triggering $\mathcal{B}_{\mathrm{pre}}$) and run the real trial under its exact conditional law. Otherwise ($v$ is unexposed), fix the entire independent reference table $F^{\mathrm{bg}}$ (including an independent reference copy at $v$), $(v, \kappa)$, the indices $\iota_1, \dots, \iota_S$, and the random tapes of $D$ and the ideal decoder. On an index collision ($\le \binom{S}{2}2^{-h_a} \le S^2 2^{-h_a}$, triggering $\mathcal{B}_{\mathrm{pre}}$), sample the unexposed group/pair independently from the uniform prior.

When $\iota_1, \dots, \iota_S$ are pairwise distinct ($\neg\mathcal{B}_{\mathrm{pre}}$), the $t$-th encoding message $m_t$ in $\tau_{\mathrm{id}}$ is determined solely by $(F^{\mathrm{bg}}, w_1, \dots, w_{t-1})$ and $D$'s/decoder's tapes. Hence replacing the real table's group/pair at $v$ via the programmed rows $(R_1, \dots, R_S)$ defines a \emph{triangular map with bijective diagonal maps} $\Phi_{v, \kappa, m_t}$ from the fresh uniform blocks $(w_1, b_1), \dots, (w_S, b_S)$ to $(R_1, \dots, R_S)$. Consequently $(R_1, \dots, R_S)$ is unconditionally i.i.d.\ uniform, and completing unindexed rows independently produces the exact true conditional law on the unexposed group/pair $v$. Since $v$ is independent of the $\le (\ell - 1)(S + 1)$ exposed labels and the $\le S$ labels queried directly in $\tau_{\mathrm{id}}$,
\[
  \Pr[\mathcal{B}_{\mathrm{iso}}] \;\le\; \frac{\ell(S + 1)}{|\mathcal{V}|} + S^2 2^{-h_a} \;=\; O(S^7 2^{-h_a}).
\]
Outside $\mathcal{B}_{\mathrm{iso}}$, no direct query touches $v$ before any divergence, so direct queries and encoding replies agree identically up to the first decoding discrepancy.

\pstep{Part~(ii): Prefix conditioning.}
Fix $\mathcal{H}_{\ell - 1}$, $\neg\mathcal{B}_{\mathrm{pre}}$, $(F^{\mathrm{bg}}, v, \kappa)$, the distinct indices $\iota_1, \dots, \iota_S$, the random tapes of $D$ and the ideal decoder, the ideal prefix $\tau_{\mathrm{id}}^{<q}$ up to decoding query $q$ (with $t_q$ encodings issued so far, fixing $w_1, \dots, w_{t_q}$), and the auxiliary bits $(b_1, \dots, b_{t_q})$ of those $t_q$ issued slots (needed in the odd-length paired-row case of \cref{thm:entire-ball}, where $\tau_{\mathrm{id}}^{<q}$ does not determine $b_1, \dots, b_{t_q}$). Now $(w_1, b_1), \dots, (w_{t_q}, b_{t_q})$ are fixed and map bijectively to $(R_1, \dots, R_{t_q})$, whereas the future blocks $(w_{t_q+1}, b_{t_q+1}), \dots, (w_S, b_S)$ remain fresh, mutually independent, and independent of $(\tau_{\mathrm{id}}^{<q}, b_1, \dots, b_{t_q})$. Applying the triangular bijection on slots $t_q + 1, \dots, S$ and averaging over $(b_1, \dots, b_{t_q})$ shows that $(R_{t_q+1}, \dots, R_S)$ and all unindexed rows remain unconditionally i.i.d.\ uniform given $\tau_{\mathrm{id}}^{<q}$ (with no conditioning on $\neg\mathcal{B}_{\mathrm{dir}}$).

\pstep{Martingale concentration and fixed-table transfer.}
Coupled real and ideal runs on trial $\ell$ diverge only if $\mathcal{B}_{\mathrm{iso}}$, a global trajectory bad event ($\eta_{\mathrm{glob}}$), a per-query unissued-row mismatch ($\eta_q$), or finite-tape sampling loss ($\eta_{\mathrm{tape}}$) occurs. Since the analysis-only background table $F^{\mathrm{bg}}$ and trajectory $\tau_{\mathrm{id}}$ are discarded after trial $\ell$ and never enter $\mathcal{H}_\ell$, for all large $a$,
\begin{align*}
  \bigl|\E[Z_\ell \mid \mathcal{H}_{\ell - 1}]\bigr|
  &\;=\; \bigl|\Pr[\hat{c}_\ell^{\mathrm{real}} = 1 \mid \mathcal{H}_{\ell - 1}] - \Pr[\hat{c}_\ell^{\mathrm{ideal}} = 1 \mid \mathcal{H}_{\ell - 1}]\bigr| \\
  &\;\le\; O(S^7 2^{-h_a}) + \eta_{\mathrm{glob}} + \sum_{q=1}^S \eta_q + \eta_{\mathrm{tape}}
  \;\le\; \frac{1}{4S}.
\end{align*}
Applying Azuma's inequality to the bounded martingale differences $Z_\ell - \E[Z_\ell \mid \mathcal{H}_{\ell - 1}] \in [-2, 2]$ gives
\[
  \Pr\Bigl[\Bigl|\frac{1}{T}\sum_{\ell=1}^T Z_\ell\Bigr| > \frac{1}{2S}\Bigr]
  \;\le\; 2\exp\bigl(-\Omega(T/S^2)\bigr)
  \;=\; 2\exp\bigl(-\Omega(S^4)\bigr).
\]
Conditional on the full table $F$, the $T = S^6$ trials are i.i.d.\ with mean $\mathrm{adv}_F(D)$ and single-trial conditional variance at most $1$, so $\frac{1}{T}\sum_{\ell=1}^T Z_\ell$ has conditional variance at most $1/T = S^{-6} \ll S^{-2}$. By Chebyshev's inequality, whenever $|\mathrm{adv}_F(D)| > 1/S$, the sample mean satisfies $|\frac{1}{T}\sum_{\ell=1}^T Z_\ell| > 1/(2S)$ with conditional probability at least $1/2$. Combining the two bounds yields $\Pr_F[|\mathrm{adv}_F(D)| > 1/S] \le 4\exp(-\Omega(S^4))$.
\end{proof}

\subsection{Fixed-Table Security}

With \cref{lem:programming} in hand, proving fixed-table ideal security for our zero-bit PRC takes only a few lines: we instantiate the bijection as $\Phi_{v,\mu}(w) = w \oplus \mu$, use prefix conditioning to bound spurious matches by $\delta_u$ per decoding query, and finish with a union bound over all size-$S$ circuits and all {valid} radii {$j \le r_u$}.

\begin{proof}[Proof of \cref{thm:zerobit}(b)]
Apply \cref{lem:programming} at level $a = u$ with $S = \lfloor 2^{h_u/16} \rfloor = 2^{\Omega(\sqrt{u})}$, $\mathcal{V} = \{0,1\}^{h_u}$, $\kappa = \mu$, and bijection $\Phi_{v, \mu}(w) = w \oplus \mu$ ($\eta_{\mathrm{tape}} = 0$). For any decoding query $y_q$ ($q \in [S]$) in $\tau_{\mathrm{id}}$ on $\neg\mathcal{B}_{\mathrm{pre}}$, an accepted ideal query is also accepted in the real game; a discrepancy on a rejected ideal query requires some \emph{currently unissued} row (including future slots) to land within distance $j \le r_u$ of $y_q \oplus \mu$.

By \cref{lem:programming}(ii), conditioned on $\neg\mathcal{B}_{\mathrm{pre}}$, $(F^{\mathrm{bg}}, v, \mu)$, tapes, and only the ideal prefix $\tau_{\mathrm{id}}^{<q}$ (never on $\neg\mathcal{B}_{\mathrm{dir}}$), all unissued rows remain unconditionally i.i.d.\ uniform, so $\eta_q \le \delta_u$. Since $S \le 2^{h_u/16}$, we have $S^8 2^{-h_u} \le 2^{-h_u/2} = o(1)$ and $S^2 \delta_u \le 2^{h_u/8}\exp(-\Omega(u/\log^2 u)) = o(1)$, giving $O(S^7 2^{-h_u}) + S\delta_u \le 1/(4S)$ eventually. \Cref{lem:programming}(ii) yields $\Pr_F[|\mathrm{adv}_F(D)| > 1/S] \le 4\exp(-\Omega(S^4))$. Because $S^4 \gg S^2 \log S + \log u$, a union bound over all $2^{O(S^2\log S)}$ circuits and {at most $r_u + 1 \le u + 1$ valid} radii is summable over $u$, establishing~(b) for every fixed rational $0 \le p < 1/2$ on the same fixed table.
\end{proof}

\section{Key Agreement Is Impossible Relative to the Oracle}
\label{sec:ka}

\subsection{The Protocol Model}
\label{sec:ka-setup}

It remains to prove \cref{thm:main}(b): relative to a fixed table $F$, every polynomial-size classical protocol admits a passive eavesdropper that predicts Bob's output nearly as well as Alice does. We proceed in two stages. First, we analyze a single execution over a fresh random table and fresh party coins (\cref{sec:ka-posterior,sec:ka-analysis,sec:ka-trial}). Only in \cref{sec:ka-fixed} do we amplify concentration via sequential simulation to fix a single table $F$ simultaneously for all polynomial-size protocols, including nonuniform ones.

Fix a polynomial-size classical two-party protocol $\Pi$ with public description and security parameter $n$, and set $\ell = \lceil\log n\rceil$. By convention, a protocol's circuit size $s(n)$ counts all logic gates, oracle query wires, random-tape bits, message bits, and public nonuniform advice. Consequently, across all protocols of size at most $s(n)$, both the number of public turns $m$ and the combined number of party oracle calls $Q$ are uniformly bounded by $s(n)$, and there are at most $2^{O(s(n)^2 \log s(n))}$ distinct protocol descriptions.

Following \cref{sec:oracle-def}, we expose all short levels $u \le \ell^2$ (total size $O(n^2 \log^4 n) = \poly(n)$), leaving long-level search sparsity $\delta = \max_{u > \ell^2} \delta_u \le \exp(-\Omega(\ell^2/\log^2\ell)) = \negl(n)$. We treat the parties' final private computations outputting $A, B \in \{0,1\}$ as empty-message turns in the $m$-turn schedule, let $Q \ge 1$ bound the \emph{combined} number of long $\Read$ and $\Find$ queries of Alice and Bob together, let $M_E$ be Eve's query budget, and set $N = Q + M_E$.

\paragraph{Independent-residual reference experiment.}
\Cref{sec:ka-setup,sec:ka-posterior,sec:ka-analysis,sec:ka-trial} work in the \emph{independent-residual reference experiment}: fix the exposed short tables together with a fixed set $D_0$ of initially revealed long rows ($D_0 = \emptyset$ in a single fresh-table trial; $D_0 = D_{t-1}$ after switching away from prior-trial search constraints in \cref{sec:ka-fixed}), and draw all remaining undisclosed long rows independently from the uniform prior $\mu_{\mathrm{unk}}$.
\begin{itemize}[leftmargin=1.8em]
  \item A \emph{public history} $\hist$ records these fixed public tables/rows $D_0$, public messages sent so far in the current trial, and current-trial queries and replies of Eve so far.
  \item Candidate \emph{private views} $(\alpha, \beta)$ record Alice's and Bob's random tapes, long oracle calls, and replies.
  \item A long record is \emph{known} to a party (Alice, Bob, or Eve) if returned by a $\Read$ or successful $\Find$ in that party's view (or revealed in $\hist$), and a record of Alice or Bob is \emph{hidden} if unknown to Eve.
\end{itemize}

\subsection{Surrogate Posteriors}
\label{sec:ka-posterior}

To analyze the eavesdropper, we need the posterior distribution of Alice's and Bob's private views given the public history $\hist$. Under exact Bayes conditioning $P_{\mathrm{true}}(\alpha, \beta \mid \hist)$, every recorded $\Find$ query constrains all undisclosed rows outside its Hamming ball, coupling $(\alpha, \beta)$ through the survival probability $w(\alpha, \beta)$. Two natural questions arise: how much does dropping these constraints on undisclosed rows distort the distribution of $(\alpha, \beta)$, and once $(\alpha, \beta)$ are fixed, how much do the recorded searches distort the remaining undisclosed rows? \Cref{lem:surrogate} shows that both distortions are bounded by $N_{\mathrm{tot}}\delta$.

Specifically, our surrogate law $P_{\hist}$ ignores all constraints on undisclosed rows and retains only local consistency:
\begin{itemize}[leftmargin=1.8em]
  \item \emph{Replayability:} Call $(\alpha, \beta)$ \emph{replayable} with $\hist$ if Alice's and Bob's local executions faithfully reproduce every step under their tapes and $\hist$ (all query contents, query order, malformed-query $\perp$ replies, recorded oracle answers, private state updates, and public messages), agree on repeated long addresses, and satisfy every recorded $\Find$ reply on the union $K(\alpha, \beta, \hist)$ of known long rows.
  \item \emph{Surrogate weights:} Assign weight $0$ to non-replayable pairs, and give each replayable pair $(\alpha, \beta)$ unnormalized weight equal to its tape probability times $2^{-\sum_{(u,v,\iota) \in K(\alpha,\beta,\hist)} u}$, then normalize.
\end{itemize}
Because these weights are polynomial-bit dyadic rationals, they can be summed and compared via $\QBF$. Moreover, they factorize pointwise on the support of replayable pairs satisfying the disjoint-hidden event $G$ (while the replayability indicator itself still couples $\alpha$ and $\beta$, which we decouple in \cref{lem:ka-crossing}).

\begin{lemma}[Surrogate posterior accuracy]
\label{lem:surrogate}
In the independent-residual reference experiment (fixing exposed short tables and an initial set $D_0$ of public long records, with all remaining long rows drawn independently from the uniform prior), at any realizable current-trial public history $\hist$ containing at most $N_{\mathrm{tot}}$ long $\Find$ queries across $(\alpha, \beta, \hist)$, the conditional posterior $P_{\mathrm{true}}(\cdot \mid \hist)$ and surrogate law $P_{\hist}$ satisfy:
\begin{enumerate}[label=(\roman*), leftmargin=2em]
  \item $P_{\mathrm{true}}(\alpha, \beta \mid \hist) \ge (1 - N_{\mathrm{tot}}\delta)\, P_{\hist}(\alpha, \beta)$ for every $(\alpha, \beta)$;
  \item $\TV\bigl(P_{\mathrm{true}}(\cdot \mid \hist),\, P_{\hist}\bigr) \le N_{\mathrm{tot}}\delta$; and
  \item given full views $(\alpha, \beta, \hist)$, the residual unknown long rows outside $K(\alpha, \beta, \hist)$ lie within $N_{\mathrm{tot}}\delta$ in total variation of their independent uniform prior $\mu_{\mathrm{unk}}$.
\end{enumerate}
\end{lemma}

\begin{proof}
For any replayable pair $(\alpha, \beta)$, let $\mathcal{E}(\alpha, \beta, \hist)$ be the event under the independent uniform prior $\mu_{\mathrm{unk}}$ on long rows outside $K(\alpha, \beta, \hist)$ that no unknown row alters any of the at most $N_{\mathrm{tot}}$ searches recorded in $(\alpha, \beta, \hist)$ (for a failed search, no non-excluded unknown row matches; for a successful search returning $\iota_1$, no non-excluded unknown row with index $\iota < \iota_1$ matches; all known rows already agree by replayability).

Every long search is altered by at least one unknown row with $\mu_{\mathrm{unk}}$-probability at most $\delta$ by~\eqref{eq:sparsity}. A union bound over at most $N_{\mathrm{tot}}$ searches gives the pointwise bound
\[
  w(\alpha, \beta) \;:=\; \mu_{\mathrm{unk}}\bigl(\mathcal{E}(\alpha, \beta, \hist)\bigr) \;\in\; [1 - N_{\mathrm{tot}}\delta,\, 1].
\]
Exact Bayes conditioning yields $P_{\mathrm{true}}(\alpha, \beta \mid \hist) = w(\alpha, \beta)\,P_{\hist}(\alpha, \beta) / \E_{P_{\hist}}[w]$. Since $\E_{P_{\hist}}[w] \le 1$, part~(i) follows immediately. For~(ii), summing nonnegative deficits gives
\begin{align*}
  \TV\bigl(P_{\mathrm{true}}(\cdot \mid \hist),\, P_{\hist}\bigr)
  &\;=\; \sum_{\alpha, \beta} \max\bigl\{0,\; P_{\hist}(\alpha, \beta) - P_{\mathrm{true}}(\alpha, \beta \mid \hist)\bigr\} \\
  &\;\le\; \sum_{\alpha, \beta} N_{\mathrm{tot}}\delta\, P_{\hist}(\alpha, \beta) \just{by part~(i)} \\
  &\;=\; N_{\mathrm{tot}}\delta.
\end{align*}
For~(iii), conditioning any probability measure $\mu$ on a measurable event $\mathcal{E}$ with $w = \mu(\mathcal{E}) > 0$ satisfies
\[
  \TV\bigl(\mu(\cdot \mid \mathcal{E}),\, \mu\bigr)
  \;=\; \frac{1}{2}\int \Bigl|\frac{\ind{\mathcal{E}}}{\mu(\mathcal{E})} - 1\Bigr|\,d\mu
  \;=\; 1 - w.
\]
Applying this identity to the product measure $\mu = \mu_{\mathrm{unk}}$ and $\mathcal{E} = \mathcal{E}(\alpha, \beta, \hist)$ gives $\TV(\mu_{\mathrm{unk}}(\cdot \mid \mathcal{E}), \mu_{\mathrm{unk}}) = 1 - w(\alpha, \beta) \le N_{\mathrm{tot}}\delta$.
\end{proof}

\subsection{Heavy Queries and Approximate Independence}
\label{sec:ka-analysis}

\paragraph{The single-trial eavesdropper.}
We now define our single-trial eavesdropper $E_{\mathrm{one}}$ (\cref{alg:eve}). In a single trial (no prior-trial queries in $\hist$), $N_{\mathrm{tot}} = N = Q + M_E$. Call a long address $(u, v, \iota)$ or search region $(u, v, y, j)$ (ignoring exclusions, over accessible long levels $\ell^2 < u \le \poly(n)$ and $j \le r_u$) \emph{$\theta$-heavy} at $\hist$ if it \emph{covers} at least one currently hidden record of Alice or Bob with $P_{\hist}$-probability at least $\theta$; call $\hist$ \emph{light} if no $\theta$-heavy address or search region exists. Passing the exclusion list $\Lambda_E$ of addresses already known to Eve in group $(u, v)$ ensures that whenever a $\theta$-heavy $\Find$ covers a hidden party record, it cannot return $\perp$ or an already-known row, and therefore returns either a newly discovered hidden party record or a completely unknown row.

\begin{algorithm}[t]
\caption{Single-trial passive eavesdropper $E_{\mathrm{one}}$ with parameters $(\theta, M_E)$}
\label{alg:eve}
\small
\begin{algorithmic}[1]
\State Initialize $\hist$ with exposed short tables (and any previously revealed records); $\text{queries} \gets 0$.
\For{each turn $t = 1, \dots, m$ (and once after turn $m$)}
  \If{$\hist$ is malformed or has zero total replayable weight} \Return $0$. \EndIf
  \While{there exists a $\theta$-heavy address or search region under $P_{\hist}$}
    \If{$\text{queries} = M_E$} \textbf{abort} and \Return $0$. \EndIf
    \State Let $q^*$ be the lexicographically first $\theta$-heavy address or search $(u,v,y,j)$.
    \If{$q^*$ is a search $(u,v,y,j)$}
      \State Let $\Lambda_E$ be Eve's known addresses in group $(u,v)$.
      \State Query $\Find(1^u, v, y, j, \Lambda_E)$.
    \Else
      \State Query $\Read(q^*)$.
    \EndIf
    \State Append query and reply to $\hist$; $\text{queries} \gets \text{queries} + 1$.
    \If{$\hist$ has zero total replayable weight} \Return $0$. \EndIf
  \EndWhile
  \If{$t \le m$} Append the public message of turn $t$ to $\hist$. \EndIf
\EndFor
\If{$\hist$ has zero total replayable weight or $g \gets P_{\hist}(G)$ equals $0$} \Return $0$.
\Else\ \Return Bob's majority bit under $P_B^* = P_{\hist}(\beta \mid G)$ (ties to $0$).
\EndIf
\end{algorithmic}
\end{algorithm}

We analyze one execution of $(\Pi, E_{\mathrm{one}})$ on a fresh uniform table $F$ ($N_{\mathrm{tot}} = N$) via three linked lemmas. First, why does Eve terminate in $O(Q/\theta)$ queries? Every $\theta$-heavy query covers a hidden party record with true probability at least $\theta/2$, and passing the exclusion list $\Lambda_E$ prevents Eve from stalling on rows she already knows; since Alice and Bob hold at most $Q$ hidden records in total, Eve cannot keep issuing heavy queries for long (\cref{lem:ka-abort}).

\begin{lemma}[Heavy-query termination]
\label{lem:ka-abort}
Whenever $N\delta \le 1/2$, \cref{alg:eve} aborts with probability at most $2(Q + 2M_E\delta)/(M_E\theta)$.
\end{lemma}

\begin{proof}
At any query step $k \in [M_E]$ issued from a history $\hist$, let $H_k$ be the event that the selected $\theta$-heavy query $q^*$ \emph{covers} at least one currently hidden record of Alice or Bob. By definition of $\theta$-heavy and \cref{lem:surrogate}(i), $\Pr_{\mathrm{true}}[H_k \mid \hist] \ge (1 - N\delta)\theta \ge \theta/2$.

If $q^*$ is a $\Read$, then on $H_k$ Eve directly learns that hidden record. If $q^*$ is a $\Find$ excluding $\Lambda_E$, then \emph{conditioned on $H_k$}, at least one hidden party record matches outside $\Lambda_E$, so $\Find$ cannot return $\perp$ and must return either a hidden party record or a completely unknown record (outside $K(\alpha, \beta, \hist)$). Given full views $(\alpha, \beta, \hist)$, a $\Find$ query returns a completely unknown record with conditional probability at most $\delta / w(\alpha, \beta) \le \delta / (1 - N\delta) \le 2\delta$ (as in \cref{lem:surrogate}(iii)). Since Alice and Bob hold at most $Q$ hidden records in total, summing indicator expectations over $k \in [M_E]$ yields
\begin{align*}
  \frac{\theta}{2}\,\E[\#\text{queries}]
  &\;\le\; \sum_{k=1}^{M_E} \Pr[H_k] \just{$\Pr[H_k \mid \hist] \ge \theta/2$} \\
  &\;\le\; \E[\#\text{hidden party records returned}] + 2 M_E \delta \\
  &\;\le\; Q + 2 M_E\delta.
\end{align*}
Applying Markov's inequality to $\Pr[\#\text{queries} = M_E]$ gives the claimed bound.
\end{proof}

\begin{figure}[t]
\centering
\begin{tikzpicture}[
  chip/.style={
    draw=black!65, rounded corners=2pt, align=center, inner sep=3pt,
    minimum width=0.92cm, minimum height=0.52cm, font=\footnotesize, line width=0.45pt
  },
  pairbox/.style={
    draw=gray!55, rounded corners=3pt, inner sep=3pt, line width=0.45pt
  }
]
  \node[font=\small\bfseries, text=black!80] (pa) at (3.00, 1.05) {(a) View-crossing swap};

  \node[chip, fill=blue!12]   (la1) at (0.00,  0.15) {$\alpha$};
  \node[chip, fill=orange!15, right=0.10cm of la1] (lb1) {$\beta$};
  \node[chip, fill=blue!12]   (la2) at (0.00, -0.85) {$\alpha'$};
  \node[chip, fill=green!15,  right=0.10cm of la2] (lb2) {$\beta'$};
  \begin{scope}[on background layer]
    \node[pairbox, fit=(la1)(lb1)] (pL1) {};
    \node[pairbox, fit=(la2)(lb2)] (pL2) {};
  \end{scope}
  \node[lbl, align=center] at (0.51, -1.55) {i.i.d.\ from $P^*$};

  \node[chip, fill=blue!12]   (ra1) at (4.95,  0.15) {$\alpha$};
  \node[chip, fill=green!15,  right=0.10cm of ra1] (rb2) {$\beta'$};
  \node[chip, fill=blue!12]   (ra2) at (4.95, -0.85) {$\alpha'$};
  \node[chip, fill=orange!15, right=0.10cm of ra2] (rb1) {$\beta$};
  \begin{scope}[on background layer]
    \node[pairbox, fit=(ra1)(rb2)] (pR1) {};
    \node[pairbox, fit=(ra2)(rb1)] (pR2) {};
  \end{scope}
  \node[lbl, align=center] at (5.46, -1.55) {marginal $P_A^* \otimes P_B^*$};

  \draw[{Latex[length=1.3mm,width=1.0mm]}-{Latex[length=1.3mm,width=1.0mm]},
        semithick, draw=black!75]
    ($(pL1.east)!0.5!(pL2.east) + (0.35cm, 0)$)
      -- node[above=3pt, font=\footnotesize, text=black!80] {swap $\beta \leftrightarrow \beta'$}
         node[below=3pt, lbl, align=center] {weight-preserving\\on $\mathcal{V}$}
    ($(pR1.west)!0.5!(pR2.west) - (0.35cm, 0)$);

  \draw[dashed, gray!45, line width=0.5pt] (7.25, 1.15) -- (7.25, -1.75);

  \node[font=\small\bfseries, text=black!80] (pb) at (10.35, 1.05) {(b) Only obstruction: crossing hit};

  \coordinate (ballC) at (9.15, -0.35);
  \fill[blue!7] (ballC) circle (0.88cm);
  \draw[blue!55!black, line width=0.55pt] (ballC) circle (0.88cm);

  \fill[blue!55!black] (ballC) circle (1.5pt);
  \node[lbl, text=blue!55!black, anchor=west] at ($(ballC) + (0.08cm, 0.02cm)$) {$y$};

  \coordinate (hitPt) at ($(ballC) + (0.42cm, -0.44cm)$);
  \fill[red!55!black] (hitPt) circle (2.2pt);
  \draw[red!55!black, line width=0.45pt] (hitPt) circle (4.2pt);

  \node[lbl, text=blue!55!black, align=left, anchor=west] (lblBall) at (10.48, 0.25)
    {search ball\\of $\alpha$};
  \draw[-{Latex[length=1.1mm,width=0.85mm]}, thin, blue!55!black!80]
    (lblBall.west) -- ($(ballC) + (0.82cm, 0.34cm)$);

  \node[lbl, text=red!55!black, align=left, anchor=west] (lblHit) at (10.48, -0.82)
    {hidden row\\of $\beta'$};
  \draw[-{Latex[length=1.1mm,width=0.85mm]}, thin, red!55!black!85]
    (lblHit.west) -- ($(hitPt) + (0.16cm, -0.05cm)$);

  \node[lbl, align=center] at (10.35, -1.55) {ruled rare by lightness};
\end{tikzpicture}
\caption{Geometric picture of view-crossing (\cref{lem:ka-crossing}). \emph{(a)}~Given two independent pairs from $P^* = P_{\hist}(\cdot \mid G)$, swapping $\beta \leftrightarrow \beta'$ preserves their product weight whenever both crossed pairs remain replayable and disjoint ($\mathcal{V}$). \emph{(b)}~Crossing fails only when an address or search ball of one view hits a hidden row of the other, which lightness bounds across all queries.}
\label{fig:crossing}
\end{figure}
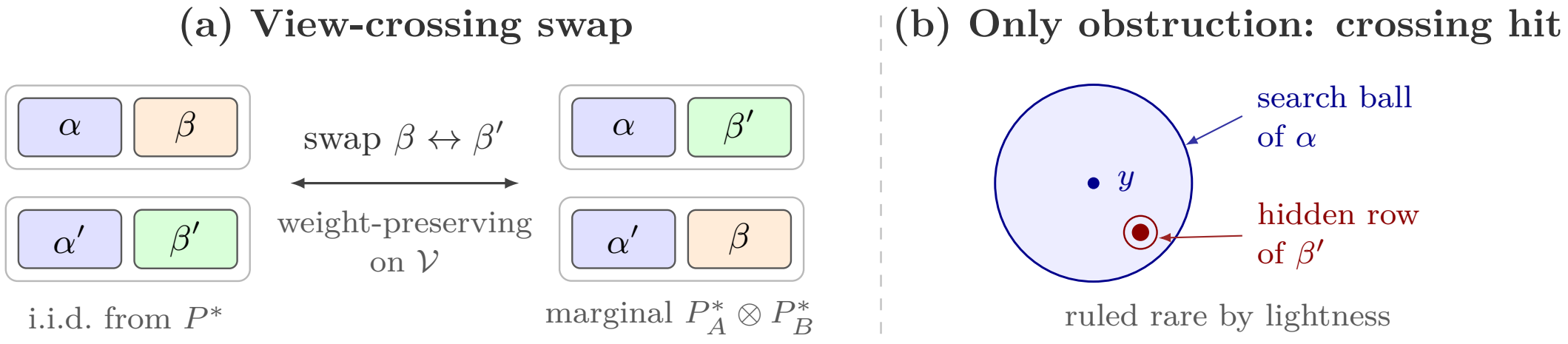

Once Eve finishes querying, $\hist$ is light, yet $P^* = P_{\hist}(\cdot \mid G)$ is still not an exact product measure: even when Alice and Bob share no hidden address, a hidden row of Bob might fall inside one of Alice's $\Find$ balls and break replayability. To measure how close $P^*$ is to $P_A^* \otimes P_B^*$, we draw two independent pairs from $P^*$ and swap Bob's views (\cref{fig:crossing}); on valid swaps the weight is unchanged, and lightness bounds the swap failure probability by $4Q\theta/g$.

\begin{lemma}[View-crossing involution]
\label{lem:ka-crossing}
Let $G$ be the event of no hidden address shared by Alice and Bob and $g = P_{\hist}(G)$. At every light history $\hist$ with $g > 0$, the conditional law $P^* = P_{\hist}(\cdot \mid G)$ is well-defined and satisfies
\begin{equation}
  \label{eq:crossing}
  g\,\TV\bigl(P^*,\; P_A^* \otimes P_B^*\bigr) \;\le\; 4 Q \theta.
\end{equation}
\end{lemma}

\begin{proof}
Fix a light history $\hist$ with $g > 0$, and draw $(\alpha,\beta), (\alpha',\beta') \sim P^*$ independently, so $(\alpha,\beta') \sim P_A^* \otimes P_B^*$. Let $\mathcal{V}$ be the set of pairs of pairs where both crossings $(\alpha,\beta')$ and $(\alpha',\beta)$ replay with $\hist$ and satisfy $G$ (\cref{fig:crossing}). We check all three replayability requirements on $(\alpha, \beta')$ (and symmetrically on $(\alpha', \beta)$):
\begin{itemize}[leftmargin=1.8em]
  \item \emph{Public messages and Eve's searches:} Each party's public messages depend only on its own view and $\hist$, so messages replay automatically; any hidden row of $\alpha$ or $\beta'$ contradicting a $\Find$ query of Eve in $\hist$ would already invalidate $(\alpha,\beta)$ or $(\alpha',\beta')$.
  \item \emph{Repeated addresses and $G$:} Under $G$, each original pair has pairwise disjoint hidden addresses (and all addresses known to Eve already match $\hist$). Hence $(\alpha, \beta')$ violates address agreement or $G$ only if a long address in $\alpha$ coincides with a hidden address of $\beta'$ (or symmetrically).
  \item \emph{Party $\Find$ queries (with exclusions):} Removing $\beta$ cannot turn a successful $\Find$ in $\alpha$ into $\perp$ because its returned record is stored inside $\alpha$. Adding $\beta'$ can alter a successful $\Find$ in $\alpha$ (by introducing a lexicographically earlier match) or turn a $\perp$ reply into a match only if $\beta'$ contains a hidden record inside that search region (still covered when dropping exclusions; symmetrically for $\beta'$ against $\alpha$).
\end{itemize}
Across both crossings there are at most $4Q$ coverage tests (one returned address and one search region per party call across the two pairs). Because $\hist$ is light, each fixed address or search region covers a hidden record of the other independent sample with $P_{\hist}$-probability at most $\theta$, hence with $P^*$-probability at most $\theta/g$. A union bound gives $(P^* \otimes P^*)(\mathcal{V}^c) \le 4Q\theta/g$.

On $\mathcal{V}$, swapping $\beta \leftrightarrow \beta'$ is an involution preserving $\mathcal{V}$ and preserving the product weight $P^*(\alpha,\beta)P^*(\alpha',\beta')$ (since weights factorize pointwise on the support of $G$). For every event $E$,
\begin{align*}
  P^*(E)
  &\;=\; \sum_{\mathcal{V},\, (\alpha,\beta) \in E} P^*(\alpha,\beta)P^*(\alpha',\beta')
    + \sum_{\mathcal{V}^c,\, (\alpha,\beta) \in E} P^*(\alpha,\beta)P^*(\alpha',\beta') \\
  &\;=\; \sum_{\mathcal{V},\, (\alpha,\beta') \in E} P^*(\alpha,\beta)P^*(\alpha',\beta')
    + \sum_{\mathcal{V}^c,\, (\alpha,\beta) \in E} P^*(\alpha,\beta)P^*(\alpha',\beta')
    \just{swap $\beta \leftrightarrow \beta'$ on $\mathcal{V}$} \\
  &\;\le\; (P_A^* \otimes P_B^*)(E) + \frac{4Q\theta}{g}.
    \just{$(P^* \otimes P^*)(\mathcal{V}^c) \le 4Q\theta/g$}
\end{align*}
Taking the supremum over $E$ and multiplying by $g$ yields~\eqref{eq:crossing}.
\end{proof}

Next, we show that a single turn starting from a light history rarely creates a first hidden intersection between Alice and Bob. The subtlety is the conditioning order: fixing Alice's whole simulated turn up front would leak which unseen rows she reads later, biasing earlier $\Find$ calls. We therefore bound unseen-row interference step-by-step using only the simulated prefix (Event~(i)), and switch to $P_A^* \otimes P_B^*$ before fixing Alice's full path independently of Bob (Event~(ii)).

\begin{lemma}[First hidden intersection]
\label{lem:ka-turn}
At any light history $\hist$ immediately before a turn, letting $G'$ denote $G$ after the turn, $\Pr_{\mathrm{true}}[G \cap (G')^c \mid \hist] \le 5Q\theta + O(N\delta)$.
\end{lemma}

\begin{proof}
Assume $g > 0$ (otherwise $P_{\mathrm{true}}(G \mid \hist) = 0$) and without loss of generality that Alice speaks next. Given full views $(\alpha, \beta, \hist)$ satisfying $G$, replacing all residual unknown long rows outside $K(\alpha, \beta, \hist)$ by their independent uniform prior $\mu_{\mathrm{unk}}$ shifts total variation by at most $N\delta$ (\cref{lem:surrogate}(iii)). Define a lazy simulated turn of Alice using only $\alpha$, $\hist$, and fresh uniform coins: on a $\Read$ to an address already in $\alpha \cup \hist$ or previously read during this turn, reuse its recorded row; on a first $\Read$ to an unseen address, sample an independent uniform row and record it; on a $\Find$, answer by searching \emph{only} rows currently in $\alpha \cup \hist$ and rows already recorded earlier in this turn.

Couple this simulated turn with the true turn (under $\mu_{\mathrm{unk}}$ on rows outside $K(\alpha, \beta, \hist)$) by supplying each first $\Read$ outside $K(\alpha, \beta, \hist)$ with the true row from $\mu_{\mathrm{unk}}$. The true and simulated turns agree identically and preserve $G$ unless, at some step $k \in [Q]$ of the simulated run, either:
\begin{itemize}[leftmargin=1.8em]
  \item \emph{Event~(i):} the $k$-th simulated call is a $\Find$ altered by some row outside $K(\alpha, \beta, \hist)$ that has not yet been read before step $k$; or
  \item \emph{Event~(ii):} the $k$-th simulated call (a $\Read$ address or $\Find$ search region) covers a hidden record of Bob in $\beta$.
\end{itemize}
We bound the two events with distinct conditionings:
\begin{itemize}[leftmargin=1.8em]
  \item \emph{Bounding Event~(i):} Fixing $(\alpha, \beta, \hist)$ under $\mu_{\mathrm{unk}}$, condition for each $k \in [Q]$ \emph{only on the simulated prefix through specifying the $k$-th query, before its answer}. Every long row outside $K(\alpha, \beta, \hist)$ not yet read remains unconditionally i.i.d.\ uniform (including rows read later), so it alters the $k$-th search with probability at most $\delta$ by~\eqref{eq:sparsity}. Averaging and summing over $k \in [Q]$ bounds Event~(i) by $Q\delta$.
  \item \emph{Bounding Event~(ii):} Passing from $P_{\mathrm{true}}(\cdot \mid \hist)$ to $P_{\hist}$ costs at most $N\delta$ (\cref{lem:surrogate}(ii)), and passing from $P^*$ to $P_A^* \otimes P_B^*$ on $G$ costs $g\,\TV(P^*, P_A^* \otimes P_B^*) \le 4Q\theta$ (\cref{lem:ka-crossing}). Under $P_A^* \otimes P_B^*$, Alice's full simulated path depends only on $(\alpha, \hist)$ and fresh coins, independent of $\beta$; conditioning on the full path fixes every call $k \in [Q]$, each covering a hidden record of $\beta$ with $P_B^*$-probability at most $\theta/g$ by lightness, contributing $g \cdot (Q\theta/g) = Q\theta$.
\end{itemize}
Summing all terms yields $5Q\theta + (2N + Q)\delta = 5Q\theta + O(N\delta)$.
\end{proof}

\subsection{The Single-Trial Guarantee}
\label{sec:ka-trial}

Initially $G$ holds vacuously, and Eve's queries can only shrink existing hidden party records (newly unseen rows enter $\hist$ directly). Summing \cref{lem:ka-turn} over all $m$ turns gives
\[
  \Pr[\neg G_{\mathrm{final}} \wedge \neg\mathrm{abort}] \;\le\; 5mQ\theta + O(mN\delta).
\]
At a terminal history $\hist$ (where $g = 0 \implies P_{\mathrm{true}}(G \mid \hist) = 0$), write $\Delta_{\hist} := P_{\mathrm{true}}[G \wedge A = B \mid \hist] - P_{\mathrm{true}}[G \wedge E_{\mathrm{one}} = B \mid \hist]$, so that
\[
  \Pr[A = B] - \Pr[E_{\mathrm{one}} = B]
  \;\le\; \Pr[\mathrm{abort}] + \Pr[\neg G_{\mathrm{final}} \wedge \neg\mathrm{abort}] + \E\bigl[\ind{\neg\mathrm{abort},\, g > 0}\,\Delta_{\hist}\bigr].
\]
At any non-aborted light terminal $\hist$ with $g > 0$, passing from $P_{\mathrm{true}}(\cdot \mid \hist)$ to $P_{\hist}$ costs at most $2N\delta$ (\cref{lem:surrogate}(ii)). Because Bob's $P_B^*$-majority bit $E_{\mathrm{one}}$ satisfies $(P_A^* \otimes P_B^*)[A = B] \le P_B^*[E_{\mathrm{one}} = B] = P^*[E_{\mathrm{one}} = B]$, \cref{lem:ka-crossing} cancels $1/g$:
\[
  P_{\hist}[G \wedge A = B] - P_{\hist}[G \wedge E_{\mathrm{one}} = B]
  \;=\; g\bigl(P^*[A = B] - P^*[E_{\mathrm{one}} = B]\bigr)
  \;\le\; g\,\TV\bigl(P^*,\, P_A^* \otimes P_B^*\bigr)
  \;\le\; 4Q\theta.
\]
Combining with \cref{lem:ka-abort} yields
\[
  \Pr[A = B] - \Pr[E_{\mathrm{one}} = B]
  \;\le\; (5m + 4)Q\theta + \frac{2(Q + 2M_E\delta)}{M_E\theta} + O\bigl((m+1)N\delta\bigr).
\]
Setting $\theta = \varepsilon / (1000(m + 1)Q)$ and $M_E = \lceil 1000Q / (\varepsilon\theta) \rceil = \poly(n)$ drives this bound below $\varepsilon/8$ eventually.

Finally, $E_{\mathrm{one}}$ runs in polynomial time relative to $\Gamma$. Candidate views have polynomial length and their unnormalized weights are polynomial-bit dyadic rationals; therefore, checking zero weight (returning $0$ immediately on malformed inputs, invalid tapes, or zero-weight histories), finding the lexicographically first $\theta$-heavy query over accessible long levels, and computing Bob's $P_B^*$-majority bit all run in polynomial space and reduce to polynomial-size $\QBF$ calls.

\subsection{Lifting to a Single Fixed Oracle}
\label{sec:ka-fixed}

The single-trial bound above averages over the random table $F$, yielding only $\E_F[\text{loss}] \le \varepsilon/8$---far too weak to survive a union bound over all $2^{O(s(n)^2\log s(n))}$ nonuniform protocols whose advice may depend on $F$. {As highlighted in nonuniform oracle-separation frameworks~\cite{BLN09}, standard countability arguments over uniform Turing machines break down against uncountable nonuniform circuit families, so fixing a single oracle requires per-size exponential concentration before taking a union bound over all circuits of size $s(n)$. In our approximate-search setting, however, independent single-trial concentration is unavailable because $\Find$'s global negative constraints couple successive executions on the same table.}

To amplify concentration before fixing $F$, we run $T$ sequential trials of $(\Pi, E_{\mathrm{one}})$ on the \emph{same} random table $F$, disclosing each trial's queried long rows to the next eavesdropper. By search sparsity, the residual table after each trial stays close to fresh uniform, turning the centered cumulative loss $\sum_{i=1}^t (L_i - \E[L_i \mid \mathcal{F}_{i-1}])$ into a bounded-difference martingale that concentrates exponentially fast via Azuma's inequality. Once $F$ is fixed, our final eavesdropper simply draws a uniform index $j \in [T]$, privately simulates $j - 1$ executions on $F$ to assemble the disclosed history, and runs $E_j$ on the real transcript.

\begin{proof}[Proof of \cref{thm:main}(b)]
\noindent\textbf{Multi-trial conditioning.}\enspace
Fix a protocol size bound $s(n) = n^c$, an inverse polynomial $\varepsilon(n) = n^{-d}$, and a classical protocol $\Pi$ of size at most $s(n)$. Fix and condition on all exposed short tables ($u \le \ell^2$) from the outset. Run $T$ sequential trials of $(\Pi, E_{\mathrm{one}})$ on the same random table $F$, exposing after each trial $t \in [T]$ all views, tapes, queries, and replies of Alice, Bob, and $E_t$, and passing every previously returned long record to the next trial's eavesdropper $E_{t+1}$.

Condition on the complete history $\mathcal{F}_{t-1}$ of the first $t - 1$ trials (including all fixed short tables), letting $D_{t-1}$ be the set of revealed long rows passed to $E_t$. Fix any realizable $\mathcal{F}_{t-1}$, and consider the independent uniform prior $\mu_{\mathrm{unk}}$ strictly over all undisclosed \emph{long} rows outside $D_{t-1}$. Let $E$ be the event that \emph{no undisclosed long row would change any recorded reply} in $\mathcal{F}_{t-1}$ (for a failed search, no non-excluded undisclosed row matches; for a successful search returning $\iota_1$, no non-excluded undisclosed row with index $\iota < \iota_1$ matches; later matches or excluded rows remain unrestricted). By deterministic replay, the conditional law of the residual long table $F_{\mathrm{rest}}$ outside $D_{t-1}$ is exactly $\mathcal{L}(F_{\mathrm{rest}} \mid \mathcal{F}_{t-1}) = \mu_{\mathrm{unk}}(\cdot \mid E)$.

Since $\mathcal{F}_{t-1}$ contains at most $(t - 1)(Q + M_E) = (t - 1)N$ long searches and each is altered under $\mu_{\mathrm{unk}}$ with probability at most $\delta$ by~\eqref{eq:sparsity}, the conditioning identity $\TV(\mu_{\mathrm{unk}}(\cdot \mid E), \mu_{\mathrm{unk}}) = 1 - \mu_{\mathrm{unk}}(E)$ gives
\[
  \TV\bigl(\mu_{\mathrm{unk}}(\cdot \mid E),\, \mu_{\mathrm{unk}}\bigr) \;\le\; (t - 1)N\delta \;\le\; TN\delta.
\]
Switching the residual long table from $\mu_{\mathrm{unk}}(\cdot \mid E)$ to $\mu_{\mathrm{unk}}$ with initial public set $D_0 = D_{t-1}$ (keeping $D_{t-1}$ public and never hidden), the single-trial analysis of \cref{sec:ka-posterior,sec:ka-analysis,sec:ka-trial} (\cref{lem:surrogate,lem:ka-abort,lem:ka-crossing,lem:ka-turn}) applies directly to trial $t$ under $\mu_{\mathrm{unk}}$. Since $L_t := \ind{A_t = B_t} - \ind{E_t = B_t} \in [-1, 1]$, transferring back to $\mu_{\mathrm{unk}}(\cdot \mid E)$ adds at most $2TN\delta$:
\[
  \E[L_t \mid \mathcal{F}_{t-1}] \;\le\; \frac{\varepsilon}{8} + 2TN\delta \;\le\; \frac{\varepsilon}{4}
\]
for all large $n$ (as $T = \poly(n)$ and $\delta = \negl(n)$).

\pstep{Azuma and Markov concentration.}
Let $Z = \frac{1}{T}\sum_{t=1}^T L_t \in [-1, 1]$. Azuma's inequality on $L_t - \E[L_t \mid \mathcal{F}_{t-1}] \in [-2, 2]$ yields $\Pr[Z > \varepsilon/2] \le \exp(-\Omega(T\varepsilon^2))$. Since $Z \le 1$, we have $\E[Z \mid F] \le \varepsilon/2 + \Pr[Z > \varepsilon/2 \mid F]$, so Markov's inequality over $F$ gives
\begin{align*}
  \Pr_F\bigl[\E[Z \mid F] > \varepsilon\bigr]
  &\;\le\; \Pr_F\Bigl[\Pr\Bigl[Z > \frac{\varepsilon}{2} \;\Big|\; F\Bigr] > \frac{\varepsilon}{2}\Bigr] \\
  &\;\le\; \frac{2}{\varepsilon}\,\Pr\Bigl[Z > \frac{\varepsilon}{2}\Bigr] \just{Markov} \\
  &\;\le\; O(\varepsilon^{-1})\exp\bigl(-\Omega(T\varepsilon^2)\bigr). \just{Azuma}
\end{align*}
Choosing $T$ to be a power of two of size $T = \poly(n)\cdot s(n)^2 \log s(n) / \varepsilon^2$ beats the union bound over all $2^{O(s(n)^2\log s(n))}$ protocol descriptions (including all short-level advice) and stays summable over $n$. Intersecting over all countably many $(c, d) \in \mathbb{N}^2$ gives a probability-one set of tables $F$ satisfying the following quantifier order
\[
  \forall c, d \in \mathbb{N},\;\; \exists n_0(F, c, d),\;\; \forall n \ge n_0,\;\; \forall \Pi_n \text{ of size } \le n^c:\quad \E[Z \mid F] \;\le\; n^{-d}.
\]

\pstep{Fixed-table eavesdropper $E_{\Pi,\varepsilon}$.}
Against this fixed table $F$, define $E_{\Pi,\varepsilon}$ as follows: draw uniform $j \in [T]$ (exact with $\log T$ fair bits), privately simulate $j - 1$ sequential trials of $(\Pi, E_1, \dots, E_{j-1})$ on the static table $F$ using fresh independent protocol and eavesdropper tapes for each trial (accumulating revealed records into $D_{t-1}$ and passing $D_{t-1}$ to $E_t$), and run $E_j$ on the real transcript. Conditional on $F$, the simulated tapes of trials $1, \dots, j - 1$ are independent of the real trial's protocol and eavesdropper tapes, so $(\text{simulated trials}, \text{real trial}, E_j)$ has trial $j$'s exact joint distribution, yielding
\[
  \Pr[A = B \mid F] - \Pr[E_{\Pi,\varepsilon} = B \mid F]
  \;=\; \frac{1}{T}\sum_{j=1}^T \E[L_j \mid F]
  \;=\; \E[Z \mid F] \;\le\; \varepsilon(n),
\]
proving \cref{thm:main}(b) on this probability-one set. For an arbitrary inverse-polynomial loss, take $d$ large enough that $n^{-d}\leq\varepsilon(n)$ eventually.
\end{proof}

\subsection{Proof of the Core Separation}
\label{sec:core-proof}

\begin{proof}[Completion of the proof of \cref{thm:main}]
Both part~(a) (\cref{thm:zerobit}) and part~(b) (\cref{sec:ka-fixed}) hold on probability-one sets of tables $F$. Their intersection therefore still has probability one; fixing any $F$ in this intersection yields a single oracle $\Gamma$ that simultaneously supports the ideal zero-bit PRC and defeats all polynomial-size protocols.

For standard key agreement (pseudorandom first key bit given transcript), comparing $E_{\Pi,\varepsilon}$ with the challenge bit matches with probability $\ge \Pr[A = B] - \varepsilon = 1 - \varepsilon - \negl(n)$ under the real key versus $1/2$ under uniform (advantage $\ge 1/4 - \negl(n)$ at $\varepsilon = 1/4$). For PKE, Alice sends $pk \leftarrow \Gen_{\mathrm{PKE}}(1^n)$, Bob sends $ct \leftarrow \Enc_{\mathrm{PKE}}(pk, B)$ for fair $B$, and Alice outputs $A = \Dec_{\mathrm{PKE}}(sk, ct)$ ($\perp \mapsto 0$); correctness gives $\Pr[A = B] \ge 1 - \negl(n)$ while CPA caps prediction at $1/2 + \negl(n)$, broken by $E_{\Pi, 1/4}$ with advantage $\ge 1/4 - \negl(n)$. Both preclude \cref{def:transformation} via \cref{lem:transfer}.

\pstep{Explicit random tapes and chosen keys.}
For the zero-bit source at its native length, the uniform unbounded oracle machine $A^O$ of \cref{rem:uniform-adv}(iii) queries \emph{only} the source primitive $O$ (never $\Gamma$ directly), using the identity $\Enc((v,0^u);\iota)=F_u(v,\iota)$ from \cref{thm:zerobit}(a) (which the encoder retains even at exceptional small lengths; \cref{sec:tape-resize}). Scanning all $2^{h_u}$ indices via internal $O$-calls emulates $\Find$, and evaluating $\QBF$ locally (matching the immediate-$0$ rule on malformed inputs or zero-weight histories) reproduces $E_{\Pi, 1/4}$ identically on every $(\text{transcript}, \text{tape})$ without exposing $A^O$'s internal $O$-queries or charging its internal work in \cref{lem:transfer}.
\end{proof}

\subsection{Consequences for Public-Key Cryptography}
\label{sec:incomp}

The forward separation uses the fixed-oracle computational framework of \cref{thm:main} (\cref{def:transformation} and computational RTV~\cite{RTV04}). The reverse direction uses a distinct query-bounded \emph{distributed crypto-oracle model} instantiating Lin, Mook, and Wichs~\cite{LMW25} for PRCs, combined with Garg, Gunn, and Wang~\cite{GGW25}; unifying both directions under a single fixed-oracle computational model such as \cref{def:transformation} would additionally require lifting~\cite{GGW25}'s statistical separation relative to a random crypto oracle to a fixed-oracle computational separation. We make the two models completely explicit below.

\begin{definition}[Distributed-oracle PRC instantiation of~\cite{LMW25}]
\label{def:dist-prc}
Let $I = B^R$ be an oracle distribution indexed by a private uniform random oracle $R$. We say a zero-bit PRC $(\Gen', \Enc', \Dec')$ with oracle access to $I$ is \emph{jointly $(\BSC_q\text{-robust, sound, and }\poly(n)\text{-query secure})$ relative to $I$} if, in the \emph{single joint draw} over $R$ and all internal coins:
\begin{enumerate}[label=(\alph*), leftmargin=2em]
  \item \emph{Joint $\BSC_q$ robustness:} $\Pr_{R, sk, \Enc', \BSC_q, \Dec'}\bigl[\Dec'^{B^R}(sk, \BSC_q(\Enc'^{B^R}(sk))) = 1\bigr] = 1 - \negl(n)$;
  \item \emph{Joint soundness:} for every fixed $y \in \{0,1\}^{u(n)}$, $\Pr_{R, sk, \Dec'}\bigl[\Dec'^{B^R}(sk, y) = 1\bigr] \le \negl(n)$; and
  \item \emph{Joint query-bounded security:} for every pair of polynomials $q(n), t(n)$ and every $R$-independent unbounded adversary $\mathcal{A}$ (whose description may depend on the public oracle distribution $I$ but not on the sampled $R$) making at most $t(n)$ challenge encoding queries and at most $q(n)$ queries to $B^R$, writing $\Delta_R(\mathcal{A}) := \Pr[\mathsf{Exp}_{\mathrm{real}}(\mathcal{A}^{B^R}, R) = 1] - \Pr[\mathsf{Exp}_{\mathrm{ideal}}(\mathcal{A}^{B^R}, R) = 1]$ for the signed acceptance difference at fixed $R$, we have $|\E_R[\Delta_R(\mathcal{A})]| \le \negl(n)$ (note that this joint signed-expectation bound is distinct from both $\E_R[|\Delta_R(\mathcal{A})|]$ and per-fixed-$R$ asymptotics).
\end{enumerate}
Instantiating the general distributed-oracle framework of~\cite[Defs.~2.3--2.4]{LMW25} (analogous to their SK-DEPIR instantiation in~\cite[Def.~2.2]{LMW25}) for IND-CPA PKE and PRCs tolerating a constant fraction of errors, a \emph{distributed-oracle fully black-box construction} $(C, S)$ requires that whenever $P^{B^R}$ satisfies IND-CPA correctness and joint $\poly(n)$-$B^R$-query security over $(R, \text{coins})$, the construction $C^{P^{B^R}}$ satisfies joint robustness and joint soundness over $(R, \text{coins})$, and any $R$-independent unbounded adversary $\mathcal{A}^{B^R}$ making $t(n) = \poly(n)$ challenge encoding queries and $q(n) = \poly(n)$ queries to $B^R$ that breaks $C^{P^{B^R}}$ with non-negligible $|\E_R[\Delta_R(\mathcal{A})]|$ yields a PPT reduction $S^{B^R, \mathcal{A}^{B^R}}$ breaking $P^{B^R}$ with non-negligible joint advantage $|\E_R[\Delta_R^{\mathrm{PKE}}(S)]|$ while accumulating at most $\poly(n)$ total $B^R$-queries across all calls (including those made via $\mathcal{A}^{B^R}$).
\end{definition}

\begin{corollary}[Two-way classical fully black-box incomparability with PKE]
\label{cor:incomp}
Fix a rational substitution fraction $0<p<1/2$. The following separations hold for zero-bit secret-key PRCs both in the general primitive class and for any prescribed polynomial-time computable codeword length $u(n)=\Theta(n^c)$ with $c > 0$ (e.g.\ $u(n)=n$).
\begin{enumerate}[label=(\roman*), leftmargin=2em]
  \item Such secret-key PRCs do not fully black-box imply IND-CPA PKE or KA in our fixed-oracle model (\cref{def:transformation}) or in standard computational RTV~\cite[Def.~3, Lem.~1(7)]{RTV04}; at native codeword lengths under explicit-tape chosen-key interfaces, the separation also directly rules out behavioral oracle-adversary reductions (\cite[Def.~3]{RTV04} under the behavioral semantics of~\cite[App.~B]{BBF13}, and~\cite[Def.~2.3]{LMW25}) via our uniform $O$-only oracle machine $A^O$ (explicitly excluding oracle-free adversaries forbidden from querying $O$; see \cref{tab:models}).
  \item IND-CPA PKE does not fully black-box imply such PRCs in the distributed crypto-oracle model of \cref{def:dist-prc} (instantiating~\cite[Defs.~2.3--2.4, 3.1]{LMW25}, where the reverse separation rules out every sound codeword length $u(n) = \omega(\log n)$).
\end{enumerate}
\end{corollary}

\begin{schemebox}{Stateless Deterministic PPT PKE Crypto Oracle $I = B^R$ (\cite[Def.~3.1]{LMW25})}
At each unary $1^n$, derive six domain-separated random functions from $R$: four $2n$-bit functions $R_{\mathrm{pk}}, R_{\mathrm{mac}}, R_{\mathrm{ct}}, R_{\mathrm{cm}}$, an $n$-bit $R_{\mathrm{hid}}$, and a $1$-bit $R_{\mathrm{pad}}$ (malformed calls return $\perp$):
\begin{enumerate}[label=(\arabic*), leftmargin=1.8em]
  \item $B^R(\mathsf{pk}, 1^n, sk)$ ($sk \in \{0,1\}^n$): set $u = R_{\mathrm{pk}}(1^n, sk)$, $c = sk \oplus R_{\mathrm{hid}}(1^n, u)$, $t = R_{\mathrm{mac}}(1^n, u, c)$; return $pk = (u, c, t)$.
  \item $B^R(\mathsf{enc}, 1^n, pk, b, r)$ ($pk = (u, c, t)$, $b \in \{0,1\}$, $r \in \{0,1\}^n$): check $t = R_{\mathrm{mac}}(1^n, u, c)$, set $sk' = c \oplus R_{\mathrm{hid}}(1^n, u)$, check $u = R_{\mathrm{pk}}(1^n, sk')$ (else $\perp$), and return $ct = (v, e, \tau)$ with $v = R_{\mathrm{ct}}(1^n, sk', b, r)$, $e = b \oplus R_{\mathrm{pad}}(1^n, sk', v)$, $\tau = R_{\mathrm{cm}}(1^n, sk', v, e)$.
  \item $B^R(\mathsf{dec}, 1^n, sk, ct)$ ($ct = (v, e, \tau)$): check $\tau = R_{\mathrm{cm}}(1^n, sk, v, e)$ (else $\perp$) and return $e \oplus R_{\mathrm{pad}}(1^n, sk, v)$.
\end{enumerate}
\end{schemebox}

To make the probability order in part~(ii) completely explicit before proving \cref{cor:incomp}, we record how \cref{def:dist-prc} bridges directly to the statistical secret-oracle PRC notion of~\cite[Def.~1]{GGW25}.

\begin{stepclaim}[Joint-draw experiment and statistical PRC bridge]
\label{clm:dist-bridge}
Let $I = B^R$ be a crypto oracle driven by a private uniform random oracle $R$, and let $(\Gen', \Enc', \Dec')$ be a zero-bit binary PRC of length $u(n)$ relative to $B^R$ satisfying \cref{def:dist-prc}(a)--(c) in the joint draw over $R$ and all internal coins. Then for every polynomial $t = t(n)$, writing $P_{R, sk}$ for the codeword distribution of $\Enc'^{B^R}(sk)$ at fixed $(R, sk)$,
\[
  \TV\Bigl(\E_{R, sk}\bigl[P_{R, sk}^{\otimes t}\bigr],\; \U_{u(n)}^{\otimes t}\Bigr)
  \;=\; \sup_{D} \bigl|\E_R[\Delta_R(D)]\bigr|
  \;\le\; \negl(n),
\]
where the supremum runs over all $R$-independent Boolean distinguishers $D : (\{0,1\}^{u(n)})^t \to \{0,1\}$ making $t$ encoding queries and zero $B^R$-queries. In particular, $(\Gen', \Enc', \Dec')$ is a statistically secure zero-bit PRC tolerating a constant fraction of errors relative to $B^R$ in the sense of~\cite[Def.~1, Cor.~4]{GGW25}.
\end{stepclaim}

\begin{proof}[Proof of \cref{clm:dist-bridge}]
In the joint-draw experiment where $R$ and $sk \leftarrow \Gen'^{B^R}(1^n)$ are sampled once and shared by all $t$ encoding calls (with independent encoding coins), an $R$-independent distinguisher $D$ making $t$ encoding queries and zero $B^R$-queries receives a $t$-tuple drawn from the mixture $\E_{R, sk}[P_{R, sk}^{\otimes t}]$ in $\mathsf{Exp}_{\mathrm{real}}$ and from $\U_{u(n)}^{\otimes t}$ in $\mathsf{Exp}_{\mathrm{ideal}}$. Hence
\[
  \E_R[\Delta_R(D)]
  \;=\; \Pr_{x \sim \E_{R, sk}[P_{R, sk}^{\otimes t}]}[D(x) = 1] - \Pr_{u \sim \U_{u(n)}^{\otimes t}}[D(u) = 1].
\]
Taking the supremum of $|\E_R[\Delta_R(D)]|$ over all $R$-independent Boolean functions $D$ yields the exact total variation distance $\TV(\E_{R, sk}[P_{R, sk}^{\otimes t}], \U_{u(n)}^{\otimes t})$ (achieved by the $R$-independent optimal Bayes distinguisher $D^*$ depending only on the marginal mixture $\E_{R, sk}[P_{R, sk}^{\otimes t}]$). Since $D^*$ is an $R$-independent unbounded zero-$B^R$-query adversary, the joint security hypothesis gives $\TV(\E_{R, sk}[P_{R, sk}^{\otimes t}], \U_{u(n)}^{\otimes t}) = |\E_R[\Delta_R(D^*)]| \le \negl(n)$. Together with joint $\BSC_q$ robustness and joint soundness (where $R$ is private to the oracle $B^R$ and not given to the distinguisher), this matches all premises of~\cite[Def.~1, Thm.~3, Cor.~4]{GGW25}.
\end{proof}

\begin{proof}[Proof of \cref{cor:incomp}]
\noindent\textbf{Forward direction ($\text{PRC} \not\Rightarrow_{\mathrm{FBB}} \text{KA/PKE}$).}\enspace
We distinguish two interface branches (summarized in \cref{tab:models} of \cref{app:framework}; in both branches, any prescribed polynomial-time computable length $u(n) = \Theta(n^c)$ with $c > 0$ satisfies $n = \poly(u)$, preserving super-polynomial source security by \cref{sec:tape-resize}):
\begin{itemize}[leftmargin=1.8em]
  \item \emph{Native length with explicit-tape chosen-key interface:} The zero-advice uniform unbounded oracle machine $A^O$ of \cref{sec:core-proof} internally queries \emph{only} the source primitive $O$ (not $\Gamma$) and matches the polynomial-size $\Gamma$-circuit $E_{\Pi, 1/4}$ on every external $(\text{transcript}, \text{tape})$ input, without exposing its internal $O$-queries to the reduction. Substituting the polynomial-size $\Gamma$-implementations of $O$ and $A^O$ into any PPT oracle reduction $S^{O, A^O}$ yields a polynomial-size $\Gamma$-circuit contradicting \cref{thm:main}(a). This directly rules out \cref{def:transformation} as well as behavioral oracle-adversary reductions (\cite[Def.~3]{RTV04} under the behavioral semantics of~\cite[App.~B]{BBF13}, and~\cite[Def.~2.3]{LMW25} directly from the reduction requirement without invoking unconditional query-bounded security); we do \emph{not} claim a direct separation against oracle-free adversaries forbidden from querying $O$.
  \item \emph{Arbitrary prescribed polynomial-time computable length $u(n) = \Theta(n^c)$ ($c > 0$) or fresh-coins-only interface:} Here $O$'s encoder need not expose every level $u \ge 1$ directly (e.g., $u(n) = n^2$ touches only square levels). Our fixed-oracle separation directly rules out arbitrary table-dependent adversaries $A$ in \cref{def:transformation} (via \cref{lem:transfer}), and rules out standard computational RTV reductions~\cite[Defs.~2--3, Lem.~1(7)]{RTV04} via \emph{computational relativization}: relative to the fixed oracle $\Gamma$, both $O^\Gamma$ and the uniform oracle-aided eavesdropper $A^\Gamma = E_{\Pi, 1/4}$ run in polynomial time with access to $\Gamma$, so $S^{\Gamma, O^\Gamma, A^\Gamma}$ is a polynomial-size $\Gamma$-circuit contradicting \cref{thm:main}(a). Because our fixed-table security holds against polynomial-size $\Gamma$-circuits rather than unbounded-computation query-bounded adversaries, we do \emph{not} invoke~\cite[Lem.~2.5]{LMW25} in this forward branch (applying only to computational relativizing reductions).
\end{itemize}

\pstep{Reverse direction ($\text{IND-CPA PKE} \not\Rightarrow_{\mathrm{FBB}} \text{constant-error-fraction PRC}$).}
Unlike the forward direction (which uses our fixed-oracle computational framework \cref{def:transformation} and computational RTV), the reverse direction works in the distributed crypto-oracle model of \cref{def:dist-prc} relative to the boxed crypto oracle $I = B^R$ (\cite[Def.~3.1]{LMW25}). By \cref{def:dist-prc} (instantiating~\cite[Lem.~2.5]{LMW25}), any distributed-oracle fully black-box construction $(C, S)$ from IND-CPA PKE to a PRC tolerating a constant fraction of errors automatically transfers joint-draw PKE correctness and joint $\poly(n)$-$B^R$-query IND-CPA security to joint-draw robustness, joint soundness, and joint $\poly(n)$-$B^R$-query security of $C^{P^{B^R}}$---avoiding any invalid passage from per-fixed-$R$ asymptotics to joint-draw probabilities---and \cref{clm:dist-bridge} then bridges those joint-draw guarantees to~\cite{GGW25}.

Define $\Gen(1^n)$ to draw $sk \sim \U_n$ and output $pk = B^R(\mathsf{pk}, 1^n, sk)$; let $\Enc(pk, b)$ draw $r \sim \U_n$ and output $B^R(\mathsf{enc}, 1^n, pk, b, r)$; and let $\Dec(sk, ct) = B^R(\mathsf{dec}, 1^n, sk, ct)$. This scheme has \emph{perfect} correctness for every $R$. In the joint IND-CPA experiment over $(R, sk^*, r^*, b^*)$ with an $R$-independent unbounded $q$-query adversary $\mathcal{A}^{B^R}$ ($q = \poly(n)$), lazy sampling of $R$ makes the initial challenge $(pk^*, ct^*)$ exact uniform and independent of $(sk^*, r^*, b^*)$. Let $\mathcal{E}_{\mathrm{bad}}$ hold if $\mathcal{A}$ queries $\mathsf{pk}(1^n, sk^*)$, $\mathsf{dec}(1^n, sk^*, \cdot)$, or $\mathsf{enc}(1^n, pk^*, \cdot, r^*)$ (probability $\le 2q 2^{-n}$), forges an unqueried $pk \neq pk^*$ passing $R_{\mathrm{mac}}$ ($\le q 2^{-2n}$), or collides on $2n$-bit outputs of $R_{\mathrm{pk}}$ or $R_{\mathrm{ct}}$ ($\le O(q^2 2^{-2n})$). Outside $\mathcal{E}_{\mathrm{bad}}$, queries never touch $R_{\mathrm{pad}}(1^n, sk^*, v^*)$ (and queries at $n' \neq n$ are domain-separated), making the joint distribution of $\mathcal{A}$'s view identical for $b^* \in \{0,1\}$. Hence $|\E_R[\Delta_R(\mathcal{A})]| \le 2\Pr_{R, \mathrm{coins}}[\mathcal{E}_{\mathrm{bad}}] = O(q 2^{-n}) = \negl(n)$, establishing unconditional IND-CPA PKE relative to $B^R$ in the joint-draw sense of~\cite[Def.~2.4]{LMW25}.

By \cref{def:dist-prc} (instantiating~\cite[Lem.~2.5]{LMW25}), any distributed-oracle fully black-box construction of one of our constant-error-fraction PRC families from IND-CPA PKE yields an unconditional PRC $(\Gen, \Enc, \Dec)$ relative to $B^R$ satisfying the joint-draw completeness, soundness, and $\poly(n)$-$B^R$-query security guarantees over $(R, \mathrm{coins})$ (for any $R$-independent unbounded $\poly(n)$-$B^R$-query adversary $\mathcal{A}$ breaking $C^{P^{B^R}}$ with non-negligible $|\E_R[\Delta_R(\mathcal{A})]|$, the PPT reduction $S^{B^R, \mathcal{A}^{B^R}}$ would make $\poly(n)$ $B^R$-queries and break $P^{B^R}$ in the joint draw, contradicting the IND-CPA bound above). Setting $\Enc'(sk) = \Enc(sk, 0^{k(n)})$ and $\Dec'(sk, y) = \ind{\Dec(sk, y) = 0^{k(n)}}$ at lengths where $k(n) > 0$, while retaining $(\Enc, \Dec)$ unchanged when $k(n) = 0$, gives a zero-bit PRC satisfying \cref{def:dist-prc}(a)--(c) for any fixed rational $0 < q < p$ (since $\Pr[\mathrm{wt}(\BSC_q) > \lfloor p u(n) \rfloor] = \exp(-\Omega(u(n))) = \negl(n)$ for every sound $u(n) = \omega(\log n)$, and universal edits cover $\BSC_q$ at $a = d_0 = 0$; ideal security implies standard pseudorandomness). \Cref{clm:dist-bridge} then yields a statistically secure zero-bit PRC tolerating a constant fraction of errors relative to $B^R$ (\cite[Def.~1]{GGW25}), contradicting~\cite[Thm.~3, Cor.~4]{GGW25}.
\end{proof}

\paragraph{Secret-key and public-key PRCs.}
In the reverse direction between PRC variants, a public-key zero-bit PRC already implies bit encryption (encode the signal for $1$ and output an independent uniform word for $0$, with correctness from uncorrupted robustness and soundness and IND-CPA security from public-key pseudorandomness) and also yields a standard secret-key zero-bit PRC simply by hiding the public key. Combining this with \cref{thm:main} establishes a strict fully black-box separation between standard secret-key and public-key PRCs, completing the core separation.

A natural follow-up question is whether a black-box construction of key agreement could exploit capabilities absent from a zero-bit code---such as positive-rate payloads, deterministic worst-case unique decoding, or resilience to insertions and deletions. Part~\ref{part:stronger} shows that none of these stronger guarantees suffices.

\clearpage
\part{Strengthening the Separation}\label{part:stronger}
\section{Stronger PRCs Relative to the Same Oracle}
\label{sec:multibit}

Because a zero-bit code supports only detection, a black-box construction of key agreement might conceivably rely on a stronger secret-key PRC that also encodes messages or handles richer error models. In this section, we show that the exact same fixed oracle $\Gamma$ of \cref{sec:oracle-def} already supports three stronger PRC families: positive-rate ideal substitution codes for oblivious channels up to $p < 1/2$ (\cref{sec:pos-rate}), positive-rate ideal substitution codes with deterministic worst-case unique decoding up to the Plotkin bound $p < 1/4$ (\cref{sec:entire-ball}), and $\QBF$-free universal PRCs carrying $o(n)$ bits over memoryless stochastic edit channels (\cref{sec:univ-multibit}). \Cref{sec:simultaneous} then combines all four families into a single simultaneous separation (\cref{thm:strong}).

\subsection{Positive-Rate Ideal Substitution PRCs (\texorpdfstring{$p < 1/2$}{p < 1/2})}
\label{sec:pos-rate}

We construct two complementary positive-rate ideal substitution families. In this subsection (\cref{thm:pos-rate}), using the slack $r_u/u \to 1/2 > p$, we achieve every fixed $p < 1/2$ under randomized ideal decoding and single-codeword oblivious-channel robustness (without claiming worst-case entire-ball unique decoding above the Plotkin threshold $1/4$). In \cref{sec:entire-ball} (\cref{thm:entire-ball}), we achieve deterministic worst-case unique decoding throughout the entire Hamming ball up to the Plotkin-optimal radius $p < 1/4$.

To obtain \cref{thm:pos-rate}, we embed a random linear payload under a secret coordinate permutation $\pi$ and mask $\mu$:

\begin{schemebox}{Positive-Rate Ideal Substitution PRC at Level $u$ (\cref{thm:pos-rate}; full proof in \cref{app:pos-rate-proof})}
Fix valid rationals $0 < \beta < 1/2 - p$, $p < p' < 1/2$, and $0 < R < 1 - H_2(p')$. Set $b = \lfloor \beta u \rfloor$, $k = \lfloor Rb \rfloor$, $j = \lfloor pu \rfloor$, and let $I_{\mathrm{pay}}$ denote the last $b$ coordinates of $[u]$.
\begin{itemize}[leftmargin=1.5em]
  \item $\Gen(1^u)$: Sample independent uniform $v \in \{0,1\}^{h_u}$, mask $\mu \in \mathbb{F}_2^u$, permutation $\pi \in S_u$, and matrix $M \in \mathbb{F}_2^{b \times k}$; output $sk = (v, \mu, \pi, M)$.
  \item $\Enc(sk, m)$ ($m \in \mathbb{F}_2^k$): Sample fresh $\iota \sim \U_{h_u}$ and output $X = \pi\bigl(F_u(v, \iota) \oplus (0^{u - b} \| M m)\bigr) \oplus \mu$.
  \item $\Dec(sk, y)$ ($y \in \mathbb{F}_2^u$): Unmask $z = \pi^{-1}(y \oplus \mu)$ and enumerate up to $u$ rows within distance $r_u$ via $\Find(1^u, v, z, r_u, \Lambda)$ (rejecting if $u$ rows are reached). For each returned $(\iota, F_\iota)$, retain $(\iota, m')$ iff $\QBF$ finds a \emph{unique} $m' \in \mathbb{F}_2^k$ satisfying
  \begin{equation}
    \label{eq:pos-rate-dec}
    \dH\bigl(z,\; F_\iota \oplus (0^{u-b}\|Mm')\bigr) \;\le\; j
    \quad\text{and}\quad
    \dH\bigl(z_{I_{\mathrm{pay}}},\; (F_\iota)_{I_{\mathrm{pay}}} \oplus M m'\bigr) \;\le\; \lfloor p' b \rfloor.
  \end{equation}
  Sample uniformly from the retained list by record and return its $m'$ (or $\perp$ if empty).
\end{itemize}
\end{schemebox}

\begin{theorem}[Positive-rate ideal substitution PRCs for every $p < 1/2$]
\label{thm:pos-rate}
On almost every fixed table $F$ of \cref{sec:oracle-def}, for every fixed rational substitution fraction $0 \le p < 1/2$, $\Gamma$ supports a positive-rate (linear message length $k = \Theta(u)$, rate $R(p) > 0$) ideal secret-key binary substitution PRC at radius $j = \lfloor pu \rfloor$ under the \emph{record-uniform} randomized ideal decoding game of \cref{sec:prc-defs} (one formal interpretation of~\cite[\S5.1, Def.~5]{AACDG25}), with $\QBF$-aided decoding, soundness $\delta_u = \negl(u)$, oblivious-channel robustness, and concrete subexponential ideal security $2^{\Omega(\sqrt{u})}$ against $\Gamma$-circuits (without claiming multi-codeword adaptive robustness or worst-case unique decoding when $p \ge 1/4$).
\end{theorem}

Since $j + b \le r_u$ eventually, \cref{lem:programming}, without-replacement Hoeffding on $\pi$, and random-linear uniqueness on $M$ establish $2^{\Omega(\sqrt{u})}$ fixed-table ideal security and oblivious-channel robustness; the complete proof is given in \cref{app:pos-rate-proof}.

\begin{remark}[Alternative tie-breaking rules and the $1/4$ barrier of~\cite{AACDG25}]
\label{rem:quarter-barrier}
In the coupled real/ideal experiment of \cref{app:pos-rate-proof}, outside an event of probability $o(1/S)$ per trial, the real decoder's retained list equals the exact ideal matching multiset on every decoding query. Consequently, changing only the decoder's final post-processing on the retained list yields immediate variants carrying the exact same \cref{lem:programming} fixed-table ideal security proof ($2^{\Omega(\sqrt{u})}$) and oblivious-channel robustness:
\begin{enumerate}[label=(\roman*), leftmargin=2em]
  \item sampling uniformly over \emph{distinct} retained messages matches distinct-message ideal decoding; and
  \item returning $\perp$ whenever two distinct messages appear matches~\cite[Def.~6, Fig.~1]{Cao26} at the equivalent integer threshold.
\end{enumerate}

This clarifies a subtle distinction among three notions once $p \ge 1/4$:
\begin{enumerate}[label=(\arabic*), leftmargin=2em]
  \item the formal randomized ideal experiment of~\cite[\S5.1, Def.~5]{AACDG25};
  \item \emph{multi-codeword adaptive robustness}---requiring any issued codeword $w_t$ for $m_t$ to decode to $m_t$ under arbitrary weight-$\le \lfloor pu \rfloor$ errors despite other issued codewords, which underlies the informal $1/4$ barrier discussed in~\cite[\S2.3--\S2.4]{AACDG25}; and
  \item our record-uniform ideal decoding rule together with the distinct-message and ambiguity-rejection variants above.
\end{enumerate}
Already at $p = 1/4$, two ideal uniform words $w_0, w_1$ of distinct messages satisfy $\Pr[\dH(w_0, w_1) \le 2\lfloor u/4 \rfloor] = 1/2 + o(1)$, yielding a shared midpoint that transfers to real encodings via pseudorandomness. For $p > 1/4$, on ideal records $(m, w_1), (m, w_2), (m', w_3)$, the coordinatewise majority $y = \mathrm{Maj}(w_1, w_2, w_3)$ falls inside all three decoding balls with high probability---causing record-uniform decoding to output $m$ with probability $2/3$, distinct-message decoding to output $m$ with probability $1/2$, and ambiguity rejection to output $\perp$. Thus, once $p \ge 1/4$, the formal randomized ideal experiment of~\cite[Def.~5]{AACDG25} (together with oblivious-channel robustness) does \emph{not} itself imply multi-codeword adaptive robustness; deterministic worst-case unique decoding inherently requires $p < 1/4$ (\cref{thm:entire-ball}).
\end{remark}

\subsection{Deterministic Worst-Case Unique Decoding (\texorpdfstring{$p < 1/4$}{p < 1/4})}
\label{sec:entire-ball}

By the Plotkin bound, $p < 1/4$ is the optimal decoding radius for binary codes of linear message length ($k = \Theta(n)$) with worst-case unique decoding across the entire Hamming ball. To let $\Find$ locate the row index $\iota$ \emph{without} knowing the payload $Mm$---and regardless of where an adversarial error pattern lands---we pair two level-$a$ rows ($a = \lceil n/2 \rceil$), placing $P_\iota = T_\iota \oplus Mm$ in the first half and $P_\iota \oplus H_\iota$ in the second half. Upon unmasking, XORing the two halves algebraically cancels $P_\iota$ (and hence $Mm$) on every overlapping coordinate, exposing a noisy copy of $H_\iota$ within distance $j + s \le r_a$ and achieving rate approaching $\frac{1}{2}(1 - H_2(2p))$:

\begin{schemebox}{Paired-Row Worst-Case Unique-Decoding PRC at Length $n$ (\cref{thm:entire-ball})}
Fix rationals $0 \le p < 1/4$ and $0 < R < 1 - H_2(2p)$. Set $a = \lceil n/2 \rceil$, $s = 2a - n \in \{0, 1\}$, $k = \lfloor Ra \rfloor$, and $j = \lfloor pn \rfloor$ (at finitely many small lengths where $j + s > r_a$, set $k = 0$, reject in decoding, and retain the encoder below, allowing an empty suffix when $h_a = 1$).
\begin{itemize}[leftmargin=1.5em]
  \item $\Gen(1^n)$: Sample independent uniform $v \in \{0,1\}^{h_a - 1}$, generator matrix $M \in \mathbb{F}_2^{a \times k}$, and mask $\mu \in \mathbb{F}_2^n$; output $sk = (v, M, \mu)$.
  \item $\Enc(sk, m)$ ($m \in \mathbb{F}_2^k$): Draw fresh uniform $\iota \in \{0,1\}^{h_a}$, read paired level-$a$ rows $H_\iota = F_a(0 \| v, \iota)$ and $T_\iota = F_a(1 \| v, \iota)$, put $P_\iota = T_\iota \oplus M m \in \mathbb{F}_2^a$, and output
  \[
    C_{sk}(\iota, m) \;=\; \mathrm{prefix}_n\bigl(P_\iota \,\|\, (P_\iota \oplus H_\iota)\bigr) \oplus \mu \;\in\; \mathbb{F}_2^n.
  \]
  \item $\Dec(sk, y)$ ($y \in \mathbb{F}_2^n$, deterministic): Reject malformed inputs. Unmask $z = y \oplus \mu$, split $z = (z_1, z_2)$ ($|z_1| = a$, $|z_2| = a - s$), and set $\tilde{z}_2 = z_2 \| 0^s \in \mathbb{F}_2^a$. Repeatedly call $\Find(1^a, 0 \| v, z_1 \oplus \tilde{z}_2, r_a, \Lambda)$ adding each returned index to $\Lambda$, stopping at $\perp$ and rejecting if $a$ rows are reached. For each returned $(\iota, H_\iota)$, read $T_\iota = \Read(1^a, 1 \| v, \iota)$ and test via $\QBF$ whether a \emph{unique} $m' \in \mathbb{F}_2^k$ satisfies
  \[
    \dH\Bigl(z,\; \mathrm{prefix}_n\bigl((T_\iota \oplus M m') \,\|\, (T_\iota \oplus M m' \oplus H_\iota)\bigr)\Bigr) \;\le\; j,
  \]
  retaining $(\iota, m')$ iff unique (recovering $m'$ bit by bit via $\QBF$). If the retained list has size \emph{exactly $1$}, output its unique $m'$; else output $\perp$.
\end{itemize}
\end{schemebox}

\begin{theorem}[Worst-case unique-decoding positive-rate ideal PRCs for $p < 1/4$]
\label{thm:entire-ball}
On almost every fixed table $F$ of \cref{sec:oracle-def}, for every fixed rational substitution fraction $0 \le p < 1/4$ and every rational $0 < R < 1 - H_2(2p)$, $\Gamma$ supports a positive-rate ideal secret-key binary substitution PRC at radius $j = \lfloor pn \rfloor$ of asymptotic rate $R/2$ (approaching $\frac{1}{2}(1 - H_2(2p))$) with \emph{deterministic} decoding, \emph{worst-case (entire-ball) unique decoding} (with failure probability $\exp(-\Omega(n))$ over $\Gen$), soundness $\delta_{\lceil n/2 \rceil} = \negl(n)$, and concrete subexponential ideal security $2^{\Omega(\sqrt{n})}$ against $\Gamma$-circuits.
\end{theorem}

\begin{proof}
Fix rationals $0 \le p < 1/4$ and $0 < R < 1 - H_2(2p)$. For large $n$, we have rate $k/n = R/2 + O(1/n) > 0$ and $j + s \le 2pa + 1 \le r_a$ eventually. Whenever $\dH(y, C_{sk}(\iota, m)) \le j$, XORing $z_1$ and $\tilde{z}_2$ cancels $P_\iota$ (and hence $M m$) on all $a - s$ overlapping coordinates, with at most $s \in \{0, 1\}$ additional discrepancy at the final coordinate when $n$ is odd; thus $\dH(z_1 \oplus \tilde{z}_2, H_\iota) \le j + s \le r_a$ regardless of how errors split across the two halves.

\pstep{Soundness and worst-case unique decoding.}
For every fixed $F$ and fixed $y \in \mathbb{F}_2^n$, the uniform mask $\mu$ makes $z = y \oplus \mu$ exact uniform on $\mathbb{F}_2^n$, whence $z_1 \oplus \tilde{z}_2$ is exact uniform on $\mathbb{F}_2^a$ (even when $s = 1$, since $(z_1)_a$ is uniform and independent of $(z_1)_{1..a-1}$ and $z_2$) and independent of $F_a(0\|v, \cdot)$; thus soundness is at most $\delta_a = \negl(n)$ for \emph{every} fixed $F$.

Write $D = 1 - H_2(2p) > 0$. For worst-case unique decoding, we bound three bad events over $(F, v, M)$:
\begin{enumerate}[label=(\arabic*), leftmargin=2em]
  \item \emph{Same index, distinct messages ($\mathcal{E}_1$):} Some nonzero $\Delta m \in \mathbb{F}_2^k$ yields codeword difference $\mathrm{prefix}_n(M\Delta m \| M\Delta m)$ of weight $w(\Delta m) \le 2j$. Because $w(\Delta m) \ge 2\,\mathrm{wt}(M\Delta m) - s$ and $s \in \{0,1\}$, this forces $\mathrm{wt}(M\Delta m) \le j$. Since $j/a \le 2p < 1/2$, a union bound over $2^k - 1$ nonzero $\Delta m$ gives $\Pr_M[\mathcal{E}_1] \le 2^{k - aD} = \exp(-\Omega(n))$.
  \item \emph{Distinct indices ($\mathcal{E}_2$):} Some distinct $\iota \neq \iota' \in \{0,1\}^{h_a}$ and $\Delta m \in \mathbb{F}_2^k$ yield $C_{sk}(\iota, m)$ and $C_{sk}(\iota', m \oplus \Delta m)$ at distance $\le 2j$. Independent uniform rows make the $n$-bit difference vector exact uniform, so summing over $\binom{2^{h_a}}{2} \le 2^{2h_a}$ pairs and $2^k$ choices of $\Delta m$ yields
  \[
    \Pr_{F, v, M}[\mathcal{E}_2] \;\le\; 2^{2h_a + k - nD} \;=\; \exp\bigl(-\Omega(n)\bigr),
  \]
  since $2h_a = O(\sqrt{n}) = o(n)$ and $nD > Rn \ge 2k - O(1)$.
  \item \emph{List cap ($\mathcal{E}_3$):} As in \cref{app:pos-rate-proof}, $\Pr_F[\exists\, u' \in \{0,1\}^{h_a}, z' \in \mathbb{F}_2^a : N_{u', z'} \ge a] \le 2^{h_a + a}\delta_a^a$, summable over $a$.
\end{enumerate}
Writing $\varepsilon_n = 2^{2h_a + k - nD}$, Markov gives $\Pr_F[\Pr_{v, M}[\mathcal{E}_2 \mid F] > \sqrt{\varepsilon_n}] \le \sqrt{\varepsilon_n}$, summable over $n$. Hence on almost every fixed $F$, $\mathcal{E}_3$ never occurs eventually and $\Pr_{v, M}[\mathcal{E}_1 \cup \mathcal{E}_2 \mid F] = \exp(-\Omega(n))$, giving minimum distance $\ge 2j + 1$ between distinct pairs $(\iota, m) \neq (\iota', m')$ and deterministic unique decoding across the entire radius-$j$ Hamming ball.

\pstep{Subexponential fixed-table ideal security.}
Instantiate \cref{lem:programming} at level $a = \lceil n/2 \rceil$ with $S = \lfloor 2^{h_a/16} \rfloor = 2^{\Omega(\sqrt{n})}$, paired-group label set $\mathcal{V} = \{0,1\}^{h_a - 1}$, auxiliary key $\kappa = (\mu, M)$, and bijection $\Phi_{v, \mu, M, m}(w, b) = (U \oplus V,\, U \oplus M m)$, where $(w \oplus \mu) \| b = (U, V) \in \mathbb{F}_2^a \times \mathbb{F}_2^a$ ($b \in \{0,1\}^s$, $\eta_{\mathrm{tape}} = 0$). By \cref{lem:programming}(i), $(\mu, M)$ remains exact uniform and independent of $\tau_{\mathrm{id}}$. Outside $\mathcal{B}_{\mathrm{iso}}$, a first decoding discrepancy across all $q \in [S]$ requires one of three events:
\begin{enumerate}[label=(\arabic*), leftmargin=2em]
  \item \emph{Overlapping ideal balls:} Two of the $\le S$ i.i.d.\ uniform ideal words satisfy $\dH(w_t, w_{t'}) \le 2j$, costing at most $S^2 2^{-nD} = S^2 \exp(-\Omega(n))$. Outside this event, every ideal decoding query has list size $0$ or $1$.
  \item \emph{Same-index spurious message (first-half bound):} Fix the independent ideal reference path $\tau_{\mathrm{id}}$. For any issued record $(m_t, w_t)$ and decoding query $y_q$ ($\le S^2$ pairs), let $e_1 \in \mathbb{F}_2^a$ be the \emph{first $a$ coordinates} of $y_q \oplus w_t$ (always intact for both even and odd $n$). Any wrong $m' \neq m_t$ at index $\iota_t$ passing $\dH(y_q, C_{sk}(\iota_t, m')) \le j$ also has distance $\le j$ on the first $a$ coordinates. Since $M(m' \oplus m_t) \sim \U_a$ independently of $e_1$ and $j/a \le 2p < 1/2$,
  \[
    \Pr_M\bigl[\mathrm{wt}\bigl(e_1 \oplus M(m' \oplus m_t)\bigr) \le j\bigr]
    \;=\; 2^{-a}\sum_{i=0}^j \binom{a}{i}
    \;\le\; 2^{-aD}
  \]
  (including $p = 0$). Summing over $\le S^2$ pairs $(t, q)$ and $2^k - 1$ wrong $m' \neq m_t$ costs at most $S^2 2^{k - aD} \le S^2 2^{-a(D - R)}$.
  \item \emph{Unissued rows and list cap:} Triggering the list cap $a$ in group $0\|v$ costs at most $2^a \delta_a^a$. By \cref{lem:programming}(ii), for each decoding query $q \in [S]$, conditioned on $\neg\mathcal{B}_{\mathrm{pre}}$, $(F^{\mathrm{bg}}, v, \mu, M)$, tapes, and only the ideal prefix $\tau_{\mathrm{id}}^{<q}$ (never on $\neg\mathcal{B}_{\mathrm{dir}}$), all currently unissued rows in group $0\|v$ remain unconditionally i.i.d.\ uniform and match $\Find$ with probability at most $\delta_a$ (total $\le S\delta_a$).
\end{enumerate}
Outside these events, real and ideal decoding agree identically. For $S = \lfloor 2^{h_a/16} \rfloor = 2^{\Omega(\sqrt{n})}$, all errors sum to $O(S^7 2^{-h_a} + S\delta_a + 2^a\delta_a^a + S^2 2^{-nD} + S^2 2^{-a(D - R)}) = o(1/S)$; \cref{lem:programming}(ii), the circuit union bound, and intersecting over all valid rational $(p, R)$ and the unique-decoding event finish the proof.
\end{proof}

\subsection{Universal Stochastic-Edit PRCs}
\label{sec:univ-multibit}
\label{sec:stochastic-def}

Unlike bit flips, random insertions and deletions desynchronize the positions of the surviving bits, breaking coordinatewise Hamming search. Using the zero-bit detector of \cref{sec:oracle-zerobit} as a building block, we construct universal PRCs that tolerate memoryless random edits without knowing the channel parameters in advance. Throughout this subsection, the encoder and decoder use $\Read$ and $\Find$ alone (no $\QBF$), while distinguishers retain full access to $\Gamma$, including $\QBF$; the security notion is standard pseudorandomness.

\paragraph{Memoryless stochastic edit channels.}
We recall the memoryless stochastic edit channel family~\cite{CG24,WY26} parameterized by fixed rational constants $a, d_0 \ge 0$ ($a + d_0 < 1$) and $0 \le f < 1/2$: while input bits remain, each step independently inserts a uniform bit without advancing with probability $a$, deletes and advances with probability $d_0$, or transmits and advances (flipping with probability $f$) with probability $1 - a - d_0$. A PRC is \emph{universal} if one algorithm triple (independent of $a, d_0, f$) achieves robustness $1 - \negl(n)$ for every fixed $(a, d_0, f)$ at all $n \ge n_0(a, d_0, f)$.

\begin{theorem}[Universal zero-bit stochastic-edit PRC]
\label{thm:edit-zero}
On the same probability-one set of tables $F$ as in \cref{thm:zerobit}(b), wrapping the scheme of \cref{thm:zerobit}(a) in majority expansion yields a single $\QBF$-free binary secret-key zero-bit PRC tolerating every fixed memoryless stochastic edit channel $(a, d_0, f)$ above, with soundness $\negl(n)$ and standard pseudorandomness $2^{\Omega(n^{1/8})}$ against $\Gamma$-circuits (including $\QBF$).
\end{theorem}

\paragraph{Majority expansion.}
At outer length $n$, set $u = \lfloor n^{1/4} \rfloor$ ($h_u = \Theta(n^{1/8})$) and let $L_{\mathrm{blk}}$ be the largest odd integer at most $n/u$ ($\Theta(u^3)$). Following~\cite[Thm.~4]{CG24} and~\cite[Thm.~1]{WY26}, expand each bit of $F_u(v, \iota) \oplus \mu$ into a uniform length-$L_{\mathrm{blk}}$ block of that majority with $n - u L_{\mathrm{blk}} < 2u$ uniform filler bits; on received length $t \le n^2$ (else reject), cut at $\lfloor jt/u \rfloor$, take block majorities, and run the level-$u$ detector at radius $r_u$ (no $\QBF$). Standard pseudorandomness ($2^{\Omega(n^{1/8})}$) follows from \cref{thm:zerobit}(b), while the bivariate CLT and Bernstein's inequality keep the inner error fraction below $1/2 - c(a, d_0, f) < r_u/u$ (see \cref{app:stochastic-zero} for the full proof).

\paragraph{Message-length upper bound.}
Taking $a=d_0=0$ includes every fixed $\BSC_f$ with $f<1/2$. For a uniform message $M \sim \U_k$ given shared key $sk$ with decoding error $P_e$, Fano's inequality and the $\BSC_f$ capacity bound yield
\[
  (1 - P_e)\, k \;\le\; I(M; Y \mid sk) + 1 \;\le\; n\bigl(1 - H_2(f)\bigr) + 1.
\]
Sending $n \to \infty$ (with $P_e = o(1)$) gives $\limsup_{n\to\infty} k(n)/n \le 1 - H_2(f)$ for every $f < 1/2$, and letting $f \uparrow 1/2$ forces $k(n)/n \to 0$. The next theorem attains every efficiently computable message length in this range without using $\QBF$.

\begin{theorem}[$\QBF$-free universal stochastic-edit PRCs for any $k(n) = o(n)$]
\label{thm:univ-multibit}
On almost every fixed table $F$ of \cref{sec:oracle-def}, for every nonnegative polynomial-time computable $k = k(n) = o(n)$, $\Gamma$ supports a binary secret-key PRC carrying $k(n)$ message bits for large $n$ (defaulting to $k = 0$ and rejection on finitely many small lengths; \cref{sec:tape-resize}): for every fixed memoryless stochastic edit channel $(a, d_0, f)$ of \cref{sec:stochastic-def}, robustness $1 - \negl(n)$ holds for all $n \ge n_0(k, a, d_0, f)$, alongside soundness $\negl(n)$ and standard pseudorandomness $2^{\Omega(n^{1/16})}$ against $\Gamma$-circuits (including $\QBF$). All algorithms run in polynomial time using $\Read$ and $\Find$ alone (no $\QBF$) and depend only on $k$, not on the channel parameters.
\end{theorem}

\paragraph{Multi-bit construction overview.}
To decode $k(n) = o(n)$ bits under insertions and deletions without $\QBF$, we decouple index recovery from message decoding (see \cref{app:stochastic-multibit} for the full specification and proof). First, the encoder transmits the $h_N$-bit row index $\iota$ bit-by-bit inside $h_N$ tiny two-key zero-bit header slots (\cref{thm:edit-zero}); the receiver scans all contiguous substrings to recover $\iota$ and reads the payload mask $F_N(v, \iota)$ directly via $\Read$. Second, the message is split into logarithmic $s = \lceil \log n \rceil$-bit chunks (leaving only $2^s \le 2n$ candidates per group), allowing the receiver to test every candidate against a majority-expanded payload via a span-bounded dynamic program rather than $\QBF$.

Concretely, let $b$ be the largest odd integer at most $n^{1/10}$ satisfying $2 s b^5 \lceil \max(1, k)/s \rceil \le n$, and set $G = \lfloor n/(2sb^5) \rfloor$, $P = bs$, $N = Gsb^2$, and $l_{\mathrm{slot}} = \lfloor \sqrt{n} \rfloor$. Encoding masks each chunk $m_g \in \mathbb{F}_2^s$ via $(F_N(v, \iota) \oplus \mu)_g \oplus M m_g$ and majority-expands every bit to length $b^3$; decoding runs in $O(n^4\log^2 n)$ word operations plus evaluating $k(n)$, using zero $\QBF$ gates.

\subsection{A Simultaneous Separation for All Four Families}
\label{sec:simultaneous}

Each of the constructions above uses the same oracle distribution from \cref{sec:oracle-def}, so intersecting their probability-one good events fixes a single oracle $\Gamma$ in which all four PRC families coexist without key agreement.

\begin{theorem}[Simultaneous separation]
\label{thm:strong}
There exists a single fixed oracle $\Gamma = (\Read,\Find,\QBF)$ under which \cref{thm:main}(b) holds and which supports all four of the following secret-key PRC families.
\begin{enumerate}[label=(\roman*), leftmargin=2em]
  \item For every fixed rational $0 \le p < 1/2$, there is an ideal zero-bit substitution PRC with deterministic worst-case (entire-ball) robustness at radius $\lfloor pu \rfloor$, soundness $\negl(u)$, and ideal security $2^{\Omega(\sqrt{u})}$ (\cref{thm:zerobit}).
  \item For every fixed rational $0 \le p < 1/2$, there is a positive-rate ($k = \Theta(u)$, rate $R(p) > 0$) ideal substitution PRC under randomized matching-record decoding, with oblivious-channel robustness at radius $\lfloor pu \rfloor$, soundness $\negl(u)$, and ideal security $2^{\Omega(\sqrt{u})}$ (\cref{thm:pos-rate}, without claiming multi-codeword adaptive robustness or worst-case unique decoding when $p \ge 1/4$).
  \item For every fixed rational $0 \le p < 1/4$ (the Plotkin-optimal decoding radius), there is a positive-rate (asymptotic rate approaching $\frac{1}{2}(1 - H_2(2p))$) ideal substitution PRC with \emph{deterministic worst-case unique decoding} across the entire radius-$\lfloor pn \rfloor$ Hamming ball, soundness $\negl(n)$, and ideal security $2^{\Omega(\sqrt{n})}$ (\cref{thm:entire-ball}).
  \item For every polynomial-time computable $k(n) = o(n)$, there is a $\QBF$-free universal PRC with soundness $\negl(n)$ and standard pseudorandomness carrying $k(n)$ bits over every fixed memoryless stochastic edit channel (\cref{sec:stochastic-def}), at security $2^{\Omega(n^{1/8})}$ for $k = 0$ (\cref{thm:edit-zero}) and $2^{\Omega(n^{1/16})}$ for general $k(n) = o(n)$ (\cref{thm:univ-multibit}).
\end{enumerate}
Hence none of these secret-key PRC families fully black-box implies classical key agreement or public-key encryption.
\end{theorem}

\begin{proof}
Intersect the probability-one fixed-table event of \cref{sec:ka-fixed} with the probability-one events of \cref{thm:zerobit,thm:pos-rate,thm:entire-ball,thm:edit-zero,thm:univ-multibit}. Because the admissible rational parameters and the polynomial-time computable message-length functions form countable sets, this intersection still has probability one; fixing any table $F$ inside it gives all four PRC families together with the same quantifiers over protocols and prediction losses as in \cref{thm:main}(b).

For each family, the transfer argument of \cref{sec:core-proof} applies directly. For completeness, we record the row-reading identities for explicit random tapes and chosen keys at native lengths (which remain available at exceptional small lengths by \cref{sec:tape-resize}, giving a zero-advice uniform unbounded machine $A^O$ as in \cref{rem:uniform-adv}(iii)):
\begin{itemize}[leftmargin=1.8em]
  \item $\Enc((v, 0^u); \iota) = F_u(v, \iota)$ (\cref{thm:zerobit}(a));
  \item $\Enc((v, 0^u, \mathrm{id}, 0), 0^k; \iota) = F_u(v, \iota)$ (\cref{thm:pos-rate});
  \item at $n = 2a$ on key $(v, 0, 0^{2a})$, message $0^k$, and tape $\iota$, $T_\iota \| (T_\iota \oplus H_\iota)$ yields $F_a(1\|v, \iota)$ and $F_a(0\|v, \iota)$ (\cref{thm:entire-ball});
  \item at $n = u^4$ (resp.\ $n = u^8$, header slot~$1$) with inner key $(v, 0^u)$ and index $\iota$, block majorities recover $F_u(v, \iota)$ irrespective of expansion coins (\cref{thm:edit-zero}, \cref{thm:univ-multibit}).
\end{itemize}
Scanning all $2^{h_u}$ indices emulates $\Find$, and evaluating $\QBF$ locally (matching the immediate-$0$ rule on malformed inputs or zero-weight histories) reproduces $E_{\Pi, 1/4}$ identically on every $(\text{transcript}, \text{tape})$ without charging internal work in \cref{lem:transfer}.
\end{proof}

\paragraph{Incomparability for the stronger families.}
Both directions of \cref{cor:incomp} carry over verbatim to the positive-rate ideal PRCs above (for $0<p<1/2$, with worst-case unique decoding for $0<p<1/4$) and to the universal stochastic-edit PRCs, both in the general primitive classes and at any prescribed polynomial-time computable length $u(n)=\Theta(n^c)$ with $c > 0$. The forward direction follows from \cref{thm:strong,lem:transfer} (\cref{tab:models}), while the reverse direction uses the same zero-bit specialization as \cref{sec:incomp} for every sound length $u(n)=\omega(\log n)$.

For \cref{thm:univ-multibit} at any prescribed polynomial-time computable $u(n) = \Theta(n^c)$ (even when $u(n)$ is non-injective), keeping $n$ as the implicit public security parameter lets the scheme compute $u(n)$ and any polynomial-time computable $k(n)=o(u(n))$ independently and substitute physical block length $u(n)$ into the chunk parameters of \cref{app:stochastic-multibit}, preserving all polynomial runtime and subexponential security bounds since $u(n) = \Theta(n^c)$.

\section{Exponential Security and Its Limits}
\label{sec:exponential}

All four PRC families in \cref{thm:strong} achieve only \emph{subexponential} security in $\Gamma$, leaving open whether a fully black-box construction of key agreement could succeed using an \emph{exponentially} secure PRC. In this section, we first show that fixing the substitution fraction $p$ in advance allows us to reparameterize $\Gamma$ into an oracle $\Gamma_p$ supporting exponentially secure ideal PRCs without enabling key agreement (\cref{sec:fixed-exp}), and then bundle all fixed substitution fractions alongside our universal edit codes into a single tagged oracle $\Gamma_{\mathrm{tag}}$ (\cref{sec:tagged}). Finally, we prove that fixing the noise threshold in advance is inherent: no single universal stateless code can achieve exponential security under \emph{any} oracle (\cref{sec:univ-limit}).

\subsection{Exponential Security at a Fixed Radius}
\label{sec:fixed-exp}

In \cref{sec:ov-zerobit}, we chose $h_u = \lceil \sqrt{u} \rceil$ so that one short/long cutoff $u = \lceil\log n\rceil^2$ would expose only $\poly(n)$ bits while forcing long-level sparsity to be negligible. Once we fix a single substitution radius $0 \le p < 1/4$ in advance, however, we can move all the way to linear labels $h_u = \lceil \gamma u \rceil$ and exponential sparsity $\delta_u \le 2^{1 - \lambda u}$: because \cref{thm:main}(b) allows Eve's polynomial size to depend on the protocol's size $n^c$ and loss tolerance $n^{-d}$, a \emph{logarithmic} cutoff $L = \lceil C(c, d)\log n \rceil$ keeps exposed tables polynomial while still pushing $\delta$ below any required inverse polynomial. This upgrades security to $2^{\Omega_{p,R}(n)}$ without restoring key agreement:

\begin{corollary}[Exponential security at a fixed substitution radius]
\label{cor:exp-sec}
For every fixed rational $0 \le p < 1/4$, there exists a single fixed oracle $\Gamma_p$ with the same $\Read$, $\Find$, and $\QBF$ interfaces under which \cref{thm:main}(b) holds (ruling out classical key agreement and PKE, including for uniform unbounded $A^O$ under explicit-tape chosen-key interfaces) and, for every rational $0 < R < 1 - H_2(2p)$, there exists a positive-rate ideal secret-key binary PRC of asymptotic rate $R/2$ with deterministic worst-case (entire-ball) unique decoding at radius $\lfloor pn \rfloor$, soundness $2^{-\Omega(n)}$, decoding-failure probability $2^{-\Omega(n)}$ over $\Gen$, and \emph{exponential} ideal security: for some $c_0 = c_0(p, R) > 0$, every $\Gamma_p$-circuit of size at most $2^{c_0 n}$ has ideal distinguishing advantage at most $2^{-c_0 n}$ for all sufficiently large $n$.
\end{corollary}

\begin{proof}
Write $D = 1 - H_2(2p) > 0$. Choose fixed rationals $\rho, \gamma$ with $2p < \rho < 1/2$ and $0 < 2\gamma < 1 - H_2(\rho) < D$, and define $\Gamma_p$ as in \cref{sec:oracle-def} with $r_u = \lfloor \rho u \rfloor$, $h_u = \lceil \gamma u \rceil$, and $\lambda = 1 - H_2(\rho) - \gamma > \gamma$. The Hamming-ball volume bound gives $\delta_u = 2^{h_u - u} V(u, r_u) \le 2^{1 - \lambda u}$ for all $u \ge 1$. Notice that $(\rho, \gamma)$ depend only on $p$---not on $R$, the protocol size, or the prediction loss.

\pstep{Robustness and exponential security.}
Apply \cref{thm:entire-ball}'s paired-row scheme at $a = \lceil n/2 \rceil$, $s = 2a - n$, $j = \lfloor pn \rfloor$, and $k = \lfloor Ra \rfloor$. Retrieval holds eventually since $j + s \le 2pa + 1 \le r_a$, and soundness is $\le \delta_a \le 2^{1 - \lambda a} = 2^{-\Omega(n)}$. The three distance and list-cap bounds become
\[
  \Pr[\mathcal{E}_1] \le 2^{-a(D - R)},
  \qquad
  \Pr[\mathcal{E}_3] \le 2^{h_a + a}\delta_a^a = 2^{-\Omega(a^2)},
  \qquad
  \Pr[\mathcal{E}_2] \le 2^{2h_a + k - nD} \le 2^{-a(2D - 2\gamma - R) + O(1)},
\]
where $2D - 2\gamma - R > 0$ since $2\gamma < D$ and $R < D$; Markov with $\sqrt{\Pr[\mathcal{E}_2]}$ and Borel--Cantelli yield fixed-table worst-case unique decoding with failure $2^{-\Omega(n)}$. Taking $0 < \sigma < \min\{\gamma/16,\, (D - R)/3\}$ and $S = \lfloor 2^{\sigma a} \rfloor \le \lfloor 2^{h_a/16} \rfloor$, the single-trial discrepancy bound $O(S^7 2^{-h_a} + S\delta_a + 2^a \delta_a^a + S^2 2^{-nD} + S^2 2^{-a(D - R)}) = o(1/S)$ holds because $8\sigma < \gamma$, $2\sigma < \lambda$, and $3\sigma < D - R$. Applying \cref{lem:programming}(ii) and the circuit union bound yields advantage $\le 1/S$ against size-$S$ circuits a.s.\ eventually; any $0 < c_0 < \sigma/2$ gives $2^{c_0 n} \le S$ and $1/S \le 2^{-c_0 n}$ eventually.

\pstep{Protocol-dependent cutoff.}
Fix $c, d \in \mathbb{N}$ and set $s(n) = n^c$, $\varepsilon = n^{-d}$. Let $m, Q \ge 1$ bound all turns and party table calls (before the short/long split), put $\theta = \varepsilon/(1000(m+1)Q)$, $M_E = \lceil 1000Q/(\varepsilon\theta) \rceil$, $N = Q + M_E$, and take $T$ to be the least power of two $\ge n^2 s(n)^2 \lceil\log(2s(n))\rceil / \varepsilon^2$---all fixed polynomials in $n$ independent of the cutoff. Now choose $C = C(c, d, \rho, \gamma)$ large enough that $((T + m + 1)N + 1/\theta)\, n^{-\lambda C} = o(\varepsilon)$, and expose all levels $u \le L = \lceil C \log n \rceil$. Their combined size is $\sum_{u \le L} u\, 2^{2 h_u} = O(n^{2\gamma C}\log^2 n) = \poly(n)$, while every remaining long level $u > L$ has sparsity $\delta \le 2n^{-\lambda C}$.

Consequently, $N\delta \le 1/2$ eventually and $(4\delta/\theta) + O((m+1)N\delta) + 2TN\delta = o(\varepsilon)$. Conditioning on the exposed short tables leaves all remaining bounds in \cref{sec:ka-analysis,sec:ka-trial,sec:ka-fixed} unchanged, giving single-trial loss $\le \varepsilon/8$ and conditional multi-trial loss $\le \varepsilon/4$. Since the union bound in \cref{sec:ka-fixed} counts \emph{only} protocols of size $\le s(n)$, Azuma concentration and $T$-trial simulation carry over verbatim; intersecting over all $(c, d)$ and rational $R < D$ fixes $F$ for $\Gamma_p$, with explicit-tape row recovery at $n = 2a$.
\end{proof}

\subsection{A Single Tagged Oracle for All Fixed Radii}
\label{sec:tagged}

In \cref{cor:exp-sec}, the oracle $\Gamma_p$ depends on the chosen substitution fraction $p$. By adding a public unary tag $i \in \{0, \dots, u\}$ to separate independent per-radius tables, we can bundle all exponentially secure fixed-radius substitution PRCs together with our tag-$0$ universal edit PRCs into a single fixed oracle $\Gamma_{\mathrm{tag}}$:

\begin{corollary}[Single fixed tagged oracle for all exponential substitution PRCs]
\label{cor:tagged-world}
Augmenting $\Read$ and $\Find$ with a public unary tag $i \in \{0, 1, \dots, u\}$ (keeping $\QBF$ independent of $F$), there exists a single fixed oracle $\Gamma_{\mathrm{tag}}$ under which \cref{thm:main}(b) holds (including single-source uniform unbounded $A^O$ under explicit-tape chosen-key interfaces) and which supports:
\begin{enumerate}[label=(\roman*), leftmargin=2em]
  \item for every fixed rational $0 \le p < 1/2$, exponentially secure ($2^{\Omega_p(u)}$) ideal zero-bit (\cref{thm:zerobit}(a)--(b)) and positive-rate oblivious-channel (\cref{thm:pos-rate}) binary substitution PRCs at radius $\lfloor pu \rfloor$;
  \item for every fixed rational $0 \le p < 1/4$ and every rational $0 < R < 1 - H_2(2p)$, an exponentially secure ($2^{\Omega_{p,R}(n)}$) ideal rate-$R/2$ deterministic worst-case unique-decoding PRC at radius $\lfloor pn \rfloor$ (\cref{thm:entire-ball}); and
  \item the subexponential $\QBF$-free universal stochastic-edit PRCs of \cref{thm:edit-zero} ($2^{\Omega(n^{1/8})}$) and \cref{thm:univ-multibit} ($2^{\Omega(n^{1/16})}$, any poly-time computable $k(n) = o(n)$).
\end{enumerate}
\end{corollary}

\paragraph{Proof overview.}
Keep \cref{sec:oracle-def} on tag $0$, and add independent tables on tags $1 \le i \le u$ with $d_i = 2^{-i-1}$, $\rho_i = 1/2 - d_i$, $\gamma_i = d_i^2/2$, $h_{i,u} = \lceil \gamma_i u \rceil$, and $r_{i,u} = \lfloor \rho_i u \rfloor$ ($\delta_{i,u} \le 2^{2 - h_{i,u}}$). Exposing accessible positive-tag tables with $h_{i,u} \le C\lceil\log n\rceil$ costs $O(s(n)^3 n^{2C}) = \poly(n)$ bits while forcing $\delta_{i,u} \le 4 n^{-C}$ elsewhere; intersecting over single-tag sub-oracles preserves uniform explicit-tape adversaries (see \cref{app:tagged-proof} for the full proof).

\subsection{An Oracle-Independent Limit for Universal Codes}
\label{sec:univ-limit}

In \cref{cor:exp-sec,cor:tagged-world}, the choice of code and the constant in the exponent may depend on the radius. What if a \emph{single} stateless code must work across every fixed crossover probability $f < 1/2$? Intuitively, to be both robust on $\BSC_f$ and sound on uniform strings, the noisy codeword distribution $P_{sk} = \BSC_f(\Enc(sk))$ must concentrate mass on the decoder's small acceptance region, forcing a large collision probability $\E_U[L_{sk}^2] \ge 9/2$. Expanding that collision probability expresses it directly as the expectation of a Hamming-distance kernel between \emph{two} independent encodings under the same key---yielding a two-sample distinguisher whose exponent vanishes as $f \uparrow 1/2$, relative to \emph{any} oracle.

\begin{theorem}[No exponential security for a single universal BSC/edit code]
\label{prop:univ-limit}
Consider any stateless binary secret-key code $(\Gen, \Enc, \Dec)$ of block length $n$ (relative to any fixed oracle) with a reusable key, fresh independent encoding coins, soundness (\cref{sec:prc-defs}), and robustness on $\BSC_f$ for every fixed rational $0 < f < 1/2$ with the \emph{same} code (including any universal stochastic-edit PRC, taking $a = d_0 = 0$). Then:
\begin{enumerate}[label=(\roman*), leftmargin=2em]
  \item two encoding queries suffice for a polynomial-size nonuniform Hamming-distance threshold test with standard distinguishing advantage $2^{-o(n)}$; and
  \item for every constant $c > 0$, a circuit family of size $\le 2^{cn}$ achieves standard distinguishing advantage $1 - o(1)$.
\end{enumerate}
Both hold even for zero-bit codes and require no convergence rate uniform in $f$.
\end{theorem}

\begin{proof}
Fix a message (say $0^{k(n)}$, or the zero-bit signal) and any rational $0 < f < 1/2$. Given key $sk$, let $P_{sk}$ be the distribution of $\BSC_f(\Enc(sk))$ and let $a_{sk}(y) \in [0, 1]$ be the probability that $\Dec(sk, y)$ outputs the fixed message (or $1$ for zero-bit). Set $U = \U_n$, $L_{sk}(y) = 2^n P_{sk}(y)$, $r_{sk} = \E_{P_{sk}}[a_{sk}]$, and $s_{sk} = \E_U[a_{sk}]$.

Robustness on $\BSC_f$ and soundness give $\E_{sk}[1 - r_{sk}],\, \E_{sk}[s_{sk}] \le \negl(n)$, so by Markov's inequality, except with negligible probability over $sk$, we have $r_{sk} \ge 3/4$ and $s_{sk} \le 1/8$. On every such good key, since $a_{sk}^2 \le a_{sk}$,
\begin{align*}
  r_{sk}^2
  &\;=\; \bigl(\E_U[L_{sk}\, a_{sk}]\bigr)^2 \\
  &\;\le\; \bigl(\E_U[L_{sk}^2]\bigr)\bigl(\E_U[a_{sk}^2]\bigr) \just{Cauchy--Schwarz} \\
  &\;\le\; \bigl(\E_U[L_{sk}^2]\bigr)\, s_{sk}, \just{$a_{sk} \in [0, 1]$}
\end{align*}
and therefore $\E_U[L_{sk}^2] \ge r_{sk}^2 / s_{sk} \ge 9/2$.

\pstep{Part~(i): Two-sample Hamming-distance distinguisher.}
Let $W_f(y \mid x)$ be the $\BSC_f$ kernel, and set $t = (1 - 2f)^2$, $B = (1 + t)^n$, and $z = (1 - t)/(1 + t) \in (0, 1)$. For $x, x' \in \{0,1\}^n$ at distance $d = \dH(x, x')$, factoring over coordinates gives
\[
  K(x, x') \;:=\; 2^n \sum_{y} W_f(y \mid x)\, W_f(y \mid x')
  \;=\; (1 + t)^{n - d}(1 - t)^d \;=\; B z^d \;\in\; (0, B].
\]
For independent honest encodings $X, X'$ given $sk$, expanding over $y$ gives
\[
  \E[K(X, X') \mid sk] \;=\; 2^n \sum_y P_{sk}(y)^2 \;=\; \E_U[L_{sk}^2] \;\ge\; \frac{9}{2}
\]
on every good key, whereas for independent $U, U' \sim \U_n$, $\E[K(U, U')] = 1$. Since $K > 0$, the unconditional gap in $\E[K/B]$ is at least $1/B$ eventually. Writing
\[
  z^d \;=\; z^n + \sum_{j=0}^{n-1} (z^j - z^{j+1})\,\ind{d \le j}
\]
(positive weights summing to $1 - z^n < 1$), some threshold $j^*(n) \in \{0, \dots, n - 1\}$ satisfies
\[
  \Pr\bigl[\dH(X, X') \le j^*(n)\bigr] - \Pr\bigl[\dH(U, U') \le j^*(n)\bigr]
  \;\ge\; \frac{1}{B}
  \;=\; 2^{-n\log_2(1 + (1 - 2f)^2)}
\]
eventually. Because the maximum threshold advantage over $j \in \{0, \dots, n - 1\}$ is independent of $f$, letting $f \uparrow 1/2$ ($\log_2(1 + (1 - 2f)^2) \to 0$) yields advantage $2^{-o(n)}$, proving~(i).

\pstep{Part~(ii): Amplification to $1 - o(1)$ advantage.}
Fix any constant $c > 0$, pick rational $0 < f < 1/2$ with $\log_2(1 + t) < c$, query $T = \lceil n^2 B \rceil$ disjoint pairs, and output $1$ iff their empirical average $\widehat{\mu}$ of $K$ is at least $2$. Given a good key, the pairs are independent with mean $\mu \ge 9/2$ and variance at most $B\mu$ (since $0 \le K \le B$), while under uniform words $\mu = 1$ with the same variance bound; Chebyshev's inequality bounds the error probability by $B\mu/(T(\mu - 2)^2) \le B/T \le n^{-2}$ in both cases, giving advantage $1 - o(1)$. For fixed rational $f$, clearing the common denominator of $K(x, x')$ leaves $O(n)$-bit integers, so summing, comparing, and $2T$ query wires cost $T\,\poly(n) \le 2^{cn}$ eventually.
\end{proof}

\subsection{Discussion}
\label{sec:discussion}

The contrast between \cref{cor:tagged-world} and \cref{prop:univ-limit} comes down to quantifier order. In the tagged oracle $\Gamma_{\mathrm{tag}}$, a code designer who knows the target substitution fraction $p$ in advance can select a dedicated tag and reach $2^{\Omega_p(n)}$ security. In \cref{thm:edit-zero,thm:univ-multibit}, by contrast, a single universal algorithm must work across every fixed edit channel $(a, d_0, f)$ (with only the threshold length $n_0$ allowed to depend on the channel). \Cref{prop:univ-limit} shows that this universal quantifier order inherently prevents $2^{\Omega(n)}$ security in any oracle, leaving open how close to linear a universal edit PRC's security exponent can get.



\paragraph{AI Disclosure.}
We made extensive use of Astra~6.3, Fable~5.2,
and Gemini~Neon throughout this work, from discovering
the results and developing the proofs to drafting and
revising the manuscript.
Most of the mathematical ideas and arguments presented
in this paper originated from these models.
The authors take full responsibility for the content
of the paper, including any errors.

\clearpage
\bibliographystyle{alpha}
\bibliography{refs}

\clearpage
\appendix
\addtocontents{toc}{\protect\setcounter{tocdepth}{1}}
\section{Additional Details of the Black-Box Framework}
\label{app:framework}

We record how the interfaces in \cref{def:transformation} relate to machine-based reductions, then give the quantitative form of \cref{lem:transfer}.

\begin{remark}[Relation to RTV/BBF, rewinding, and uniform vs.\ unbounded adversaries]
\label{rem:uniform-adv}
\Cref{def:transformation} uses table-dependent oracle adversaries and an external-interaction-length runtime parameterization in the spirit of~\cite[Defs.~2.1, 3.1]{BBF13} (without claiming to subsume every abstract adversary-parameter function in~\cite[Def.~3.1]{BBF13}); its link to machine-quantified standard RTV reductions~\cite[Def.~3]{RTV04} follows three points:
\begin{enumerate}[label=(\roman*), leftmargin=2em]
  \item \emph{Rewinding and deterministic realization:} Because our eavesdropper $E_{\Pi,\varepsilon}$ is a stateless polynomial-size $\Gamma$-circuit mapping $(\text{transcript}, \text{tape})$ to a bit (averaging over its random tape fixes a tape, possibly depending on $(n, F, \Pi)$, giving a deterministic polynomial-size nonuniform $\Gamma$-circuit $E^*_{\Pi,\varepsilon}$ with \emph{at least} the same advantage), substituting it into $S_j^{O, A^O}$ in \cref{lem:transfer} yields a polynomial-size $\Gamma$-circuit even when $S_j$ fixes $A$'s coins, rewinds $A$, or queries $A$ adaptively.
  \item \emph{Oracle-aided protocols vs.\ black-box $C^O$:} Although $C^O$ has no independent access to $\Gamma$'s gates, \cref{thm:main}(b) breaks \emph{every} polynomial-size classical protocol $\Pi$ with full access to $\Gamma$, sufficing for \cref{lem:transfer}.
  \item \emph{Machine-quantified RTV and three adversary levels:} Our separation covers three progressively more general interface regimes:
  \begin{enumerate}[label=(\alph*), leftmargin=1.8em]
    \item \emph{Fixed-table polynomial-size eavesdropper:} On our fixed table $F$, every polynomial-size (possibly nonuniform) protocol $\Pi$ admits a polynomial-size $\Gamma$-eavesdropper $E_{\Pi,\varepsilon}$ (\cref{thm:main}(b), without requiring uniformity of $\Pi$).
    \item \emph{Uniform unbounded oracle machine under explicit-tape chosen-key interfaces:} For any given uniform construction $C^O$ (or taking $\Pi$'s public description as explicit input), a \emph{uniform} unbounded oracle Turing machine $A^O$ (zero advice, zero access to $\Gamma$) internally queries \emph{only} the source primitive $O$---recovering every row $F_u(v, \iota)$ via $O$'s encoder, emulating $\Find$ by scanning all $2^{h_u}$ indices, and evaluating $\QBF$ locally---and matches $E_{\Pi,\varepsilon}$ identically on every external $(\text{transcript}, \text{tape})$ (\cref{sec:core-proof,sec:simultaneous}). Because the security relation depends only on $A^O$'s external input-output behavior (the behavioral oracle-adversary semantics discussed in~\cite[App.~B]{BBF13}) and the reduction $S^{O, A^O}$ neither observes nor charges $A^O$'s internal $O$-queries, this directly rules out behavioral oracle-adversary reductions (\cite[Def.~3]{RTV04} under~\cite[App.~B]{BBF13}, $t = 1$, $\poly(u)$ time; and~\cite[Def.~2.3]{LMW25}); we do \emph{not} claim a direct separation against oracle-free adversaries forbidden from querying $O$.
    \item \emph{Prescribed non-native lengths or fresh-coins-only interfaces:} When the uncomputable table $F$ cannot generally be recovered from $O$ alone, our separation covers arbitrary table-dependent adversaries $A$ in \cref{def:transformation} (realized by $E_{\Pi,\varepsilon}$ or $E^*_{\Pi,\varepsilon}$) \emph{and} standard computational RTV reductions via relativization (\cite[Defs.~2--3, Lem.~1(7)]{RTV04}; matching the behavioral oracle-adversary semantics in~\cite[App.~B]{BBF13}), where $A^{\Gamma} = E_{\Pi,\varepsilon}$ queries $\Gamma$ directly.
  \end{enumerate}
\end{enumerate}
\end{remark}

\begin{remark}[Quantitative transfer]
\label{rem:quant-transfer}
\Cref{def:transformation} models polynomial-time reductions and non-negligible advantages. Because our PRCs achieve concrete security $2^{\Omega(u^\alpha)}$ ($\alpha = 1/2$ for the substitution PRCs in $\Gamma$, $\alpha \in \{1/8, 1/16\}$ for stochastic edits, and $\alpha = 1$ for the substitution PRCs in $\Gamma_p$ of \cref{cor:exp-sec} and $\Gamma_{\mathrm{tag}}$ of \cref{cor:tagged-world}, where tag-$0$ edit PRCs retain $\alpha \in \{1/8, 1/16\}$), let $D_u$ denote the \emph{complete substituted source-distinguishing circuit} at level $u$---counting the reduction itself, all source calls, all copies of the polynomial-size target protocol and eavesdropper, parameter amplification, and query wires. The exact same substitution argument rules out any reduction yielding $|D_u| \le 2^{o(u^\alpha)}$ and source advantage at least $2^{-o(u^\alpha)}$ infinitely often. (\Cref{thm:main}(b) remains for polynomial-size target protocols.)
\end{remark}

\subsection{Finite Random Tapes and Resizing}
\label{sec:tape-resize}

To sample uniformly from $[m]$ using a finite random tape, we allow $n$ rejection trials of $\lceil\log m\rceil$ fair bits (falling back to a legal default), which loses at most $2^{-n}$ in total variation per draw. At finitely many small exceptional lengths, decoding rejects; meanwhile, source encoders supporting uniform explicit-tape row recovery retain their row-reading formula with $k = 0$ (allowing an empty group suffix when $h_a = 1$), so every level $u \ge 1$ remains accessible without advice.

When an outer PRC invokes an inner level $u = \lfloor n^\eta \rfloor$ ($0 < \eta \le 1$ rational) against nonuniform polynomial-size $\Gamma$-circuits, we have $n = \Theta(u^{1/\eta}) = \poly(u)$, transferring distinguishers directly (for uniform reductions, picking a uniform preimage $n$ and sign-squaring avoids cancellation). \Cref{tab:models} summarizes how our interface and codeword-length regimes map onto \cref{def:transformation}, RTV~\cite{RTV04}, and LMW~\cite{LMW25}; the main notation is collected in \cref{tab:notation}.

\begin{table}[htbp]
\centering
\caption{Correspondence between source interfaces, codeword lengths, adversary realizations, and black-box separation models in \cref{thm:main,cor:incomp,thm:strong}.}
\label{tab:models}
\renewcommand{\arraystretch}{1.15}
\small
\begin{tabular}{@{}
  >{\raggedright\arraybackslash}p{0.25\linewidth}@{\hspace{0.015\linewidth}}
  >{\raggedright\arraybackslash}p{0.23\linewidth}@{\hspace{0.015\linewidth}}
  >{\raggedright\arraybackslash}p{0.24\linewidth}@{\hspace{0.015\linewidth}}
  >{\raggedright\arraybackslash}p{0.235\linewidth}@{}}
\toprule
\textbf{Direction \& Interface} & \textbf{Codeword Length} & \textbf{Adversary Realization} & \textbf{Models Ruled Out} \\
\midrule
Forward ($\text{PRC}\not\Rightarrow\text{KA/PKE}$),\newline explicit-tape chosen-key & Native length of each PRC (\cref{sec:core-proof,sec:simultaneous}) & Uniform unbounded oracle TM $A^O$ (zero advice; internally queries only $O$, not $\Gamma$) & \cref{def:transformation}; behavioral oracle-adversary~\cite[Def.~3]{RTV04} (via~\cite[App.~B]{BBF13}) \&~\cite[Def.~2.3]{LMW25} (not oracle-free $A$) \\
\addlinespace[3pt]
Forward ($\text{PRC}\not\Rightarrow\text{KA/PKE}$),\newline prescribed length or fresh coins & Any poly-time computable $u(n)=\Theta(n^c)$ ($c>0$) or native, fresh coins & Table-dependent $A$ or uniform oracle-aided $A^\Gamma = E_{\Pi,\varepsilon}$ & \cref{def:transformation}; computational RTV~\cite[Defs.~2--3, Lem.~1(7)]{RTV04} via relativization (not invoking~\cite[Lem.~2.5]{LMW25}) \\
\addlinespace[3pt]
Reverse ($\text{PKE}\not\Rightarrow\text{PRC}$),\newline constant error fraction $0<p<1/2$ & Any sound length $u(n)=\omega(\log n)$ & Unbounded $\poly(n)$-encoding, $0$-$B^R$-query distinguisher & Distributed crypto-oracle PRC model (\cref{def:dist-prc}, instantiating~\cite[Defs.~2.3--2.4, Lem.~2.5]{LMW25}) via~\cite[Cor.~4]{GGW25} \\
\bottomrule
\end{tabular}
\end{table}

\section{Positive-Rate Ideal Substitution PRCs}
\label{app:pos-rate-proof}

This appendix gives the full construction and proof of \cref{thm:pos-rate} for every fixed rational $0\le p<1/2$.

\paragraph{Full specification.}
Fix a rational $0 \le p < 1/2$ and valid rationals $0 < \beta < 1/2 - p$, $p < p' < 1/2$, and $0 < R < 1 - H_2(p')$. Set $b = \lfloor \beta u \rfloor$, $k = \lfloor Rb \rfloor$, $h_u = \lceil \sqrt{u} \rceil$, and $j = \lfloor pu \rfloor$ (at finitely many small lengths where $j + b > r_u$, set $k = 0$, reject in decoding, and retain the encoder formula for uniform explicit-tape row recovery).
\begin{itemize}[leftmargin=1.8em]
  \item \emph{Key generation:} Sample independent uniform $v \in \{0,1\}^{h_u}$, mask $\mu \in \mathbb{F}_2^u$, permutation $\pi \in S_u$ (via finite-tape Fisher--Yates of \cref{sec:tape-resize}, losing $\le u 2^{-u}$ in total variation), and generator matrix $M \in \mathbb{F}_2^{b \times k}$; output $sk = (v, \mu, \pi, M)$.
  \item \emph{Encoding ($m \in \mathbb{F}_2^k$):} Sample fresh $\iota \sim \U_{h_u}$, query $F_\iota = \Read(1^u, v, \iota)$, set $D(m) = 0^{u - b} \| M m$, and output $X = \pi(F_\iota \oplus D(m)) \oplus \mu$.
  \item \emph{Decoding ($y \in \mathbb{F}_2^u$):} Reject malformed inputs. Compute $z = \pi^{-1}(y \oplus \mu)$ and repeatedly call $\Find(1^u, v, z, r_u, \Lambda)$, adding each returned index to $\Lambda$, stopping at the first $\perp$ and rejecting if $u$ rows are reached. For each returned $(\iota, F_\iota)$, test via $\QBF$ whether there is a \emph{unique} $m' \in \mathbb{F}_2^k$ satisfying~\eqref{eq:pos-rate-dec} (checking distance $\le j$ over all $u$ coordinates and distance $\le \lfloor p'b \rfloor$ on the last $b$ coordinates $I_{\mathrm{pay}}$), recovering $m'$ bit by bit via $\QBF$ and retaining $(\iota, m')$ iff unique. If empty return $\perp$; else sample $(\iota, m')$ uniformly from the retained list (\cref{sec:tape-resize}, losing $\le 2^{-u}$) and return $m'$.
\end{itemize}

\begin{proof}[Proof of \cref{thm:pos-rate}]
\noindent\textbf{List-size cap and subexponential fixed-table ideal security.}\enspace
For a fixed group $(u, v)$ and center $z \in \mathbb{F}_2^u$, let $N_{v,z}$ be the number of rows in group $(u, v)$ within distance $r_u$ of $z$. By row independence and a union bound over $\binom{2^{h_u}}{u} \le 2^{u h_u}$ distinct $u$-tuples, $\Pr_F[N_{v,z} \ge u] \le 2^{u h_u}(2^{-h_u}\delta_u)^u = \delta_u^u$. Summing over all $2^{h_u + u}$ pairs $(v, z)$ gives
\[
  \Pr_F[\exists\, v, z : N_{v,z} \ge u]
  \;\le\; 2^{h_u + u}\delta_u^u
  \;\le\; 2^{O(u)}\exp\bigl(-\Omega(u^2/\log^2 u)\bigr),
\]
summable over $u$ by~\eqref{eq:sparsity}. Hence on almost every fixed $F$, the cap $u$ is eventually never triggered.

For fixed-table ideal security, instantiate \cref{lem:programming} at level $a = u$ with $S = \lfloor 2^{h_u/16} \rfloor = 2^{\Omega(\sqrt{u})}$, $\mathcal{V} = \{0,1\}^{h_u}$, auxiliary key $\kappa = (\mu, \pi, M)$ (accounting for finite-tape permutation and selection losses $\eta_{\mathrm{tape}} = (u + S)2^{-u}$ inside the $1/(4S)$ budget), and bijection $\Phi_{v, \kappa, m}(w) = \pi^{-1}(w \oplus \mu) \oplus D(m)$. By \cref{lem:programming}(i), in the coupled ideal reference experiment (whose finite-tape loss $\eta_{\mathrm{tape}}$ is already accounted for), $(\pi, M)$ is exact uniform and independent of the entire ideal reference transcript $\tau_{\mathrm{id}}$. Outside $\mathcal{B}_{\mathrm{iso}}$, a first decoding discrepancy across $q \in [S]$ requires one of two events:
\begin{enumerate}[label=(\arabic*), leftmargin=2em]
  \item \emph{Issued records on $\tau_{\mathrm{id}}$:} Fix the independent reference transcript $\tau_{\mathrm{id}}$. For any issued record $(m_t, w_t)$ and any decoding query $y_q$ ($\le S^2$ pairs), put $e = \pi^{-1}(y_q \oplus w_t)$, so $z \oplus (F_{\iota_t} \oplus D(m')) = e \oplus D(m_t \oplus m')$.
  \begin{itemize}[leftmargin=1.6em]
    \item If $\dH(y_q, w_t) \le j$, then $m' = m_t$ passes the first check in~\eqref{eq:pos-rate-dec} and $\iota_t$ enters the initial $\Find$ set (for large $u$). Since $\mathrm{wt}(e_{I_{\mathrm{pay}}})$ is hypergeometric (sampling $b$ coordinates without replacement from $u$ bits of weight $\le j \le pu$), Hoeffding's without-replacement bound gives
    \[
      \Pr_{\pi}\bigl[\mathrm{wt}(e_{I_{\mathrm{pay}}}) > \lfloor p' b \rfloor\bigr]
      \;\le\; \exp\bigl(-2(p' - p)^2 b\bigr) \;=\; \exp\bigl(-\Omega(u)\bigr).
    \]
    \item If $\dH(y_q, w_t) > j$, then $m' = m_t$ is deterministically rejected by the first check in~\eqref{eq:pos-rate-dec}.
    \item In \emph{both} cases, conditioned on $\tau_{\mathrm{id}}$ and $\pi$, $M$ is uniform and independent of $e_{I_{\mathrm{pay}}}$; for every $m' \neq m_t$, $M(m' \oplus m_t)$ is uniform on $\mathbb{F}_2^b$, so a union bound yields
    \[
      \Pr_M\bigl[\exists\, m' \neq m_t : \mathrm{wt}\bigl(e_{I_{\mathrm{pay}}} \oplus M(m' \oplus m_t)\bigr) \le \lfloor p' b \rfloor\bigr]
      \;\le\; 2^{k - b(1 - H_2(p'))} \;=\; \exp\bigl(-\Omega(u)\bigr).
    \]
  \end{itemize}
  Summing over all $\le S^2$ pairs $(t, q)$ costs $S^2 \exp(-\Omega(u))$.
  \item \emph{Unissued rows and list cap:} Reaching the cap $u$ at any center in group $v$ costs at most $2^u \delta_u^u$. By \cref{lem:programming}(ii), for each decoding query $q \in [S]$, conditioned on $\neg\mathcal{B}_{\mathrm{pre}}$, $(F^{\mathrm{bg}}, v, \kappa)$, tapes, and only the ideal prefix $\tau_{\mathrm{id}}^{<q}$ (never on $\neg\mathcal{B}_{\mathrm{dir}}$), all currently unissued rows remain unconditionally i.i.d.\ uniform and match $z$ within radius $r_u$ with probability at most $\delta_u$ (total $\le S\delta_u$).
\end{enumerate}

\pstep{Exact-sampling transfer.}
First replace the finite-tape rejection samplers in the real game ($\pi \in S_u$ in $\Gen$ and uniform choice from $[L_q]$ on each decoding query $q \in [S]$) by exact uniform samplers, shifting the real transcript distribution by at most $\eta_{\mathrm{tape}} = (u + S)2^{-u}$ in total variation (\cref{sec:tape-resize}) prior to coupling. In the coupled exact-sampling experiment, pre-sample independent exact uniform selection draws $r_1, \dots, r_S$ (each uniform on $[0, 1)$, or equivalently an independent uniform permutation/rank sequence for every list size $L \in [S]$) independently of $(F^{\mathrm{bg}}, v, \kappa, \iota_1, \dots, \iota_S, w_1, \dots, w_S)$ and $D$'s tape. Observe that on $\neg\mathcal{B}_{\mathrm{pre}}$, the triangular bijection of \cref{lem:programming}(i) holds for \emph{every} fixed value of $(r_1, \dots, r_S)$ and maps $(w_1, \dots, w_S)$ to i.i.d.\ uniform programmed rows $(R_1, \dots, R_S)$; consequently, the entire programmed real table $F^{\mathrm{real}}$ is \emph{jointly independent} of $(r_1, \dots, r_S)$ given $(F^{\mathrm{bg}}, v, \kappa, \iota_1, \dots, \iota_S, D\text{'s tape})$.

\pstep{Prefix-conditioned rank coupling.}
Condition on $\neg\mathcal{B}_{\mathrm{pre}}$ (on $\mathcal{B}_{\mathrm{pre}}$ or after any first discrepancy, each experiment simply continues according to its own exact conditional marginal without cross-list coupling). At each decoding query $q \in [S]$, condition explicitly on $(F^{\mathrm{bg}}, F^{\mathrm{real}}, v, \kappa, \iota_1, \dots, \iota_S)$, $D$'s tape, and $(r_1, \dots, r_{q-1})$---retaining $F^{\mathrm{bg}}$ in the conditioning list, and never conditioning on future queries or future absence of bad events.

Because $\neg\mathcal{B}_{\mathrm{pre}}$ holds, $\tau_{\mathrm{id}}$ uses $F^{\mathrm{bg}}$ and $(w_1, \dots, w_{t_q})$ are recovered sequentially along the prefix from the programmed rows $(R_1, \dots, R_{t_q})$ in $F^{\mathrm{real}}$ via $\Phi_{v, \kappa, m_t}^{-1}$. Hence all of the following are fixed \emph{before} $r_q$ is inspected, while $r_q$ remains exact uniform and independent: the entire prior real and ideal transcripts (even if $\mathcal{B}_{\mathrm{dir}}$ occurred earlier), the real retained list at query $q$, the ideal matching list $\mathcal{M}_q$ of size $L_q$ (ordered by issuance time $t$), whether the real retained list equals the image of $\mathcal{M}_q$ under $t \leftrightarrow \iota_t$, and the deterministic bijection $\sigma_q : [L_q] \to [L_q]$ mapping issuance rank to lexicographic table-index rank among $\{\iota_t : t \in \mathcal{M}_q\}$. Setting $j_{\mathrm{id}} \sim \U([L_q])$ from $r_q$ and setting the real decoder's exact-sampling rank to $j_{\mathrm{real}} = \sigma_q(j_{\mathrm{id}})$ whenever the two lists agree (and using $r_q$ directly after any divergence), then averaging out $F^{\mathrm{bg}}$, preserves the exact conditional uniform marginal of the exact-sampling real decoder given $(F^{\mathrm{real}}, sk, \text{prior real history})$, while returning the identical message $m_{t^*}$ on every step prior to any list discrepancy.

\pstep{Union bound and conclusion.}
Summing $\mathcal{B}_{\mathrm{iso}}$, global issued-record and list-cap events ($\eta_{\mathrm{glob}} = S^2\exp(-\Omega(u)) + 2^u\delta_u^u$), per-query unissued-row matches ($\sum_q \eta_q \le S\delta_u$), and the initial finite-tape transfer $\eta_{\mathrm{tape}} = (u + S)2^{-u}$ keeps total divergence within
\[
  O\bigl(S^7 2^{-h_u} + S\delta_u + 2^u \delta_u^u + S^2 \exp(-\Omega(u)) + (S + u)2^{-u}\bigr) \;=\; o(1/S)
\]
for $S = \lfloor 2^{h_u/16} \rfloor = 2^{\Omega(\sqrt{u})}$ (the exact same prefix coupling applies to distinct-message deduplication and ambiguity rejection of \cref{rem:quarter-barrier}). \Cref{lem:programming}(ii), the circuit union bound, and intersecting over all countably many fixed rational $0 \le p < 1/2$ yield fixed-table ideal security across all such $p$ at concrete security $2^{\Omega(\sqrt{u})}$.

\pstep{Soundness and oblivious-channel robustness.}
For every fixed $F$ and fixed $y \in \mathbb{F}_2^u$, the uniform mask $\mu$ makes $z = \pi^{-1}(y \oplus \mu)$ uniform independently of $F_u(v, \cdot)$, bounding soundness by $\delta_u$. For oblivious-channel substitution robustness on any fixed table $F$ satisfying ideal security above, fix any message $m \in \mathbb{F}_2^k$ and key-independent oblivious channel $\Ch$ changing at most $j$ bits almost surely. Because $\mu$ makes $X$ uniform and independent of $(v, \iota, \pi, M)$, the error vector $\Delta = \Ch(X) \oplus X$ ($\mathrm{wt}(\Delta) \le j$ a.s.) is independent of $(v, \iota, \pi, M)$, and $\mu$ cancels in $z = F_\iota \oplus D(m) \oplus \pi^{-1}(\Delta)$. Thus worst-case oblivious-channel failure is at most $\max_{m,\, \mathrm{wt}(\Delta) \le j} \Pr[\Dec(sk, \Enc(sk, m) \oplus \Delta) \neq m]$. If this exceeded $u^{-c}$ infinitely often, a size-$O(u)$ nonuniform circuit (zero table gates) hardwiring the worst $(m^*, \Delta^*)$ would query $\Enc(m^*)$ (getting $w$) and $\Dec(w \oplus \Delta^*)$ to break fixed-table ideal security.
\end{proof}

\section{Universal Stochastic-Edit PRCs}
\label{app:stochastic}

\subsection{Zero-Bit Majority Expansion}
\label{app:stochastic-zero}

Recall the construction of \cref{sec:stochastic-def}: at outer codeword length $n$, set $u = \lfloor n^{1/4} \rfloor$ and let $L_{\mathrm{blk}}$ be the largest odd integer at most $n/u$ ($L_{\mathrm{blk}} = \Theta(u^3)$); encode at level $u$ via \cref{thm:zerobit}(a), expand each bit into an independent uniform length-$L_{\mathrm{blk}}$ block of that majority, and append $n - u L_{\mathrm{blk}} < 2u$ independent uniform filler bits. On received length $t$, reject if $t > n^2$; otherwise cut at $\lfloor jt/u \rfloor$ ($0 \le j \le u$), take block majorities (with a fixed tie/empty rule), and invoke the level-$u$ detector of \cref{thm:zerobit}(a) at radius $r_u$.

\begin{proof}[Proof of \cref{thm:edit-zero}]
Neither $\Enc$ nor $\Dec$ depends on the fixed channel parameters $(a, d_0, f)$ ($a + d_0 < 1$, $0 \le f < 1/2$).

\pstep{Pseudorandomness and soundness.}
Notice that exact conditional majority-block sampling incurs zero statistical error: to expand a bit $x \in \{0,1\}$ into a uniform odd-length block of majority $x$, sample $z \sim \U_{L_{\mathrm{blk}}}$ and output $z$ if $\mathrm{maj}(z) = x$ and $\bar{z}$ otherwise (which maps uniform $x$ to exact uniform $L_{\mathrm{blk}}$-bit blocks). Replacing level-$u$ codewords by independent draws from $\U_u$ therefore makes outer codewords identically uniform on $\{0,1\}^n$. Because standard pseudorandomness depends only on the inner encoding distribution (independent of the decoding radius $r_u$) and $u = \lfloor n^{1/4} \rfloor$ gives $h_u = \Theta(n^{1/8})$, \cref{thm:zerobit}(b)'s encoding-only indistinguishability (with \cref{sec:tape-resize}) directly implies $2^{\Omega(n^{1/8})}$ standard pseudorandomness against $\Gamma$-circuits (including $\QBF$). For any fixed unrelated string $y$ of length $t \le n^2$, majority extraction is deterministic and key-independent, so soundness is at most $\delta_u = \negl(n)$ by \cref{thm:zerobit}(a).

\pstep{Robustness on each fixed channel $(a, d_0, f)$.}
Each input bit triggers a geometric number of insertions before advancing (failure probability $a < 1$) plus at most one transmitted bit; exceeding $t > n^2$ requires some input bit to suffer at least $n - 1$ insertions, costing at most $n a^{n-1} = \negl(n)$.

In a single transmission, the uniform mask $\mu$ makes all $u$ inner bits---and hence all $n$ physical input signs $X_1, \dots, X_n \in \{-1, +1\}$---i.i.d.\ uniform. For each input sign $X$, let $Z$ be the sum of all emitted signs (insertions plus any transmitted bit) generated for $X$, and let $p_{\mathrm{tr}} = (1 - a - d_0)/(1 - a) > 0$ be the transmission probability. The centered i.i.d.\ pairs $(X, Z)$ satisfy
\[
  \E[X^2] \;=\; 1,
  \qquad
  \E[Z^2] \;=\; \frac{a}{1 - a} + p_{\mathrm{tr}},
  \qquad
  \E[XZ] \;=\; p_{\mathrm{tr}}(1 - 2f) \;>\; 0,
\]
so $\corr(X, Z) = \E[XZ]/\sqrt{\E[Z^2]} > 0$. Across the $L_{\mathrm{blk}} = \Theta(u^3)$ input signs in any true block, the margin $3 u^{11/8} = o(\sqrt{L_{\mathrm{blk}}})$ vanishes on the CLT scale. By the bivariate CLT (limiting agreement probability $1/2 + \arcsin(\corr(X, Z))/\pi > 1/2$, extending continuously to $1$ when $a = d_0 = f = 0$), there exists a constant $c = c(a, d_0, f) > 0$ such that for all sufficiently large $n$, each true block independently satisfies \emph{both} equal input/output majorities and output sign-sum magnitude $> 3 u^{11/8}$ with probability at least $1/2 + 2c$. By Hoeffding's inequality across the $u$ independent true blocks, at least $(1/2 + c)u$ true blocks satisfy both properties except with probability $\exp(-\Omega(u))$.

Because output counts per input bit have sub-exponential tails depending only on $a < 1$, applying Bernstein's inequality to each true block boundary (sums of $j L_{\mathrm{blk}}$ counts) and to $t$, with a union bound over $j \in [u]$, keeps every true boundary and $t$ within $u^{5/2}$ of their expectations except with probability $\exp(-\Omega(u))$. Since the filler has length $< 2u \ll u^{5/2}$, every estimated cut $\lfloor j t / u \rfloor$ lies within $3 u^{5/2}$ positions of the $j$-th true block boundary.

Finally, conditioning \emph{only} on edit locations and insertion counts (not on bit values or majority agreement), all emitted output signs are i.i.d.\ uniform in $\{-1, +1\}$. Thus every boundary strip of length at most $3 u^{5/2}$ adjacent to a cut has absolute sign sum at most $u^{11/8}$ except with probability $\exp(-\Omega(u^{1/4}))$; a union bound over all $2u$ strips costs $O(u)\exp(-\Omega(u^{1/4})) = \negl(n)$. Whenever both events hold, two incident strips shift any block's sum by at most $2 u^{11/8}$ and cannot flip any block of magnitude $> 3 u^{11/8}$, leaving error fraction at most $1/2 - c < r_u/u$ for all sufficiently large $n \ge n_0(a, d_0, f)$.
\end{proof}

\subsection{Multi-Bit Construction and Decoding}
\label{app:stochastic-multibit}

\begin{schemebox}{$\QBF$-Free Universal Multi-Bit Stochastic-Edit PRC (\cref{thm:univ-multibit})}
Set $s = \lceil \log n \rceil$ ($n \ge 2$), let $b$ be the largest positive odd integer satisfying $b \le n^{1/10}$ and $2 s b^5 \lceil \max(1, k)/s \rceil \le n$, and put
\[
  P \;=\; b s,
  \qquad
  G \;=\; \left\lfloor \frac{n}{2 s b^5} \right\rfloor,
  \qquad
  N \;=\; G P b,
  \qquad
  l_{\mathrm{slot}} \;=\; \lfloor \sqrt{n} \rfloor.
\]
Since $k(n) = o(n)$, we have $b \to \infty$, $Gs \ge k$, $N = Gsb^2 \le n/(2b^3)$ with $N = \Omega(n^{7/10})$, expanded payload length $G P b^4 \le n/2$, and header length $h_N l_{\mathrm{slot}} \le n/(\sqrt{2}\,b^{3/2}) + \sqrt{n} = o(n)$ (summarized in \cref{tab:edit-params}).

\emph{Small-length fallback convention:} At any length $n \ge 1$ where $n < 2$, no odd $b \ge 1$ satisfies $2sb^5\lceil\max(1, k)/s\rceil \le n$, or $h_N l_{\mathrm{slot}} + G P b^4 > n$, set $k = 0$ and $l_{\mathrm{slot}} = \lfloor\sqrt{n}\rfloor \ge 1$, define $\Gen(1^n)$ to sample a single length-$l_{\mathrm{slot}}$ zero-bit key $sk_{1,0}$ of \cref{thm:edit-zero}, reject in decoding, and define $\Enc$ to run the length-$l_{\mathrm{slot}}$ zero-bit encoder of \cref{thm:edit-zero} on $sk_{1,0}$ (reading its index and expansion coins from the prefix of the tape) followed by $n - l_{\mathrm{slot}}$ uniform filler bits. Because $l_{\mathrm{slot}} = u^4 \le u^8 = n$ at every $n = u^8$ ($u \ge 1$), slot~$1$ has inner level $u$ and uniform explicit-tape row recovery holds at every level $u \ge 1$.
\begin{itemize}[leftmargin=1.5em]
  \item \emph{Key generation:} For each slot $q \in [h_N]$, sample two independent zero-bit keys $(sk_{q,0}, sk_{q,1})$ of the length-$l_{\mathrm{slot}}$ PRC of \cref{thm:edit-zero}. Independently sample uniform payload label $v \in \{0,1\}^{h_N}$, mask $\mu \in \mathbb{F}_2^N$, and reusable matrix $M \in \mathbb{F}_2^{Pb \times s}$.
  \item \emph{Encoding ($m \in \mathbb{F}_2^k$):} Draw a fresh uniform index $\iota = (\iota_1, \dots, \iota_{h_N}) \in \{0,1\}^{h_N}$. Output $h_N$ header encodings under $sk_{q, \iota_q}$ ($q \in [h_N]$). Query $F_N(v, \iota)$ via $\Read$, split $A = F_N(v, \iota) \oplus \mu$ into $G$ blocks $A_1, \dots, A_G \in \mathbb{F}_2^{Pb}$, zero-pad $m$ to $(m_1, \dots, m_G) \in (\mathbb{F}_2^s)^G$, form $X_g = A_g \oplus M m_g$, split each $X_g$ into $P$ segments of $b$ bits, and expand every bit into a uniform length-$b^3$ block of that majority (\cref{thm:edit-zero}), padding the tail with uniform bits.
  \item \emph{Decoding (received length $t$, no $\QBF$):} Reject if $t > nb$. For each slot $q \in [h_N]$ and $\beta \in \{0, 1\}$, run the detector of \cref{thm:edit-zero} under $sk_{q, \beta}$ across all $\le (nb+1)^2$ contiguous substrings, setting $\iota_q = \beta$ iff exactly one $\beta$ accepts (else reject). Call $\Read(1^N, v, \iota)$ to form $A = (A_1, \dots, A_G)$. Set span cap $W_0 = P b^5$. For any received substring $(i, r]$ of length $\Delta = r - i \ge 0$, define its \emph{$b$-bit majority extraction} directly (without invoking \cref{app:stochastic-zero}'s outer length-rejection cap) by splitting $(i, r]$ at cuts $i + \lfloor (\nu - 1)\Delta / b \rfloor$ to $i + \lfloor \nu \Delta / b \rfloor$ ($\nu \in [b]$) and taking each sub-block's majority bit (ties and empty sub-blocks to $0$). For each group $g \in [G]$, candidate $w \in \mathbb{F}_2^s$, and start $h \in \{0, \dots, t\}$, letting $d_j(i, r)$ be the Hamming distance between the $j$-th $b$-bit segment of $A_g \oplus M w$ and the $b$-bit majority extraction of $(i, r]$, set $D_0(h) = 0$, $D_0(r) = \infty$ ($r > h$), and run
  \[
    D_j(r) \;=\; \min_{h \le i \le r}\bigl\{ D_{j-1}(i) + d_j(i, r) \bigr\}
    \qquad \bigl(j \in [P],\; h \le r \le \min(t, h + W_0)\bigr),
  \]
  retaining $w$ iff some $0 \le h \le r \le \min(t, h + W_0)$ satisfies $D_P(r) \le (1/2 - b^{-1/4})Pb$. If every group retains a unique $w_g$ and the trailing $Gs - k$ bits vanish, output the first $k$ bits; else return $\perp$. (When $k = 0$, output $1$ upon accepting the empty string and $0$ in place of $\perp$ on every rejection branch, matching the zero-bit syntax of \cref{sec:prc-defs}.)
\end{itemize}
\end{schemebox}

\paragraph{Runtime.}
In the unit-cost $O(\log n)$-bit word RAM model (precomputing $O(t)$ prefix sums of received bits, plus the polynomial time to evaluate $k(n)$ once at length $n$), header scanning runs in $O(h_N (nb)^2 \cdot n^{1/8}) = O(n^{2.9})$ operations plus $O(h_N (nb)^2) = O(n^{2.7})$ $\Find$ calls (no $\QBF$). The payload DP iterates over $G = \lfloor n/(2sb^5) \rfloor$ groups, $2^s \le 2n$ candidates, $t + 1 \le nb + 1$ starts, $P = bs$ stages, and $O(W_0^2)$ transitions per stage ($W_0 = P b^5 = s b^6$, $O(b)$ per $d_j(i, r)$ via prefix sums), totaling $O(n^3 b^{10} s^2) = O(n^4 \log^2 n)$ word operations (since $b \le n^{1/10}$) with zero $\QBF$ gates.

\begin{table}[htbp]
\centering
\caption{Parameters of the $\QBF$-free universal multi-bit stochastic-edit PRC (\cref{thm:univ-multibit}) at block length $n$.}
\label{tab:edit-params}
\renewcommand{\arraystretch}{1.12}
\small
\begin{tabular}{@{}
  >{\raggedright\arraybackslash}p{0.16\linewidth}@{\hspace{0.02\linewidth}}
  >{\raggedright\arraybackslash}p{0.34\linewidth}@{\hspace{0.02\linewidth}}
  >{\raggedright\arraybackslash}p{0.46\linewidth}@{}}
\toprule
\textbf{Parameter} & \textbf{Definition} & \textbf{Asymptotics and Role} \\
\midrule
$s$ & $\lceil \log n \rceil$ & Chunk bit-length per payload group ($2^s \le 2n$ candidates) \\
$b$ & Largest odd $\le n^{1/10}$ with $2sb^5\lceil\max(1,k)/s\rceil \le n$ & Inner segment length ($b \to \infty$ since $k(n) = o(n)$); majority-expansion block length is $b^3$ \\
$P$ & $b s$ & Number of $b$-bit segments per payload group ($P b^4$ output bits) \\
$G$ & $\lfloor n/(2sb^5) \rfloor$ & Number of payload groups ($Gs \ge k$, total payload $\le n/2$ bits) \\
$N$ & $G P b = G s b^2$ & Payload table level ($\Omega(n^{7/10}) \le N \le n/(2b^3)$, $h_N = \lceil\sqrt{N}\rceil$) \\
$l_{\mathrm{slot}}$ & $\lfloor \sqrt{n} \rfloor$ & Length of each of the $h_N$ zero-bit header slots (inner level $u_0 = \Theta(n^{1/8})$, total header $o(n)$) \\
$W_0$ & $P b^5 = s b^6$ & Maximum received span per payload group in the DP \\
\bottomrule
\end{tabular}
\end{table}

\begin{proof}[Proof of \cref{thm:univ-multibit}]
Fix a channel of \cref{sec:stochastic-def}, a good table $F$, and a message $m \in \mathbb{F}_2^k$.

\pstep{Header recovery and soundness.}
Because each input bit has a finite positive exponential output-count moment, $\Pr[t > nb] \le \exp(-\Omega(nb))$ eventually (as $b \to \infty$). Every true header slot's output is a contiguous substring of the received word, so by \cref{thm:edit-zero} (inner level $u_0 = \lfloor l_{\mathrm{slot}}^{1/4}\rfloor = \Theta(n^{1/8})$) all $h_N = O(\sqrt{n})$ used keys accept except with probability $\negl(n)$. Given $\iota$, the $h_N$ unused header keys are independent of the entire received word, so soundness of \cref{thm:edit-zero} and a union bound over all $\le (nb + 1)^2$ substrings bound false header acceptances by $h_N (nb + 1)^2 \delta_{u_0} = \negl(n)$. For any fixed unrelated input (of length $t \le nb$), even slot~$1$ alone accepts with probability at most $2(nb + 1)^2 \delta_{u_0} = \negl(n)$, establishing soundness.

\pstep{Payload robustness.}
For true message values (analyzed prior to conditioning on header success), each group has input length $P b^4$, so its true output span exceeds $W_0 = P b^5$ with probability at most $\exp(-\Omega(P b^5)) = \negl(n)$. The uniform mask $\mu$ makes all $G P$ payload segments i.i.d.\ uniform in $\{0,1\}^b$; letting $Z_{g,j} \in [0, 1]$ be segment $(g, j)$'s extracted error fraction at its true boundaries, the local majority and boundary estimates of \cref{app:stochastic-zero} at block length $b^4$ and inner length $b$ yield a channel-dependent constant $c > 0$ such that $\Pr[Z_{g,j} > 1/2 - 2c] = o_b(1)$, whence $\E[Z_{g,j}] \le (1/2 - 2c) + o_b(1) \le 1/2 - c$ eventually. Once $b^{-1/4} < c/2$, Hoeffding across the $P = b\lceil\log n\rceil$ independent segments of group $g$ bounds failure of $w = m_g$ by $\exp(-\Omega(P)) = n^{-\Omega(b)}$; a union bound over $G \le n$ groups remains $\negl(n)$.

For wrong message values, fix $F, v, \iota, m, X$, all header randomness, and the received word without revealing $\mu$. For every fixed matrix $M \in \mathbb{F}_2^{Pb \times s}$ and fixed $(F, v, \iota, m)$, the relation
\[
  \mu_g \;=\; F_N(v, \iota)_g \oplus X_g \oplus M m_g \qquad (g \in [G])
\]
defines a bijection between the uniform mask $\mu = (\mu_1, \dots, \mu_G) \in \mathbb{F}_2^N$ and the payload $X = (X_1, \dots, X_G) \in \mathbb{F}_2^N$. Because the received word depends only on $X$ {together with the header, payload-expansion, tail-padding, and channel coins (all four independent of $\mu$ and $M$)}, conditioning on $(F, v, \iota, m, X)$, the header, expansion, and padding randomness, and the received word leaves the shared matrix $M$ unconditionally uniform.

Evaluating on the true index $\iota$, for every $g \in [G]$ and every $w \neq m_g$, the tested codeword $A_g \oplus M w = X_g \oplus M(m_g \oplus w)$ is exact uniform on $\mathbb{F}_2^{Pb}$, so it matches any fixed local cuts within $(1/2 - b^{-1/4})Pb$ with probability at most $\exp(-2 P\sqrt{b})$. Each starting index $h \in \{0, \dots, t\}$ admits at most $\binom{W_0 + P}{P} = 2^{O(P\log b)}$ nondecreasing $P$-segment cuts within span $W_0 = P b^5$. A union bound over all $G$ groups, $2^s - 1$ wrong candidates $w$, $t + 1 \le nb + 1$ starts $h$, and local cuts bounds wrong-value retention by
\[
  G \cdot 2^s (nb + 1) \binom{W_0 + P}{P} \exp(-2 P\sqrt{b})
  \;=\; \poly(n)\, n^{-\Omega(b^{3/2})} \;=\; \negl(n).
\]

\pstep{Subexponential pseudorandomness.}
First, a hybrid over the $2 h_N$ header keys replaces all header slot encodings with independent uniform words via \cref{thm:edit-zero} at length $l_{\mathrm{slot}} = \lfloor\sqrt{n}\rfloor$; the simulator samples $\iota$ and generates payloads locally, incurring $\poly(n)$ circuit overhead per encoding request ($O(S\,\poly(n))$ total across at most $S$ queries). Once headers are uniform, $\iota$ never leaks outside $A = F_N(v, \iota) \oplus \mu$, so \cref{thm:zerobit}(b) at level $N = \Omega(n^{7/10})$ replaces $A$ with independent uniform words (adding $M m_g$ locally), and majority expansion of uniform words produces exact uniform outputs.

Finally, the smallest header inner level is $u_0 = \Theta(n^{1/8})$ (giving $h_{u_0} = \Theta(n^{1/16})$), the payload level $N = \Omega(n^{7/10})$ has $h_N = \Omega(n^{7/20})$, and the hybrid count $2 h_N + 1 = O(\sqrt{n})$ is polynomial. Absorbing the $O(S\,\poly(n))$ simulation overhead and hybrid factor into the exponent constant preserves concrete subexponential standard pseudorandomness $2^{\Omega(n^{1/16})}$ against $\Gamma$-circuits (including $\QBF$).
\end{proof}

\section{A Single Tagged Oracle for Exponential Substitution Security}
\label{app:tagged-proof}

\begin{proof}[Proof of \cref{cor:tagged-world}]
Retain the untagged tables of \cref{sec:oracle-def} under tag $i = 0$. At each unary level $u \ge 1$ and each unary tag $1 \le i \le u$, add an independent uniform table $F_{i,u}(v, \iota) \in \{0,1\}^u$ ($v, \iota \in \{0,1\}^{h_{i,u}}$) with
\[
  d_i \;=\; 2^{-i-1},
  \quad
  \rho_i \;=\; \frac{1}{2} - d_i,
  \quad
  \gamma_i \;=\; \frac{d_i^2}{2},
  \quad
  h_{i,u} \;=\; \lceil \gamma_i u \rceil,
  \quad
  r_{i,u} \;=\; \lfloor \rho_i u \rfloor.
\]
Each $\Read$ or $\Find$ query specifies a single tag $i \in \{0, 1, \dots, u\}$, and $\QBF$ remains independent of $F$. Writing $\lambda_i = 1 - H_2(\rho_i) - \gamma_i$, the binary entropy bound $1 - H_2(1/2 - d) \ge 2 d^2 / \ln 2$ gives $1 - H_2(\rho_i) > 2.88 d_i^2 > 2\gamma_i$ and $\lambda_i > \gamma_i$. Since $h_{i,u} < \gamma_i u + 1$, the Hamming-ball volume bound yields
\[
  \delta_{i,u} \;=\; 2^{h_{i,u} - u} V(u, r_{i,u})
  \;\le\; 2^{1 - \lambda_i u}
  \;\le\; 2^{1 - \gamma_i u}
  \;\le\; 2^{2 - h_{i,u}}
\]
for every $u \ge i \ge 1$.

\pstep{Eavesdropper.}
Fix positive integers $c, d$ and put $s(n) = n^c$, $\varepsilon = n^{-d}$. As in \cref{cor:exp-sec}, determine the polynomial bounds $m, Q, N, T, \theta$ prior to splitting exposed versus undisclosed tables. On tag $i = 0$, apply the original cutoff $u \le \ell^2$ from \cref{sec:ka} (total $O(n^2\log^4 n)$ bits, leaving tag-$0$ sparsity $\exp(-\Omega(\ell^2/\log^2\ell)) = \negl(n)$). Among all accessible positive-tag tables ($1 \le i \le u \le s(n)$, at most $s(n)^2$ tables), expose every table with $h_{i,u} \le C \lceil \log n \rceil$.

Because each exposed positive-tag table has size at most $s(n) 2^{2 C(\log n + 1)} = O(s(n) n^{2C})$, all exposed positive-tag tables together cost $O(s(n)^3 n^{2C}) = \poly(n)$ bits for fixed $(c, d, C)$. Every remaining accessible positive-tag table satisfies $h_{i,u} > C \lceil \log n \rceil$ and hence has search sparsity $\delta_{i,u} \le 2^{2 - h_{i,u}} \le 4 n^{-C}$ (requiring no uniform lower bound on $\gamma_i$). Choose $C = C(c, d)$ large enough that $((T + m + 1)N + 1/\theta)\, 4 n^{-C} = o(\varepsilon)$. Including the tag coordinate in every address, group, and search region, each $\Find$ constrains only a single group $(i, u, v)$ and all undisclosed rows across all tags remain independent uniform prior to exposure; thus \cref{lem:surrogate,lem:ka-abort,lem:ka-crossing,lem:ka-turn} and the fixed-table $T$-trial simulation of \cref{sec:ka-fixed} (counting only protocols of size $\le s(n)$ in the union bound) carry over directly.

\pstep{PRCs and uniform explicit-tape adversaries.}
For each fixed rational $0 \le p < 1/4$ and every rational $0 < R < 1 - H_2(2p)$, pick a fixed tag $i \ge 1$ with $\rho_i > 2p$ and apply \cref{cor:exp-sec} on tag $i$ (since $2\gamma_i < 1 - H_2(\rho_i) < 1 - H_2(2p) = D$). Likewise, for each fixed rational $0 \le p < 1/2$, pick a fixed tag $i \ge 1$ with $\rho_i > p$ for the zero-bit scheme of \cref{thm:zerobit}(a)--(b) (taking $0 < \sigma < \gamma_i/16$), or pick valid rationals $0 < \beta < 1/2 - p$, $p < p' < 1/2$, $0 < R < 1 - H_2(p')$ and a fixed tag $i \ge 1$ with $\rho_i > p + \beta$ for \cref{thm:pos-rate}.

In the positive-rate case, both the Hoeffding without-replacement term and the random-linear uniqueness term in \cref{app:pos-rate-proof} decay as $O(2^{-\eta u})$ for a fixed $\eta > 0$, while the list-cap bound $2^{h_{i,u} + u}\delta_{i,u}^u = 2^{-\Omega_i(u^2)}$ is summable over $u$; choosing $S = \lfloor 2^{\sigma u} \rfloor$ with $0 < \sigma < \min\{\gamma_i/16,\, \eta/3,\, 1/3\}$ drives the single-trial discrepancy bound $O(S^7 2^{-h_{i,u}} + S\delta_{i,u} + 2^u\delta_{i,u}^u + S^2 2^{-\eta u} + (S + u)2^{-u})$ to $o(1/S)$ (defaulting at finitely many lengths $u < i$). Conditioning on all other tables $(i', u') \neq (i, u)$ as background in \cref{lem:programming} allows distinguishing circuits to query every tag in $\Gamma_{\mathrm{tag}}$. On tag $0$, the universal stochastic-edit hybrids of \cref{thm:edit-zero} and \cref{thm:univ-multibit} remain unchanged against circuits querying all tags.

Finally, intersect the countably many probability-one PRC events, the full-oracle eavesdropper events over all $(c, d)$, and the corresponding eavesdropper events for every single-tag sub-oracle ($i \in \{0, 1, 2, \dots\}$) to fix one table $F$ for $\Gamma_{\mathrm{tag}}$. Any black-box construction accessing one of our single-tag PRC implementations in $\Gamma_{\mathrm{tag}}$ invokes only that PRC's designated tag $i$; applying the single-tag eavesdropper for tag $i$ ensures that the explicit-tape simulations in \cref{sec:core-proof,sec:simultaneous} need row recovery solely on tag $i$ (at every existing level $u \ge i$ for $i \ge 1$, or $u \ge 1$ for $i = 0$).
\end{proof}

\end{document}